\documentclass[11pt,a4paper]{article}

\usepackage[margin=2.7cm]{geometry}
\usepackage{amsmath,amssymb}
\usepackage[round,authoryear]{natbib}
\usepackage{booktabs}
\usepackage{array}
\usepackage{tabularx}
\usepackage[tableposition=top]{caption}
\usepackage{adjustbox}
\usepackage{graphicx}
\usepackage{tikz}
\usetikzlibrary{positioning,fit,arrows.meta}
\usepackage{microtype}
\usepackage{enumitem}
\usepackage[hidelinks]{hyperref}

\newcommand{\Reals}{\mathbb{R}}
\newcommand{\Prob}{\mathbb{P}}
\newcommand{\Expect}{\mathbb{E}}
\newcommand{\lam}{\lambda}
\newcommand{\lamstar}{\lam^{\ast}}
\newcommand{\lamE}{\lam^{E}}
\newcommand{\Bud}{B}
\newcommand{\Ngoods}{J}
\newcommand{\Nobs}{N}
\newcommand{\Ndraw}{R}
\newcommand{\Nboot}{Q}
\newcommand{\Nruns}{S}
\newcommand{\zvec}{z}
\newcommand{\Xmat}{X}
\newcommand{\zs}{\tilde{z}}
\newcommand{\Xs}{\tilde{X}}

\newcommand{\pen}{\tau}
\newcommand{\Estar}{E^{\ast}}
\newcommand{\consumed}{\mathcal{S}}
\newcommand{\goods}{\mathcal{J}}

\newcommand{\Fres}{F}

\newcommand{\dsNull}{\textit{Null}}
\newcommand{\dsInteraction}{\textit{Interaction}}
\newcommand{\dsBase}{\dsInteraction~(base)}
\newcommand{\dsNonlinear}{\textit{Nonlinear}}
\newcommand{\dsNetwork}{\textit{Nonlinear\,+\,network}}
\newcommand{\dsSpecific}{\textit{Specific}~$\beta$}
\newcommand{\dsSixteen}{\textit{Sixteen goods}}
\newcommand{\dsGamma}{\textit{Varying}~$\gamma$}
\newcommand{\dsAlpha}{\textit{Varying}~$\alpha$}

\newcolumntype{L}{>{\raggedright\arraybackslash}X}
\newcolumntype{C}{>{\centering\arraybackslash}X}
\newcolumntype{R}{>{\raggedleft\arraybackslash}X}
\newcommand{\tabnotes}[1]{\par\smallskip
  \begin{minipage}{\textwidth}\footnotesize\textbf{Notes:} #1\end{minipage}}

\title{The Discrete-Continuous Choice Neural Network (DCC-NN): A Neural Network-Assisted Kuhn-Tucker Demand Model}
\author{Jos\'e Ignacio Hern\'andez\\[0.6ex]
  \small Departamento de Auditor\'ia y Sistemas de Informaci\'on,\\
  \small Facultad de Ciencias Econ\'omicas y Administrativas,\\
  \small Universidad Cat\'olica de la Sant\'isima Concepci\'on, Concepci\'on, Chile\\
  \small \href{mailto:johernandez@ucsc.cl}{\texttt{johernandez@ucsc.cl}}}
\date{17 December 2026}

\begin{document}

\maketitle

\begin{abstract}
Kuhn-Tucker demand models, such as the multiple discrete-continuous extreme value (MDCEV) model, require the analyst to fix the baseline utility a priori, and a misspecification carries over to predicted demand, corners, elasticities and welfare. This paper proposes the discrete-continuous choice neural network (DCC-NN), which adds a neural network shared across goods to the baseline utility of the MDCEV and keeps its likelihood, error term and budget constraint, hence its corner probabilities and compensating variation, so that it nests the MDCEV. It is compared with the MDCEV on eight synthetic datasets and three observed datasets (UK time use, Canadian recreation and Chilean food expenditure), each with a pseudo-synthetic twin. Where only the baseline utility of the MDCEV is misspecified, the DCC-NN recovers 77\% to 91\% of the log-likelihood that the MDCEV loses against the true model on the synthetic and pseudo-synthetic data, and estimates the baseline utility, welfare and elasticities more accurately. Where the MDCEV is correctly specified, no network is selected. On the observed data, the DCC-NN fits better on time use and food expenditure, by 0.0359 and 0.0508 per observation, is not distinguished on recreation, and gives nearly the same welfare and elasticities where prices vary. Under additive separability and i.i.d. Gumbel errors, the DCC-NN hence complements the MDCEV where the baseline utility is uncertain.

\end{abstract}

\section{Introduction}
\label{sec:introduction}

Kuhn-Tucker demand models describe in one economically consistent framework which goods an individual consumes and how much of each. These models assume that individuals maximise a utility function that depends on the consumption of a finite set of goods, subject to a resource constraint. The analyst specifies the functional form of the utility function and a distribution for its stochastic terms, from which the choice probabilities follow. Among these models, the multiple discrete-continuous extreme value (MDCEV) model \citep{bhatMultipleDiscretecontinuousExtreme2008} assumes a specific form of the utility that accounts for satiation and generalised corner solutions (i.e., some goods are consumed while others are not), which yields a closed form for the choice probabilities, so that the model is estimated by maximum likelihood. The MDCEV and the Kuhn-Tucker models related to it have been applied to settings as different as household vehicle holdings and usage \citep{bhatHouseholdVehicleType2006}, online activities during rail journeys \citep{calastriParticipationOnlineActivities2022}, activity patterns of wild animals \citep{calastriModellingActivityPatterns2023}, trip frequencies by mode during the early spread of COVID-19 \citep{bhaduriModellingEffectsCOVID192020}, residential energy consumption by end use \citep{jahanApplicationEconometricMultiple2025} and recreation demand \citep{lloyd-smithEconomicBenefitsRecreation2021}.

In traditional Kuhn-Tucker models, including the MDCEV, the attributes of the goods and the characteristics of the individual enter through the baseline utility, whose functional form the analyst must specify a priori. In its usual form the baseline utility of a good is assumed to be the exponential of a function linear in parameters plus an error term \citep{bhatMultipleDiscretecontinuousExtreme2008}, and any nonlinearity or interaction between the attributes of the good and the characteristics of the individual must be written into it by hand. However, if the selected functional form misrepresents the true (and unknown) process that generated the data, there is a reasonable risk that the estimated parameters are biased and that the model predicts poorly. In a Kuhn-Tucker model the concern reaches beyond fit, as the fitted baseline utility determines at once which goods are consumed, in what quantities, and the elasticities and welfare measures computed from them, so that a misspecification carries over to every quantity that the analyst derives from the model.

Neural networks offer a solution to the misspecification of the utility, as they can approximate a flexible utility. In the discrete choice literature, they have been used in two ways. Firstly, some models restrict the architecture, e.g., by computing the utility of each alternative from its own attributes \citep{wangDeepNeuralNetworks2020a}, which is consistent with random utility maximisation, or by sharing across alternatives the weights that act on cost, which ensures the fungibility of money \citep{hernandezEconomicallyconsistentDiscreteChoice2024}. Secondly, other models divide the utility into a part specified by the analyst and a part learned by a network \citep{sifringerEnhancingDiscreteChoice2020}, or learn taste parameters as functions of individual characteristics inside utilities specified with expert knowledge \citep{hanNeuralembeddedDiscreteChoice2022}. Multiple discrete-continuous models have only recently followed. \citet{leeTheoryconstrainedFrameworkDatadriven2025} propose two neural network models, MDC-DNN and MDC-LN, the latter of which ensures monotonicity and concavity of the utility function through lattice networks. Both models are trained on a reconstruction loss between observed and predicted consumption, specify no explicit error term, and allocate a total among goods without prices. To the author's knowledge, no multiple discrete-continuous model places a neural network in the baseline utility while keeping three features of the MDCEV, namely 1) its likelihood, with which the network can be compared with the MDCEV on the same terms; 2) its error term, which makes the probability of a corner an output of the model; and 3) prices that enter through the budget constraint, from which the compensating variation follows. This paper fills that gap.

This paper proposes the discrete-continuous choice neural network (DCC-NN), which relaxes the parametric form of the baseline utility and keeps the rest of the MDCEV, namely the satiation parameters, the error structure and additive separability across goods. For each good, the baseline utility is an affine function of the attributes of that good and of the characteristics of the individual, plus one feed-forward network shared across goods, which reads the same inputs and an indicator of the good, but no attribute of another good. Prices enter only through the budget constraint. With the network set to zero, the model reduces to the MDCEV. It is trained on the same likelihood, and its demand, corner probabilities and compensating variation are computed by the algorithms of the MDCEV unchanged.

The DCC-NN is compared with the MDCEV on fourteen datasets of three kinds: eight are synthetic datasets drawn from a known truth; three are observed datasets, namely time use in the UK \citep{calastriWeWantIt2020}, recreation in the Canadian Nature Survey (CNS) \citep{lloyd-smithEconomicBenefitsRecreation2021}, and household food expenditure in the Chilean household budget survey (EPF) \citep{ineEncuestaPresupuestosFamiliares2022}; and three are pseudo-synthetic twins of the observed datasets, which keep their rows and replace their choices by choices drawn from a known truth. On each dataset the DCC-NN is selected and estimated by one training protocol, and it is compared on test rows with the MDCEV, with the model estimated with the specification that generated the data, and with the truth itself (i.e., the data-generating process at its true parameters) where they exist, by one set of metrics that covers the log-likelihood, the recovery of the baseline utility, the predicted quantities, the discrete decisions, the compensating variation and the elasticities.

The remaining part of this paper is organised as follows. Section~\ref{sec:literature} reviews Kuhn-Tucker demand models, the neural networks placed in the utility of discrete choice models, and the multiple discrete-continuous models based on machine learning. Section~\ref{sec:model} states the Kuhn-Tucker framework and the DCC-NN. Section~\ref{sec:setup} describes the data, the development of the DCC-NN and the comparison of models, and Section~\ref{sec:results} reports the results. Section~\ref{sec:discussion} discusses the results, states the limitations and further work, and concludes. Appendix~\ref{app:regularity} reports the regularity battery and the elasticities by good, Appendix~\ref{app:dgp} the data-generating processes, and Appendix~\ref{app:loglik} the log-likelihood by dataset.

\section{Related literature}
\label{sec:literature}

The DCC-NN draws on two bodies of work that have developed largely apart, namely Kuhn-Tucker models of multiple discrete-continuous demand and neural networks placed inside the utility of a discrete choice model. Section~\ref{sec:lit-kt} reviews Kuhn-Tucker demand models and Section~\ref{sec:lit-nn} the neural network-assisted choice models. Kuhn-Tucker models give the DCC-NN its structure, and discrete choice models with a neural utility give it the form of its baseline utility.

\subsection{Kuhn-Tucker demand models}
\label{sec:lit-kt}

Kuhn-Tucker models address so-called multiple discrete-continuous choices, in which several alternatives can be chosen at once together with a continuous quantity of each (e.g., the time that an individual allocates to several activities, or the expenditure of a household on several groups of goods). A discrete choice model can represent such choices only by treating every bundle of goods as a composite alternative, whose number explodes with the number of goods, and it has no explicit way to accommodate diminishing marginal returns in the consumption of each good (i.e., satiation) \citep{bhatMultipleDiscretecontinuousExtreme2008}. In a Kuhn-Tucker model, demand follows from the Kuhn-Tucker conditions of maximising a random utility function subject to a budget constraint. Hence, zero consumption of some goods (i.e., corner solutions) and satiation are outcomes of the form of the utility, and no bundle needs to be defined as an alternative.

Among Kuhn-Tucker models, the MDCEV of \citet{bhatMultipleDiscretecontinuousExtreme2008} assumes a specific form of the utility whose likelihood, under i.i.d.\ Gumbel errors, has a closed form, so that the model is estimated by maximum likelihood with no simulation. In the same paper, Bhat clarifies the role of each parameter of the utility, namely the baseline marginal utility, which sets the level of marginal utility of each good, and the translation and satiation parameters, which govern corner solutions and the decline of marginal utility with consumption. Two algorithms make the MDCEV usable beyond estimation, namely for prediction and for welfare. For prediction, \citet{pinjariComputationallyEfficientForecasting2021}, first circulated as a working paper in 2011, forecast Marshallian demand by arranging the goods in descending order of their price-normalised baseline marginal utility, which reduces the consumer's problem to an enumeration of candidate consumed sets. For welfare, \citet{vonhaefenEstimationWelfareAnalysis2004} solve the consumer's problem by a numerical bisection, and nest it within a second bisection that finds the income compensation that equates utility before and after a change in prices or quality, from which Hicksian welfare measures follow. \citet{lloyd-smithNewApproachCalculating2018} adapts the forecasting routine of Pinjari and Bhat to the Hicksian problem, in place of the bisection, and substantially reduces the computational time. Both algorithms, that of Pinjari and Bhat and that of Lloyd-Smith, are used unchanged in the DCC-NN.

Two assumptions of the MDCEV restrict the behaviour that it can represent. The first assumption is that utility is additively separable across goods. This implies that no good is a priori inferior and that all goods are strictly Hicksian substitutes \citep{bhatMultipleDiscretecontinuousExtreme2008}, so that complementarity between goods is excluded. Some models relax this assumption. For instance, \citet{vasquezlavinFunctionalFormsDiscrete2008} propose a utility function that is not additively separable and can represent complementarity as well as substitution among goods, \citet{bhatAllowingComplementarityRich2015} develop multiple discrete-continuous formulations that accommodate rich substitution and complementarity in consumption, and \citet{palmaExtendingMultipleDiscrete2022} add explicit complementarity and substitution effects to the multiple discrete-continuous framework, together with a version that requires no budget. The second assumption is that the baseline utility is a function that the analyst specifies a priori (in the MDCEV, linear in parameters), as it is in every Kuhn-Tucker model reviewed above. \citet{leeTheoryconstrainedFrameworkDatadriven2025} argue that such handcrafted specifications are prone to misspecification and to limited predictive performance. It is this second assumption that the DCC-NN relaxes.

\subsection{Neural network-assisted choice models}
\label{sec:lit-nn}

Learning the utility from the data, instead of specifying it a priori, has motivated a growing literature that places machine learning methods, and neural networks in particular, in the utility of discrete choice models \citep[see][for a review]{vancranenburghChoiceModellingAge2022}. In these models the utility of an alternative is a function estimated from the data, so that its nonlinearities and interactions need not be anticipated by the analyst. \citet{wangDeepNeuralNetworks2020} show that a deep neural network can deliver economic information as complete as that of a classical discrete choice model, such as choice probabilities, elasticities and values of time. Machine learning has entered the utility in other forms as well. For instance, \citet{newmanStackedHybridDiscrete2020} enter the logarithm of the probability predicted by a gradient boosting machine as a term of the utility of a generalised extreme value model, and \citet{vancranenburghComputerVisionenrichedDiscrete2025} integrate computer vision with a discrete choice model grounded in random utility maximisation to handle images among the attributes.

However, the flexibility of neural networks comes at the cost of properties that theory requires and that analysts read from the model. For instance, a fully connected network computes the utility of an alternative from the attributes of all alternatives \citep{wangDeepNeuralNetworks2020a}. A model in which the attributes of one alternative affect the utility of another violates regularity \citep{hernandezEconomicallyconsistentDiscreteChoice2024}, which \citet{hessRevisitingConsistencyRandom2018a} show to be a necessary condition of random utility maximisation. Later studies propose two solutions for this cost: i) restricting the architecture of the network, or ii) dividing the systematic utility into a part specified by the analyst and a part learned by the network.

The first solution for this cost is to restrict the architecture of the network, so that the model satisfies the properties that theory requires. \citet{wangDeepNeuralNetworks2020a} propose ASU-DNN, in which the utility of each alternative is computed from its own attributes only, and read this alternative-specific connectivity, which they associate with the independence of irrelevant alternatives, as a regularisation based on domain knowledge. \citet{hernandezEconomicallyconsistentDiscreteChoice2024} ground the same restriction in regularity and, in their model ASS-NN, add the fungibility of money, by modelling the cost-dependent utility with hidden layers whose weights are shared across alternatives. Other restrictions act on the shape of the utility. \citet{kimNewFlexiblePartially2024} specify the systematic utility with lattice networks (DCM-LN), which guarantee monotonicity in selected attributes, and \citet{salvadeRUMBoostGradientBoosted2025} replace each linear parameter of a random utility model with an ensemble of gradient boosted trees (RUMBoost), constrained so that the utility of each alternative depends on its own attributes only and marginal utilities are monotonic.

The second solution is to divide the systematic utility into a specified part and a learned part, so that the specified part keeps its interpretation. \citet{sifringerEnhancingDiscreteChoice2020} divide it into a knowledge-driven part, assumed interpretable, and a data-driven representation term learned by a neural network (L-MNL). The two parts read different variables, so that the elasticity of a variable of the interpretable part does not depend on the network. Where both parts read the same variables, the authors describe the network as one that finds the residual of the linear part, and in their Monte Carlo experiment this case yields large errors in the parameter estimates, since the effect of each variable is shared between the two parts. \citet{hanNeuralembeddedDiscreteChoice2022} extend that model with TasteNet-MNL, in which a network learns taste parameters (e.g., the time coefficient) as flexible functions of individual characteristics, inside utilities specified with expert knowledge, so that the network learns the interactions between characteristics and attributes. Sign constraints on the taste parameters are imposed by a transformation of the output of the network.

To the author's knowledge, only \citet{leeTheoryconstrainedFrameworkDatadriven2025} bring this literature to multiple discrete-continuous choice. Specifically, they propose two neural network models, MDC-DNN and MDC-LN, which rewrite the utility as the sum of three blocks: a baseline marginal utility learned from the individual-specific attributes, a satiation function of the consumption of each alternative, and pairwise interactions between alternatives which capture complementarity and substitution. In the MDC-DNN, every block is a deep neural network, whereas in the MDC-LN, satiation is a lattice network, following the DCM-LN \citep{kimNewFlexiblePartially2024}, that guarantees monotonicity and concavity. Both models are trained by minimising a reconstruction loss between observed and predicted consumption, specify no explicit error term, and find the optimal bundle by a fixed-point iteration that projects gradient steps onto the feasible allocations, defined by a total on the sum of the allocations without prices. Their results show the same cost of flexibility as in discrete choice models, namely the loss of properties that theory requires. In their simulation study and in their application, the two models reach comparable predictive accuracy, while MDC-DNN produces utility functions that violate monotonicity and concavity, a switch of the sign of an interaction against the ground truth, and spurious oscillations on the observed data. They conclude that the excessive flexibility of MDC-DNN does not translate into substantial improvements in predictive accuracy. In the author's view, these results suggest that the flexibility of a choice model is best placed where theory says little, and restricted by structure elsewhere.

The DCC-NN differs from previous work in several ways. Firstly, as a difference with the discrete choice models above, it places one network in the baseline utility of the MDCEV, i.e., the part that the analyst specifies a priori, and leaves the rest of the Kuhn-Tucker structure untouched. Hence, its consistency with theory comes from that structure rather than from restrictions on the network, as in ASU-DNN, ASS-NN, DCM-LN and RUMBoost, although the baseline utility of each good reads the attributes of that good alone, as in ASU-DNN and ASS-NN, and money is fungible because prices enter only through the budget constraint. Secondly, as a difference with L-MNL, the affine part and the network read the same variables, i.e., the case that \citet{sifringerEnhancingDiscreteChoice2020} describe as a residual, so that the identified object is the function $V$ rather than its affine coefficients. Thirdly, attributes and characteristics enter one network so that they interact, as in TasteNet-MNL, although the DCC-NN imposes no sign or shape on that network. Finally, as a difference with MDC-LN, the DCC-NN concedes a learned satiation and the interactions between goods, and keeps instead a likelihood, an explicit error term that makes the probability of a corner an output of the model, and prices, from which the compensating variation follows.
\section{Model}
\label{sec:model}

The DCC-NN is a Kuhn-Tucker demand model in which the baseline utility of each good is a flexible function of the attributes of that good and of the characteristics of the individual, while the satiation parameters, the error structure and the solution of the consumer's problem are those of the multiple discrete-continuous extreme value (MDCEV) model of \citet{bhatMultipleDiscretecontinuousExtreme2008}. Below, the model is presented in two parts. Section~\ref{sec:framework} states the Kuhn-Tucker framework that the DCC-NN shares with the MDCEV, i.e., preferences and errors, the solution of the consumer's problem, the likelihood, demand and welfare, and the normalisations. Section~\ref{sec:dccnn} states the neural baseline utility of the DCC-NN, the models it nests, and what it identifies.

\subsection{Kuhn-Tucker framework}
\label{sec:framework}

Consider $\Nobs$ observations, indexed by $n$, each of an individual who allocates a budget $\Bud_n > 0$ among an outside good and $\Ngoods$ inside goods. The outside good ($j = 0$) is the numeraire, with price $p_0 = 1$ and consumption $x_0 > 0$, and it is always consumed. The inside goods, $j \in \goods = \{1,\dots,\Ngoods\}$, have prices $p_j$, and each of them may sit at a corner (i.e., $x_j = 0$). For observation $n$, $\zvec_n \in \Reals^{L}$ collects the characteristics of the individual and $\Xmat_{nj} \in \Reals^{K}$ the attributes of good $j$, with $K = 0$ where the data carry no attributes. The consumed set $\consumed_n = \{ j \in \goods : x_{nj} > 0 \}$ collects the inside goods with positive consumption, and $M_n = |\consumed_n|$ is its cardinality. The index $n$ is dropped where no confusion arises.

Utility takes the MDCEV form with an outside good and a satiation curvature $\alpha$ common to all goods \citep{bhatMultipleDiscretecontinuousExtreme2008}:

\begin{equation}
  U(x) \;=\; \frac{\psi_0}{\alpha}\,x_0^{\alpha}
       \;+\; \sum_{j \in \goods} \frac{\gamma_j \psi_j}{\alpha}
              \left[ \left( \frac{x_j}{\gamma_j} + 1 \right)^{\alpha} - 1 \right],
  \label{eq:utility}
\end{equation}

where $\psi_j > 0$ is the baseline marginal utility of good $j$, and $\gamma_j > 0$ its translation parameter. The translation parameter $\gamma_j$ shifts the origin of consumption, which permits a corner at $x_j = 0$ with finite marginal utility, and sets the rate at which marginal utility falls with consumption, while $\alpha$ sets the curvature of that decline, common to all goods. \citet{bhatMultipleDiscretecontinuousExtreme2008} shows that the two effects are difficult to disentangle empirically when both are estimated for each good, and that, with an outside good, a satiation curvature common to all goods is estimable together with $\gamma_j$, since the satiation of the outside good pins it. The satiation parameters are constants (i.e., they do not depend on the individual), parameterised as:

\begin{equation}
  \gamma_j = \exp(c_j), \qquad \alpha = 1 - \exp(a),
  \qquad c_j, a \in \Reals,
  \label{eq:satiation}
\end{equation}

so that $\gamma_j > 0$ and $\alpha < 1$ hold at every value of the parameters. Baseline marginal utilities are stochastic:

\begin{equation}
  \psi_{nj} = \exp\bigl( V_{nj} + \sigma \varepsilon_{nj} \bigr),
  \qquad
  \psi_{n0} = \exp\bigl( \sigma \varepsilon_{n0} \bigr),
  \qquad
  \varepsilon_{nj} \sim \text{i.i.d.\ Gumbel}(0,1),
  \label{eq:psi}
\end{equation}

where $V_{nj}$ is the baseline utility of good $j$ (i.e., the systematic part of $\log\psi_{nj}$), a function of $\Xmat_{nj}$ and $\zvec_n$, and $V_{n0} \equiv 0$ is the location normalisation. The errors are independent across goods and observations, with no random parameters.

The Kuhn-Tucker conditions of the maximisation of \eqref{eq:utility} subject to the budget, with $\lam$ the multiplier of the budget constraint, are:

\begin{align}
  \psi_0 x_0^{\alpha - 1} &= \lam p_0, \label{eq:kt0}\\
  \psi_j \left( \frac{x_j}{\gamma_j} + 1 \right)^{\alpha-1} &= \lam p_j
     \quad \text{if } x_j > 0,
  \qquad
  \psi_j \le \lam p_j \quad \text{if } x_j = 0. \label{eq:ktj}
\end{align}

Inverting \eqref{eq:kt0} and \eqref{eq:ktj} expresses demand as a function of the scalar $\lam$ alone:

\begin{equation}
  x_0(\lam) = \left( \frac{\psi_0}{\lam p_0} \right)^{r},
  \qquad
  x_j(\lam) = \gamma_j\left[ \max\left( \frac{\psi_j}{\lam p_j},\, 1 \right)^{r} - 1 \right],
  \qquad r \equiv \frac{1}{1-\alpha} > 0.
  \label{eq:demand}
\end{equation}

The budget fixes the multiplier:

\begin{equation}
  \Fres(\lam) \;\equiv\; p_0 x_0(\lam) + \sum_{j \in \goods} p_j x_j(\lam) - \Bud
  \;=\; 0.
  \label{eq:budget}
\end{equation}

Since $\Fres$ is continuous and monotonically decreasing in $\lam$ \citep{pinjariComputationallyEfficientForecasting2021}, from $+\infty$ as $\lam \downarrow 0$ to $-\Bud$ as $\lam \to \infty$, \eqref{eq:budget} has exactly one root $\lamstar$, and demand is \eqref{eq:demand} evaluated at $\lamstar$.

The forecasting algorithm of \citet{pinjariComputationallyEfficientForecasting2021} finds $\lamstar$ by enumeration, with no numerical search. It rests on two properties of the MDCEV. Firstly, the price-normalised baseline marginal utility $\psi_j/p_j$ of a consumed good always exceeds that of a good that is not consumed, so that, with the inside goods ordered by $\psi_{(1)}/p_{(1)} \ge \cdots \ge \psi_{(\Ngoods)}/p_{(\Ngoods)}$, the consumed set is a prefix $\consumed = \{(1),\dots,(M)\}$ of that order. Secondly, with $\alpha$ common across goods and the consumed set known, the multiplier is analytic:

\begin{equation}
  \lam(\consumed) = \left(
    \frac{\Bud + \sum_{k \in \consumed} p_k \gamma_k}
         {p_0 (\psi_0/p_0)^{r} + \sum_{k \in \consumed} p_k \gamma_k (\psi_k/p_k)^{r}}
  \right)^{\alpha - 1}.
  \label{eq:lambda-closed}
\end{equation}

The algorithm walks $M = 0, 1, \dots, \Ngoods$ and stops at the first $M$ for which $\lam(\{(1),\dots,(M)\}) > \psi_{(M+1)}/p_{(M+1)}$, with $\psi_{(\Ngoods+1)}/p_{(\Ngoods+1)} \equiv 0$. The enumeration returns the root that a numerical solution of \eqref{eq:budget} would find, since $\Fres$ is piecewise smooth and \eqref{eq:lambda-closed} is its root on the piece that each candidate $M$ selects. Furthermore, wherever no good sits exactly on its switching point (i.e., $\psi_j \ne \lamstar p_j$ for every $j$), the consumed set is locally constant and the multiplier is the smooth expression \eqref{eq:lambda-closed}, so that automatic differentiation through the enumeration returns the derivative of demand with respect to prices and budget. At the switching points demand has a kink, an event of probability zero.

The MDCEV is the case of this framework in which the baseline utility is linear in parameters. In the specification used throughout this paper, it is

\begin{equation}
  V_{nj} = \delta_j + \beta'\Xmat_{nj} + \theta_j'\zvec_n ,
  \label{eq:mdcev}
\end{equation}

with an alternative-specific constant $\delta_j$, attribute coefficients $\beta$ common across goods, and alternative-specific coefficients $\theta_j$ on the characteristics of the individual (since $\zvec_n$ is constant across goods, its effect is identified only against the outside good). Allowing the attribute coefficients to differ across goods gives what is called below the affine model,

\begin{equation}
  V_{nj} = \delta_j + \beta_j'\Xmat_{nj} + \theta_j'\zvec_n ,
  \label{eq:affine}
\end{equation}

which nests \eqref{eq:mdcev} and coincides with it where the data carry no attributes (i.e., $K = 0$). Both are estimated by maximum likelihood. Under the errors \eqref{eq:psi}, the Kuhn-Tucker conditions admit a closed-form likelihood of the observed consumption \citep{bhatMultipleDiscretecontinuousExtreme2008}. Evaluated at the observed bundle, the conditions give:

\[
  W_0 = (\alpha-1)\log x_0 - \log p_0,
  \qquad
  W_j = V_j + (\alpha-1)\log\!\left(\frac{x_j}{\gamma_j}+1\right) - \log p_j,
\]

and the change of variables from the errors to the observed quantities introduces the Jacobian terms $c_0 = (1-\alpha)/x_0$ and $c_j = (1-\alpha)/(x_j+\gamma_j)$. With $\consumed^{+} = \{0\} \cup \consumed$, which has $M + 1$ elements, the log-likelihood of one observation is:

\begin{equation}
  \ln L = -M\ln\sigma
        + \sum_{i \in \consumed^{+}} \ln c_i
        + \ln\!\Bigl( \sum_{i \in \consumed^{+}} \frac{p_i}{c_i} \Bigr)
        + \frac{1}{\sigma}\sum_{i \in \consumed^{+}} W_i
        - (M+1) \ln\!\Bigl( \sum_{k=0}^{\Ngoods} e^{W_k/\sigma} \Bigr)
        + \ln M! .
  \label{eq:loglik}
\end{equation}

Marshallian demand, i.e., equation \eqref{eq:demand} at $\lamstar$, has four properties for any value of $(\psi, \gamma, \alpha)$. Firstly, it adds up: at $\lamstar$, $p_0 x_0 + \sum_{j} p_j x_j = \Bud$ exactly, since \eqref{eq:utility} is strictly increasing in $x_0$ and the budget always binds. Secondly, it is homogeneous of degree zero in prices and budget, since scaling $(p_0, p, \Bud)$ by any $\chi > 0$ leaves the budget set unchanged (i.e., the price of the numeraire is scaled from 1 to $\chi$ as well, since scaling only the prices of the inside goods is a different experiment, under which demand moves). Thirdly, corners are structural: from \eqref{eq:demand}, $x_j = 0$ if and only if $\psi_j \le \lamstar p_j$, so that the number of cornered goods is an output of the model, and, since $\lamstar$ depends on the whole vector $\psi$, the probability of a corner is obtained by simulation over the errors. Finally, demand is monotone in its own price ($\partial x_j / \partial p_j \le 0$, with equality where good $j$ is cornered), since additive separability rules out inferior goods (Section~\ref{sec:lit-kt}).

Hicksian demand $x^{h}(p, u)$ solves $\min_x \, p_0 x_0 + \sum_j p_j x_j$ subject to $U(x) \ge u$. \citet{lloyd-smithNewApproachCalculating2018} shows that the first property of the algorithm carries over to this problem, with the inverse of its multiplier $\lamE$ separating consumed from unconsumed goods:

\begin{equation}
  \frac{\psi_i}{p_i} \;>\; \frac{1}{\lamE} \;>\; \frac{\psi_j}{p_j},
  \qquad i \in \consumed, \quad j \notin \consumed .
  \label{eq:property1}
\end{equation}

With $\alpha$ common across goods, that multiplier has a closed form at any candidate set:

\begin{equation}
  \frac{1}{\lamE(\consumed)}
  \;=\;
  \left[
    \frac{\alpha u + \sum_{i \in \consumed} \gamma_i \psi_i}
         {\psi_0 \left(p_0/\psi_0\right)^{\frac{\alpha}{\alpha-1}}
          + \sum_{i \in \consumed} \gamma_i \psi_i
            \left(p_i/\psi_i\right)^{\frac{\alpha}{\alpha-1}}}
  \right]^{\frac{\alpha-1}{\alpha}} ,
  \label{eq:lamE}
\end{equation}

so that the Hicksian problem is solved by the same sort and stopping rule as the Marshallian one, with $1/\lamE$ in place of $\lam$ \citep{lloyd-smithNewApproachCalculating2018}. With $u$ the utility \eqref{eq:utility} at the Marshallian bundle, the compensating variation of a price change $p \to p'$ is

\begin{equation}
  CV \;=\; e(p', u) - \Bud,
  \qquad
  e(p',u) = p_0 x_0^{h}(p',u) + \sum_j p'_j x_j^{h}(p',u),
  \label{eq:cv}
\end{equation}

which is positive for a price rise (\citealp{lloyd-smithNewApproachCalculating2018} reports the compensating surplus, i.e., \eqref{eq:cv} with the opposite sign).

Two normalisations are imposed, namely 1) $V_0 \equiv 0$, which fixes the location of utility; and 2) $\sigma = 1$, which fixes its scale. With a common $\alpha$ estimated, the likelihood \eqref{eq:loglik} depends on $\alpha$ and $\sigma$ only through $(1-\alpha)/\sigma$ unless prices vary, in which case $\log p_j$ enters with coefficient $-1/\sigma$ and $\sigma$ is identified. \citet{bhatNewFlexibleMultiple2018} notes that $\sigma$ is not estimable in this form without price variation, and that the form with $\sigma = 1$ and the form with $\alpha$ fixed and $\sigma$ free reach essentially identical likelihoods. Even where prices vary, $\sigma = 1$ is held in every model of this paper, so that the MDCEV and the DCC-NN are compared under the same error structure and normalisation.

\subsection{DCC-NN}
\label{sec:dccnn}

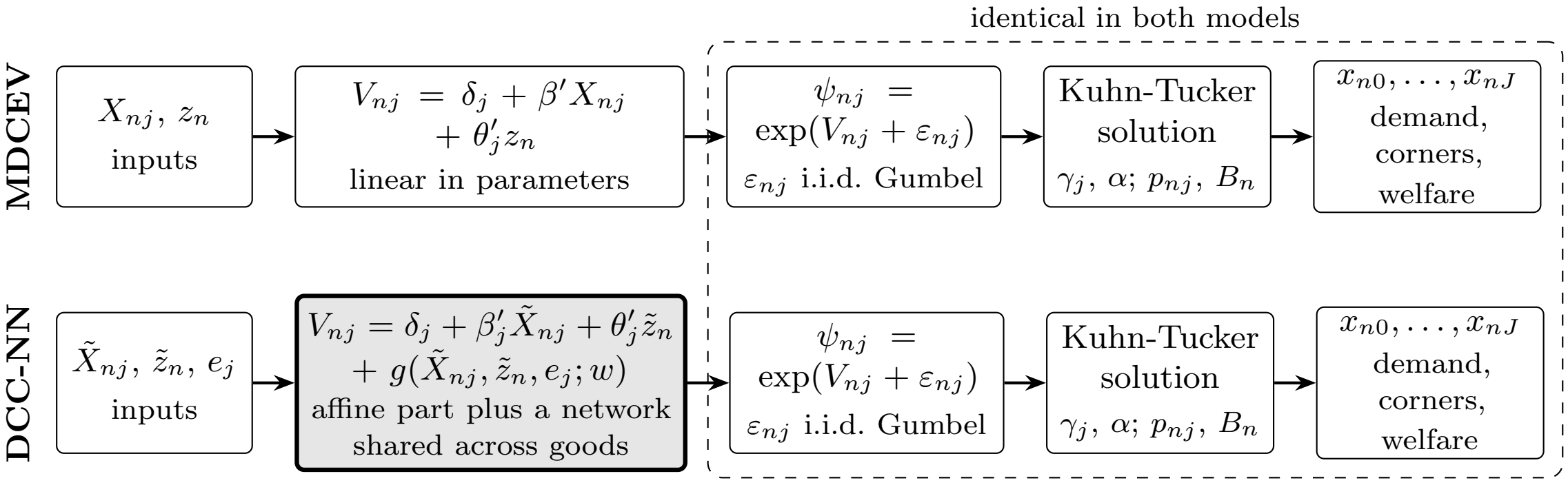
\begin{figure}[htbp]
  \centering
  \begin{adjustbox}{max width=\textwidth}
\begin{tikzpicture}[
    font=\footnotesize,
    box/.style={draw, rounded corners=2pt, align=center, minimum height=1.35cm,
                text width=2.0cm, inner sep=2.5pt},
    vbox/.style={box, text width=3.55cm},
    pbox/.style={box, text width=2.45cm},
    ibox/.style={box, text width=1.7cm},
    xbox/.style={box, text width=2.0cm},
    diff/.style={fill=black!10, very thick},
    arr/.style={-{Stealth[length=2mm]}, thick},
    lab/.style={font=\footnotesize\bfseries, anchor=south, rotate=90},
    node distance=0.4cm and 0.4cm]

  \node[ibox] (in1) {$\Xmat_{nj}$, $\zvec_n$\\[2pt]\scriptsize inputs};
  \node[vbox, right=of in1] (v1)
    {$V_{nj} = \delta_j + \beta'\Xmat_{nj}$\\$+\ \theta_j'\zvec_n$\\[1pt]
     \scriptsize linear in parameters};
  \node[pbox, right=of v1] (psi1) {$\psi_{nj} =$\\$\exp(V_{nj} + \varepsilon_{nj})$\\[2pt]
     \scriptsize $\varepsilon_{nj}$ i.i.d.\ Gumbel};
  \node[box, right=of psi1] (kt1) {Kuhn-Tucker\\solution\\[1pt]
     \scriptsize $\gamma_j$, $\alpha$; $p_{nj}$, $\Bud_n$};
  \node[xbox, right=of kt1] (x1) {$x_{n0}, \dots, x_{n\Ngoods}$\\[2pt]
     \scriptsize demand,\\[-1pt]\scriptsize corners, welfare};
  \node[lab] at ([xshift=-0.12cm]in1.west) {MDCEV};

  \node[ibox, below=1.0cm of in1] (in2) {$\Xs_{nj}$, $\zs_n$, $e_j$\\[2pt]\scriptsize inputs};
  \node[vbox, diff, right=of in2] (v2)
    {$V_{nj} = \delta_j + \beta_j'\Xs_{nj} + \theta_j'\zs_n$\\$+\ g(\Xs_{nj}, \zs_n, e_j; w)$\\[1pt]
     \scriptsize affine part plus a network\\[-1pt]\scriptsize shared across goods};
  \node[pbox, right=of v2] (psi2) {$\psi_{nj} =$\\$\exp(V_{nj} + \varepsilon_{nj})$\\[2pt]
     \scriptsize $\varepsilon_{nj}$ i.i.d.\ Gumbel};
  \node[box, right=of psi2] (kt2) {Kuhn-Tucker\\solution\\[1pt]
     \scriptsize $\gamma_j$, $\alpha$; $p_{nj}$, $\Bud_n$};
  \node[xbox, right=of kt2] (x2) {$x_{n0}, \dots, x_{n\Ngoods}$\\[2pt]
     \scriptsize demand,\\[-1pt]\scriptsize corners, welfare};
  \node[lab] at ([xshift=-0.12cm]in2.west) {DCC-NN};

  \foreach \r in {1,2} {
    \draw[arr] (in\r) -- (v\r);
    \draw[arr] (v\r) -- (psi\r);
    \draw[arr] (psi\r) -- (kt\r);
    \draw[arr] (kt\r) -- (x\r);
  }

  \node[draw, dashed, rounded corners=4pt, inner sep=5pt,
        fit=(psi1) (x1) (psi2) (x2)] (shared) {};
  \node[anchor=south, font=\scriptsize] at (shared.north)
    {identical in both models};
\end{tikzpicture}
\end{adjustbox}
  \caption{The MDCEV (top) and the DCC-NN (bottom). Both share the stochastic
  baseline marginal utility \eqref{eq:psi}, the satiation parameters
  \eqref{eq:satiation} and the Kuhn-Tucker solution
  \eqref{eq:demand}--\eqref{eq:lambda-closed}, which receives prices and budget.
  They differ only in the baseline utility $V_{nj}$: linear in parameters in the
  MDCEV \eqref{eq:mdcev}, and the affine model plus a network $g$ shared across
  goods in the DCC-NN \eqref{eq:heads}.}
  \label{fig:architecture}
\end{figure}

The DCC-NN replaces the baseline utility of the MDCEV by the affine model \eqref{eq:affine} plus one neural network shared across goods:

\begin{equation}
  V_{nj} = \delta_j + \beta_j'\Xs_{nj} + \theta_j'\zs_n
           + g\bigl(\Xs_{nj}, \zs_n, e_j;\, w\bigr),
  \label{eq:heads}
\end{equation}

where $\Xs_{nj}$ and $\zs_n$ are the standardised attributes and characteristics, and $e_j \in \{0,1\}^{\Ngoods}$ is the indicator vector of good $j$ (i.e., a vector of zeros with a one in position $j$), which tells the network which good it evaluates. The term $g : \Reals^{K + L + \Ngoods} \to \Reals$ is a feed-forward network with hyperbolic tangent activations in its hidden layers, a linear output layer with one unit and weights $w$, applied to each pair $(n, j)$. Everything else is the framework of Section~\ref{sec:framework}: the satiation parameters are \eqref{eq:satiation}, the errors are \eqref{eq:psi} with $\sigma = 1$, and the likelihood, demand and welfare are \eqref{eq:loglik} to \eqref{eq:cv}. The network hence enters the model through $V$ alone. Figure~\ref{fig:architecture} contrasts the two models.

The form \eqref{eq:heads} has five features. Firstly, a single $g$ serves every good, and the indicator $e_j$ lets it take a different form for each good. A term common to all goods (e.g., an interaction between an attribute and a characteristic that acts alike on every good) is hence learned once from every observation of every good. Since $e_j$ is an input, the weights that the first hidden layer gives to $e_j$ act as a bias of that layer specific to each good, while every other weight of $g$ is common to all goods, so that the number of weights of $g$ grows with $\Ngoods$ only through that layer. Without $e_j$, $g$ would be the same function for every good, and where the data carry no attributes it would add the same value to the baseline utility of every inside good. Secondly, $g$ reads $\Xmat_{nj}$ and never $\Xmat_{nk}$ for $k \neq j$, so that the baseline utility of each good depends on its own attributes alone, as regularity (i.e., the probability of choosing an alternative does not increase when the choice set is expanded) requires (Section~\ref{sec:lit-nn}), and utility stays additively separable across goods. Thirdly, attributes and characteristics enter one network, so that they interact, which is the part of the baseline utility that \eqref{eq:mdcev} and \eqref{eq:affine} cannot represent. Fourthly, prices are not an input of $g$. They enter only through the budget constraint, where $p_j$ divides $\psi_j$ in \eqref{eq:demand} with no parameter, so that the fungibility of money (i.e., a unit of expenditure is valued identically wherever it is spent) holds by construction, with no tying of weights as in \citet{hernandezEconomicallyconsistentDiscreteChoice2024}, and homogeneity of degree zero is preserved. Finally, the output layer of $g$ starts at zero, so that every training run starts at the affine model and departs from it only where the data move it.

Removing $g$ from \eqref{eq:heads} gives the affine model, and restricting its attribute coefficients to be common across goods gives the MDCEV, so that the models form a chain:

\begin{equation}
  \underbrace{\text{MDCEV, common }\beta}_{\text{benchmark}}
  \;\subset\;
  \underbrace{\text{affine model}, \beta_j}_{\text{alternative-specific}}
  \;\subset\;
  \underbrace{\text{DCC-NN}}_{\text{shared network } g}.
  \label{eq:chain}
\end{equation}

Since the DCC-NN changes only how $V$ depends on $\Xmat_{nj}$ and $\zvec_n$, the four properties of Marshallian demand (adding-up, homogeneity of degree zero, structural corners and own-price monotonicity), the closed-form multipliers and the compensating variation hold at every value of its parameters, including at any point of training, and nothing has to be learned or penalised to obtain them.

What is identified in \eqref{eq:heads} is the function $V$, and not its parts. The affine part and $g$ overlap, since $g$ can approximate an affine map of its inputs and, through $e_j$, a constant per good, so that the split of $V$ between them is not identified while their sum is. The weights $w$ are not identified either: the likelihood is unchanged by permuting the hidden units of $g$ or by rescaling one layer against the next. Any reported effect of the DCC-NN is hence a property of the fitted function $V$ or of quantities derived from it (e.g., demand, elasticities, welfare), and never of $w$ or of the affine coefficients.

The satiation parameters of the DCC-NN are those of the MDCEV (i.e., $\gamma_j$ a constant per good and $\alpha$ a scalar common across goods), and $\alpha$ is common across goods for two reasons. Firstly, an $\alpha_j$ estimated for each good together with $\gamma_j$ meets the difficulty of disentangling their effects noted in Section~\ref{sec:framework}. Secondly, an $\alpha_j$ that differs across goods removes the closed-form multipliers \eqref{eq:lambda-closed} and \eqref{eq:lamE}, so that both the Marshallian and the Hicksian problem require a numerical search \citep{pinjariComputationallyEfficientForecasting2021,lloyd-smithNewApproachCalculating2018}.

In summary, the DCC-NN rests on four assumptions: 1) additive separability of utility across goods; 2) i.i.d.\ Gumbel errors, with no random parameters and no correlation across alternatives; 3) a satiation curvature common to all goods, with constant satiation parameters; and 4) the normalisation $\sigma = 1$, with $\alpha$ estimated. It relaxes only the parametric form of the baseline utility. Section~\ref{sec:limits} states what each assumption bounds.
\section{Experimental setup}
\label{sec:setup}

The DCC-NN is compared with the MDCEV on generated data, whose true model is known, and on observed data, whose true model is unknown. Below, the setup is presented in three parts. Section~\ref{sec:data} describes the data, Section~\ref{sec:training} the development of the DCC-NN on each dataset (i.e., its training protocol), and Section~\ref{sec:design} the comparison of models (i.e., the models compared, the metrics and the inference).

\subsection{Data}
\label{sec:data}
\label{sec:principle}
\label{sec:synthetic}
\label{sec:pairs}

Three kinds of data are used: 1) \emph{synthetic} data, in which the characteristics, attributes, prices, budgets and choices are all generated; 2) \emph{pseudo-synthetic} data, in which the characteristics, prices and budgets of an observed dataset are kept row by row and only the choices are generated; and 3) the \emph{observed} data from which each pseudo-synthetic dataset is built, namely data on time use, outdoor recreation (CNS) and household food expenditure (EPF). The rows of every dataset are split at random into training rows ($80\%$), on which every model is estimated, and test rows ($20\%$), on which the models are compared.

Every generated dataset is drawn from a known model (the \emph{truth}). In one synthetic dataset the truth is the MDCEV \eqref{eq:mdcev} (the \emph{comparator}) itself, whereas in all the others it departs from the comparator by a term that the comparator cannot represent. The truth follows the framework of Section~\ref{sec:framework} with i.i.d.\ Gumbel errors, $\sigma = 1$ and $0 < \alpha < 1$, so that the truth and the comparator share the error structure, the normalisation and the solution of the consumer's problem, and differ only in that term, which enters the baseline utility or, in two synthetic datasets, the satiation parameters as well. How far the truth departs from the comparator is measured by the \emph{gap}, i.e., the log-likelihood per observation of the training rows under the truth minus that under the comparator fitted on the same rows. The coefficients of the term that the comparator cannot represent are scaled so that the gap is about $0.10$ on every dataset that has such a term, and hence all of them carry a misspecification of the same size. This value is a choice of design, 20 times the threshold of Section~\ref{sec:design} below which a difference is read as not relevant. Furthermore, a common constant is added to every $\delta_j$, so that the median share of the budget spent on the outside good ($x_0/\Bud$) is about $0.80$, close to that of the observed time-use and EPF data ($0.79$ and $0.77$, against $0.96$ in the CNS data). Appendix~\ref{app:dgp} details the calibration and reports the values realised on each dataset.

Eight synthetic datasets are generated, each with $\Nobs = 10{,}000$ rows (8,000 for training and 2,000 for test) and, in all but one of them, $\Ngoods = 4$ inside goods. Each good carries $K = 3$ standard normal attributes, and each individual carries $L = 4$ characteristics, namely three standard normal variables and one binary variable with probability $0.5$. The first two attributes of a good have a correlation of $0.3$, and so does each pair of the continuous characteristics, since the attributes of a good, like the characteristics of an individual, are seldom independent of one another in observed data. Prices are drawn with equal probability from $\{1, \dots, 5\}$, and budgets from a lognormal distribution with median 100 and a standard deviation of $1.5$ on the log scale. The truths are built in steps from the MDCEV. In the first dataset, \dsNull{}, the truth is \eqref{eq:mdcev} itself, so that the comparator is correctly specified and the network of the DCC-NN has nothing to learn. The second dataset, \dsInteraction{}, is the base case of the remaining ones, and adds to the truth of \dsNull{} one interaction between an attribute and a characteristic, shared across goods:

\begin{equation}
  V_{nj} = \delta_j + \beta'\Xs_{nj} + \theta_j'\zs_n
           + \omega \tanh\bigl(2\tilde{z}_{n1}\bigr)\tilde{X}_{nj1},
  \label{eq:truth-base}
\end{equation}

with $\gamma_j$ constant per good, $\alpha = 0.50$ and $\sigma = 1$, as in \dsNull{}. The last term of \eqref{eq:truth-base} makes the marginal utility of the first attribute depend on the first characteristic (i.e., taste heterogeneity in observables), and it is the only difference between the base case and the MDCEV.

Table~\ref{tab:synthetic} lists the eight synthetic datasets and what each of them tests. Each of the six that follow \dsInteraction{} changes one feature of the base case and keeps the last term of \eqref{eq:truth-base}. Five of them add a second source of misspecification to this term, and the two sources are scaled so that each accounts for about half of the gap, since a total of $0.10$ alone would leave the share of each source undetermined. Specifically, the added source is first scaled to a gap of $0.05$ on its own, and $\omega$ is then scaled until the total gap is $0.10$. The sixth, \dsSixteen{}, changes the number of goods instead, so that the term of the base case is its only source of misspecification.

\begin{table}[htbp]
  \centering
  \caption{Synthetic datasets}
  \label{tab:synthetic}
  \small
  \begin{tabularx}{\textwidth}{@{}l>{\hsize=1.15\hsize}L>{\hsize=0.85\hsize}L@{}}
    \toprule
    Dataset & Change against the base case & What it tests \\
    \midrule
    \dsNull{} &
      no interaction term ($\omega = 0$), i.e., the MDCEV \eqref{eq:mdcev} &
      whether the DCC-NN adds structure where the comparator is correctly
      specified \\
    \dsBase{} &
      none, i.e., the base case \eqref{eq:truth-base} &
      whether the DCC-NN recovers one smooth term that the comparator omits \\
    \dsNonlinear{} &
      $V_{nj}$ gains
      $\phi\tanh(\tilde{X}_{nj2}\tilde{X}_{nj3}) + \rho(\tilde{X}_{nj1}^2 - 1)
      + \kappa\,\varsigma(\tilde{z}_{n2})(\tilde{X}_{nj3}^2 - 1)
      + \nu\sin(\pi\tilde{X}_{nj1})\tanh(\tilde{z}_{n3})$ &
      a more complex baseline utility (complementarity between attributes,
      non-constant returns, heterogeneous curvature) \\
    \dsNetwork{} &
      as \dsNonlinear{}, plus $\zeta\,\hat{g}(\Xs_{nj}, \zs_n)$ &
      a baseline utility that contains a network \\
    \dsSpecific{} &
      attribute coefficients that differ across goods, $\beta_j$ in place of
      $\beta$ &
      a misspecification that the affine model \eqref{eq:affine} represents
      exactly \\
    \dsSixteen{} &
      $\Ngoods = 16$ inside goods &
      the number of goods \\
    \dsGamma{} &
      $\gamma_{nj} = \exp(\log\gamma_j + s\, h_j\, \tilde{z}_{n2})$, with
      $h_j = (1, -1, 1, -1)$ &
      a translation parameter that depends on a characteristic \\
    \dsAlpha{} &
      $\alpha_n = \varsigma(a_1\tilde{z}_{n1} + a_2\tilde{z}_{n2})$, median $0.50$ &
      a satiation curvature that depends on characteristics \\
    \bottomrule
  \end{tabularx}
  \tabnotes{Each dataset below \dsInteraction{} adds to the base case \eqref{eq:truth-base}
  the change stated, and keeps its interaction term. Tildes mark standardised
  covariates, $\varsigma(\cdot)$ is the logistic function and $\hat{g}$ a fixed
  network. The coefficients are in Appendix~\ref{app:dgp}.}
\end{table}

\dsNonlinear{} and \dsNetwork{} raise the complexity of the baseline utility in two steps, the second keeping every term of the first. \dsNonlinear{} adds an interaction between two attributes, a quadratic return to the first attribute, a curvature in the third attribute whose size depends on the second characteristic, and a non-monotone response to the first attribute whose size depends on the third characteristic. \dsNetwork{} adds a feed-forward network with six hyperbolic tangent units and fixed weights, which reads $\Xs_{nj}$ and $\zs_n$ and is shared across goods. Every term is built from the attributes of good $j$ and the characteristics of the individual, as the regularity of Section~\ref{sec:dccnn} requires. \dsSpecific{} gives each good its own attribute coefficients, a part of the truth that the affine model represents exactly, while the term of the base case lies outside it. About half of its gap hence lies within the affine model, which is the smallest candidate of the search of the DCC-NN (Section~\ref{sec:training}). \dsSixteen{} raises the number of goods to 16, with constants, coefficients and translation parameters drawn on the ranges of the base case, and the median budget scaled with the sum of the translation parameters, so that the share of cornered goods does not collapse as goods are added. Finally, \dsGamma{} and \dsAlpha{} add a misspecification of satiation to that of the baseline utility, through a translation parameter that shifts with the second characteristic (in opposite directions for alternate goods) and a satiation curvature that follows a logistic function of the first two characteristics. Since the DCC-NN holds $\gamma_j$ and $\alpha$ constant, on these two datasets the truth lies outside its class, as it lies outside the comparator's. Both datasets hence measure how much of a misspecified satiation a flexible baseline utility absorbs.

Regarding the observed data, each dataset is paired with a pseudo-synthetic one, called its \emph{twin}. The twin keeps every row of the observed data (i.e., its characteristics, prices, budget and assignment to training or test rows) and replaces the observed choices by choices drawn from a known truth. Hence, the two differ in their choices alone, and the result on the twin, where the truth is known, sets how the result on the observed data is read. None of the three observed datasets carries attributes of the goods ($K = 0$), so that $g$ reads $\zs_n$ and $e_j$ alone. The truth of each twin is the class of the comparator (a constant and a coefficient on every characteristic per good, constant $\gamma_j$, $\alpha = 0.50$ and $\sigma = 1$) plus the term $\omega_j\tanh(2\tilde{z}_{n,\text{age}})\,\tilde{z}_{nb}$, where age is the one continuous characteristic that the three datasets share and $z_b$ is a second characteristic of each dataset. Here $\omega_j$ is alternative-specific, since a term in the characteristics alone that is common to all goods would only move the margin between the inside goods and the outside good. As on the synthetic data, the added term is scaled until the gap is $0.10$, so that the twins carry a misspecification of the same size. Finally, since $\gamma_j$ is in the units of the quantity of each good (e.g., hours or days), its values are drawn on the range of the base case and then rescaled to the units of each dataset (Appendix~\ref{app:dgp}).

Three observed datasets and their twins are used, which differ in their size and in whether prices and budgets vary (Table~\ref{tab:data}). Firstly, the \emph{time-use} data come from a survey conducted in the UK \citep{calastriWeWantIt2020}, are distributed as example data with Apollo \citep{hessApolloFlexiblePowerful2019a}, and consist of 2,826 person-days of 447 respondents, with the hours of a day allocated among five activities and an outside good (time at home and travelling), with a budget of 24 hours and every price equal to one. The characteristics are sex, age, full-time employment and a weekend indicator, and $z_b$ in the twin is sex. The 565 test rows are drawn by row, so that the days of one person can fall on both sides of the split. Without price variation only $(1-\alpha)/\sigma$ is identified (Section~\ref{sec:framework}), and the compensating variation and the elasticities rest wholly on the functional form, so that they are not reported for the observed time-use data. Secondly, the \emph{CNS} data are a subsample of 2,000 respondents of the 2012 Canadian Nature Survey, analysed by \citet{lloyd-smithEconomicBenefitsRecreation2021}. They record the days spent in 17 outdoor recreation activities, with participation costs that vary across activities and individuals as prices, and annual income as the budget. The characteristics are an urban indicator, an age index and a university indicator, and $z_b$ in the twin is the university indicator. Thirdly, the \emph{EPF} data are the food block of the ninth Encuesta de Presupuestos Familiares, the household budget survey of the national statistics office of Chile \citep{ineEncuestaPresupuestosFamiliares2022}. They record the quantities that 14,916 households purchased of 16 classes of food, valued at prices that vary across 79 strata, with total monthly household expenditure as the budget and the remainder as the outside good. The 11 characteristics describe the composition of the household, its head, the socioeconomic group of the neighbourhood and the macrozone, and $z_b$ in the twin is household size. Prices vary across strata by a residual spread of about 6\% once the part collinear with the socioeconomic composition of the strata and with the macrozone is removed, so that the compensating variation and the elasticities of the observed EPF data are predictions that extrapolate beyond the data. Finally, the rows of the CNS and EPF data are not weighted by the sampling design, and the zeros of the EPF purchase diary are read as corners.

\begin{table}[htbp]
  \centering
  \caption{Size and dimensions of the datasets}
  \label{tab:data}
  \small
  \setlength{\tabcolsep}{4pt}
  \begin{tabularx}{\textwidth}{@{}Xlrrrrrrcc@{}}
    \toprule
    & & \multicolumn{3}{c}{Rows} & & & & \multicolumn{2}{c}{Varies} \\
    \cmidrule(lr){3-5} \cmidrule(l){9-10}
    Dataset & Kind & Train & Test & Validation & $\Ngoods$ & $K$ & $L$ &
      Prices & Budget \\
    \midrule
    \dsNull{}   & synthetic & 8,000 & 2,000 & 1,600 & 4  & 3 & 4 & yes & yes \\
    \dsBase{}   & synthetic & 8,000 & 2,000 & 1,600 & 4  & 3 & 4 & yes & yes \\
    \dsNonlinear{}   & synthetic & 8,000 & 2,000 & 1,600 & 4  & 3 & 4 & yes & yes \\
    \dsNetwork{}   & synthetic & 8,000 & 2,000 & 1,600 & 4  & 3 & 4 & yes & yes \\
    \dsSpecific{} & synthetic & 8,000 & 2,000 & 1,600 & 4  & 3 & 4 & yes & yes \\
    \dsSixteen{}     & synthetic & 8,000 & 2,000 & 1,600 & 16 & 3 & 4 & yes & yes \\
    \dsGamma{}  & synthetic & 8,000 & 2,000 & 1,600 & 4  & 3 & 4 & yes & yes \\
    \dsAlpha{}  & synthetic & 8,000 & 2,000 & 1,600 & 4  & 3 & 4 & yes & yes \\
    \midrule
    Time use, twin        & pseudo-synthetic & 2,261 & 565 & 452 & 5 & 0 & 4 & no & no \\
    Time use, observed    & observed         & 2,261 & 565 & 452 & 5 & 0 & 4 & no & no \\
    CNS, twin             & pseudo-synthetic & 1,600 & 400 & 320 & 17 & 0 & 3 & yes & yes \\
    CNS, observed         & observed         & 1,600 & 400 & 320 & 17 & 0 & 3 & yes & yes \\
    EPF, twin             & pseudo-synthetic & 11,932 & 2,984 & 2,386 & 16 & 0 & 11 & yes & yes \\
    EPF, observed         & observed         & 11,932 & 2,984 & 2,386 & 16 & 0 & 11 & yes & yes \\
    \bottomrule
  \end{tabularx}
  \tabnotes{Validation rows are drawn from the training rows by the protocol of
  Section~\ref{sec:training}. The columns $\Ngoods$, $K$ and $L$ give the numbers of inside
  goods, attributes per good and characteristics. Each twin shares its
  rows, covariates, prices and budget with the observed dataset of its pair.}
\end{table}

\subsection{Development of the DCC-NN}
\label{sec:training}

The DCC-NN is developed separately on each dataset, by a protocol that selects the hidden layers of $g$ and a penalty $\pen$ on its weights, and then estimates the selected model. Each combination of hidden layers and penalty is called a \emph{candidate}. Only $g$ is searched, since $\gamma_j$ and $\alpha$ are constants and $\sigma = 1$ in every candidate. Below, the training of a model is described first, and then the three steps of the protocol.

Within the training rows, a validation set of $20\%$ is drawn once per dataset and shared by every candidate and run, and the candidates are trained on the remaining $80\%$. The attributes $\Xmat_{nj}$ and the continuous characteristics in $\zvec_n$ are standardised on all the training rows (each attribute with one mean and one standard deviation for all goods), while binary characteristics and the indicators $e_j$ are left at $0/1$. The quantities in money or quantity units ($p_{nj}$, $\Bud_n$, $x_{n0}$ and $x_{nj}$) are never rescaled, since they are tied to one another by adding-up and homogeneity of degree zero.

Each training run maximises an objective function with the Adam algorithm \citep{kingmaAdamMethodStochastic2014}, with a step size of $0.001$, decay rates of $0.9$ and $0.999$, and a constant of $10^{-8}$. This objective function is:

\begin{equation}
  \frac{1}{|b|} \sum_{n \in b} \ln L_n \;-\; \pen \sum_{l} \lVert W_l \rVert^2 ,
  \label{eq:objective}
\end{equation}

where $b$ is a mini-batch of $\min(200, n_{\text{train}})$ rows, $\ln L_n$ is \eqref{eq:loglik} with $\sigma = 1$, and the sum runs over the weight matrices $W_l$ of $g$ (biases excluded). Since the affine part, $\gamma_j$ and $\alpha$ are not penalised, the penalty shrinks $g$ towards the affine model. Furthermore, the likelihood enters as a mean over the batch, so that $\pen$ weighs the same against one observation whatever the size of the sample. At the start of each run, the weights of each layer of $g$ and the coefficients $\beta_j$ and $\theta_j$ are drawn from a uniform distribution on $\pm\sqrt{6/(q_{\text{in}} + q_{\text{out}})}$, where $q_{\text{in}}$ and $q_{\text{out}}$ are the numbers of inputs and outputs of the layer (for $\beta_j$ and $\theta_j$, $K + L$ and one), and the biases and the constants $\delta_j$ are set to zero. There are three exceptions: the output layer of $g$ starts at zero (Section~\ref{sec:dccnn}), $\gamma_j$ starts at the median positive consumption of good $j$, and $\alpha$ starts at zero. Except in the final refit, training stops early: the validation log-likelihood per observation is computed at the end of every epoch, the run ends after 50 consecutive epochs without an improvement larger than $10^{-6}$ (or at 5,000 epochs), and the weights of the best epoch are restored. Early stopping is part of the estimator, since maximising the training likelihood of a network to exhaustion need not reach a stationary point, and a ranking of candidates by their training likelihood need not agree with their ranking out of sample. The DCC-NN is trained in double precision with PyTorch 2.13.0 \citep{paszkePyTorchImperativeStyle2019} on the CPU of a laptop (Apple M5 Pro, 15 cores and 24 GB of memory), with 15 runs in parallel.

Every candidate is trained $\Nruns = 50$ times, from different initialisations and orders of the mini-batches, under 50 seeds shared by every candidate and dataset. Each candidate is estimated by the ensemble of its 50 runs, i.e., for each row and good, the mean across runs of $V_{nj}$, of $c_j$ and of $a$, with the links \eqref{eq:satiation} applied after the mean. Such an ensemble is hence one model of the class of Section~\ref{sec:dccnn}, so that demand and welfare are computed on it unchanged.

With these elements, the protocol has three steps:
\begin{enumerate}[label=\arabic*.]
  \item \emph{Topology.} The candidates are ten topologies of the hidden layers of $g$, namely no network (i.e., the affine model \eqref{eq:affine}), one layer of 2, 3, 4, 8, 16, 32 or 64 units, and two layers of 16 or 32 units each. Each candidate is trained at $\pen = 0$ and scored by the validation log-likelihood of its ensemble. If the best candidate is one of the two widest, the grid is extended in its direction (the width doubled), at most twice, after which the rule below is applied to the candidates trained. The topology is selected by a rule of parsimony, namely the candidate with the fewest parameters whose validation log-likelihood lies within $0.005$ per observation of the best one. Only the validation rows enter this choice, and not the test rows.
  \item \emph{Penalty.} The chosen topology is trained at each $\pen \in \{10^{-4}, 3\cdot 10^{-4}, 10^{-3}, 3\cdot 10^{-3}, 10^{-2}, 3\cdot 10^{-2}\}$, $\pen = 0$ being the ensemble of step 1, and the value whose ensemble has the highest validation log-likelihood is selected (a tie keeping the smaller value). The grid of $\pen$ is extended by a factor of 3, at most twice, if its largest value is selected, and the affine model skips this step.
  \item \emph{Refit.} The selected configuration is trained again on all the training rows, under the same 50 seeds and the selected $\pen$, for exactly $\Estar$ epochs, with no early stopping. This number is the median of the best epochs of the 50 runs of the selected configuration (i.e., the chosen topology at the selected $\pen$), so that the number of epochs takes over from the validation set as the control of complexity. The ensemble of the 50 refitted runs is the estimate of the DCC-NN.
\end{enumerate}

\subsection{Model comparison}
\label{sec:design}
\label{sec:inference}
\label{sec:evaluation}
\label{sec:predict}

This subsection describes how the DCC-NN is compared with other models, i.e., the models compared, the metrics, the simulation of the predictions that they require, and the reading of the differences between models.

On each dataset, the DCC-NN is compared with up to three models, on the same rows and simulation draws: 1) the truth, i.e., the model that generated the data, at its true parameters, where it is known; 2) the comparator, i.e., the MDCEV \eqref{eq:mdcev} with $\sigma = 1$, estimated by maximum likelihood on all the training rows with the Apollo package for R \citep{hessApolloFlexiblePowerful2019a}; and 3) the correct specification, i.e., the MDCEV with the specification that generated the data, estimated in the same way, where a truth exists (on \dsNull{}, it is the comparator itself). The correct specification knows the form of each term of the truth, and estimates its coefficients (e.g., $\omega_j$ per good on the twins, the shift of $\log\gamma_j$ on \dsGamma{}, the coefficients of $\alpha_n$ on \dsAlpha{}, and the scale $\zeta$ of the fixed network of \dsNetwork{}). Hence, its gap to the truth is due to estimation on a finite sample alone, while the rest of the comparator's gap is due to its misspecification.

The models are compared by seven families of metrics, A to G, each computed on the test rows. Where a truth exists, families B, F and G measure how each model recovers it. The families are as follows:

\begin{itemize}
  \item \emph{A. Likelihood.} The log-likelihood \eqref{eq:loglik} summed over the rows, with $\sigma = 1$, and the paired difference between any two models. Where a truth exists, its log-likelihood is the reference against which the gap of every model is measured.
  
  \item \emph{B. Recovery of the baseline utility and of satiation.} The root mean square error (RMSE) of $\hat{V}_{nj}$ against the true $V_{nj}$ over all pairs $(n, j)$, divided by the standard deviation of the true $V_{nj}$, and their Pearson correlation; the bias and the RMSE of $\hat{\alpha}$, taken row by row where the true $\alpha$ varies; and the RMSE of $\hat{\gamma}_j$, over rows and goods where the true $\gamma$ varies. The DCC-NN is assessed on $V$, the object that Section~\ref{sec:dccnn} identifies, and never on its weights.
  
  \item \emph{C. Continuous margin.} The RMSE and the mean absolute error (MAE) of expected demand against the observed quantities of the inside goods.
  
  \item \emph{D. Discrete margin.} The corner probability \eqref{eq:corner} compared with the observed corner indicator by its Brier score, beside a reference model that predicts for each good its share of corners in the training rows.
  
  \item \emph{E. Bundle.} With a good predicted as consumed where $\widehat{\Prob}(x_{nj} = 0) < 0.5$, the share of rows whose predicted consumed set equals the observed one (exact-bundle accuracy).
  
  \item \emph{F. Welfare.} The compensating variation of price rises of $3\%$, $5\%$, $10\%$, $30\%$, $50\%$ and $100\%$ and price falls of $3\%$, $5\%$, $10\%$, $30\%$ and $50\%$, applied to every inside good at once (eleven scenarios). Where a truth exists, the per-row expectation of each model's compensating variation over the draws is compared with that of the truth on the same draws, by its RMSE divided by the standard deviation of the truth's, and by the share of rows on which it departs from that of the truth by a factor of $1.25$ or more, for the price rise of $30\%$. On observed data, the median across rows of the per-row expectation is reported, both with the unconditional draws described below and with draws conditional on the observed bundle.
  
  \item \emph{G. Elasticities.} The own-price and income elasticities \eqref{eq:elasticities}, aggregated over rows by their demand-weighted mean, $\sum_n e_{nkm}\,\widehat{\Expect}[x_{nk}] / \sum_n \widehat{\Expect}[x_{nk}]$, i.e., the elasticity of total expected demand. Where a truth exists, their recovery is measured per good by the RMSE weighted by the truth's expected demand of the good that responds,
  
  \begin{equation}
    \text{RMSE}_k = \left( \frac{\sum_n \varpi_{nk} (\hat{e}_{nk} - e_{nk})^2}{\sum_n \varpi_{nk}} \right)^{1/2},
    \qquad
    \varpi_{nk} = \Expect^{\text{truth}}[x_{nk}],
    \label{eq:weighted}
  \end{equation}
  
  with $e_{nk}$ the truth's elasticity and $\hat{e}_{nk}$ the model's, so that rows on which the truth barely consumes the good (whose elasticities are extreme) carry little weight. A row of nearly no weight can still dominate the figure where a model, or the truth itself, predicts a demand near zero, and such goods are reported and not interpreted. A regularity battery (expected signs, the aggregations of Engel and Cournot, and homogeneity of degree zero) is reported in Appendix~\ref{app:regularity}.
\end{itemize}

Families C to G require predictions of each model, namely expected demand, corner probabilities, elasticities and the compensating variation. Since demand depends on errors that are not observed, these predictions are obtained by simulation. For each row, $\Ndraw = 1{,}000$ vectors of Gumbel errors are drawn unconditionally (i.e., without conditioning on the observed choice), and the consumer's problem \eqref{eq:budget} is solved for each of them, which gives the predicted distribution of demand. These draws are shared by every model on a dataset, so that differences between models are not confounded with simulation noise. Expected demand $\widehat{\Expect}[x_{nk}] = \Ndraw^{-1}\sum_{d} x_{nk}(\psi_n^{(d)})$ is the point prediction, and, with $\Ndraw_{nj}$ the number of draws in which good $j$ is cornered, the corner probability is:

\begin{equation}
  \widehat{\Prob}(x_{nj} = 0) = \frac{\Ndraw_{nj} + 0.5}{\Ndraw + 1},
  \qquad
  \Ndraw_{nj} = \sum_{d=1}^{\Ndraw}
    \mathbf{1}\bigl\{ \psi_{nj}^{(d)} \le \lamstar\bigl(\psi_n^{(d)}\bigr) p_{nj} \bigr\},
  \label{eq:corner}
\end{equation}

which keeps the probability strictly between 0 and 1. Elasticities are those of expected demand with respect to prices and budget,

\begin{equation}
  e_{nkm} = \frac{\partial \Expect[x_{nk}]}{\partial p_{nm}}\,
            \frac{p_{nm}}{\Expect[x_{nk}]},
  \qquad
  \eta_{nk} = \frac{\partial \Expect[x_{nk}]}{\partial \Bud_n}\,
              \frac{\Bud_n}{\Expect[x_{nk}]},
  \qquad k = 0,\dots,\Ngoods,\ m = 1,\dots,\Ngoods ,
  \label{eq:elasticities}
\end{equation}

since draw by draw the ratio is $0/0$ wherever the good is cornered. Differentiating the simulated mean gives the mean of the exact derivatives of demand draw by draw, computed by automatic differentiation through the enumeration (Section~\ref{sec:framework}), and a row on which no draw consumes good $k$ has its elasticities set to zero. The compensating variation \eqref{eq:cv} is computed per draw and per row by the algorithm of \citet{lloyd-smithNewApproachCalculating2018}, described in Section~\ref{sec:framework}.

Two models are compared by the difference of a metric on the same test rows, with a paired bootstrap interval. The test rows are resampled $\Nboot = 1{,}000$ times, the difference is computed on each resample, and the interval is the $95\%$ percentile interval of these differences. Since nothing is refitted or simulated again on a resample, the interval treats the fitted models and the simulation draws as fixed, so that it measures the variability of the comparison across test rows, and not the sampling variability of the estimators. A difference of log-likelihoods is reported both as a sum over the $\Nobs$ test rows and per observation, and it is read by the following rule: 1) \emph{not distinguished}, where the paired interval includes zero; 2) \emph{not relevant}, where the interval excludes zero and the difference is below $0.005$ per observation in absolute value; and 3) \emph{relevant}, where the interval excludes zero and the difference is at least $0.005$ per observation. This threshold is the same that is used to select the hidden layers of $g$ (Section~\ref{sec:training}), so that a gain too small to justify a larger network is not read as relevant when two models are compared. Every other difference is reported with its paired interval and read descriptively. Finally, no standard errors are reported for the DCC-NN, since it is not a maximum likelihood estimator (i.e., its hidden layers, penalty and number of epochs are selected on validation rows). The spread across its 50 runs is not a measure of sampling uncertainty either, since the runs use the same data and differ only in their starting values and in the order of the mini-batches.

\section{Results}
\label{sec:results}

This section compares the DCC-NN with the MDCEV in two parts. Section~\ref{sec:res-synthetic} presents the synthetic datasets, where the truth is known and its departure from the MDCEV is set by design. Section~\ref{sec:res-pairs} presents the twins and the observed data, where the result on each twin is a reference for that on its observed data. In both parts, the model selected for the DCC-NN is reported first, then the log-likelihood, and finally what each model recovers or predicts (e.g., the baseline utility, welfare measures and elasticities).

\subsection{Synthetic data}
\label{sec:res-synthetic}

Table~\ref{tab:res-topology} reports the model that the protocol of Section~\ref{sec:training} selects on each synthetic dataset. On \dsNull{}, where the comparator is itself the correct specification, it selects no network, i.e., the affine model \eqref{eq:affine}. The DCC-NN hence adds no structure on the one dataset where there is none to learn. On the other datasets it selects a network, whose size does not follow the complexity of the truth. On \dsInteraction{}, \dsNonlinear{} and \dsNetwork{} the rule of parsimony selects $g$ with one hidden layer of 8 units (142 parameters), while the best candidate on validation is $g$ with two layers of 16 units (518 parameters), and five, six and six candidates lie within the tolerance of the rule ($0.005$ per observation), respectively. In other words, a network is needed on the three datasets, since the affine model fits the validation rows worse than the best candidate by more than this tolerance. However, a large network is not needed, since the larger ones improve on that of 8 units by less than this tolerance. The same network is hence selected on the three datasets, although their truths differ in complexity. The size of the network does not grow with the number of goods either. On \dsSixteen{} the rule selects one hidden layer of 3 units, against 8 on \dsInteraction{}, its counterpart with four goods, as $g$ is shared across goods. Most of the parameters of the model (145 of 221) are those of the affine model, which do grow with the number of goods.

\begin{table}[htbp]
\centering
\caption{Model chosen on each dataset, synthetic data}
\label{tab:res-topology}
\footnotesize
\setlength{\tabcolsep}{4pt}
\begin{tabularx}{\textwidth}{@{}lRRRRRrrr@{}}
\toprule
Dataset & Hidden layers of $g$ & Parameters & Best on validation & Floor & In the band & $\pen$ & $\Estar$ & Stop \\
\midrule
\dsNull & none & 37 & none (37) & 37 & 9 & skipped & 367 & no \\
\dsBase & 8 & 142 & 16, 16 (518) & 37 & 5 & $10^{-3}$ & 316 & no \\
\dsNonlinear & 8 & 142 & 16, 16 (518) & 37 & 6 & $10^{-3}$ & 385 & no \\
\dsNetwork & 8 & 142 & 16, 16 (518) & 37 & 6 & $10^{-3}$ & 416 & no \\
\dsSpecific & 8 & 142 & 16, 16 (518) & 37 & 6 & $10^{-3}$ & 382 & no \\
\dsSixteen & 3 & 221 & 16, 16 (818) & 145 & 7 & $3\cdot10^{-3}$ & 687 & no \\
\dsGamma & 8 & 142 & 16, 16 (518) & 37 & 6 & $10^{-3}$ & 324 & no \\
\dsAlpha & 3 & 77 & 16, 16 (518) & 37 & 7 & $0$ & 422 & no \\
\bottomrule
\end{tabularx}
\tabnotes{Hidden layers of $g$: the units of each hidden layer of the shared network of the candidate chosen; none, the affine model. Parameters: all parameters of the model, the affine part, $\gamma_j$ and $\alpha$ included. Best on validation: the candidate with the highest validation log-likelihood of the ensemble in step 1, with its parameters. Floor: the parameters of the affine model. In the band: the number of candidates within $0.005$ per observation of the best, among which the rule of parsimony selects the one with the fewest parameters. $\pen$: the penalty selected in step 2; skipped, the step skipped because the candidate has no $g$. $\Estar$: the epochs of the refit. Stop: the best candidate still at the edge of the grid of $g$ after its second extension. The model chosen is the candidate that the rule of parsimony selects (Section~\ref{sec:training}).}
\end{table}

Figure~\ref{fig:fit-synthetic} shows the gap of each model to the truth in terms of log-likelihood per observation (see Appendix~\ref{app:loglik} for the detailed log-likelihood differences). On the seven datasets whose truth departs from the comparator (i.e., the MDCEV), the comparator lies far from the truth, between $0.0731$ and $0.1034$ per observation. The DCC-NN lies closer to the truth on all seven, and every difference between the two models is read as relevant. It closes between $77\%$ and $91\%$ of the comparator's gap on the five datasets whose truth departs in the baseline utility alone, and $38\%$ and $37\%$ on the two whose truth departs in satiation as well. However, the gap that remains is relevant on all seven, between $0.0090$ and $0.0173$ per observation on the first five, and $0.0516$ and $0.0633$ on the other two. The DCC-NN also remains below the correct specification, by differences read as relevant.

\begin{figure}[htbp]
  \centering
  \includegraphics[width=\textwidth]{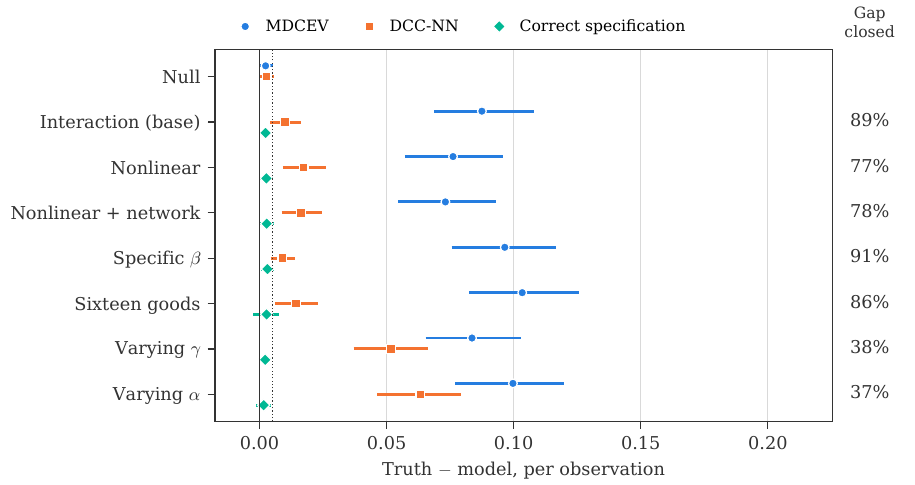}
  \caption{Gap of each model to the truth in log-likelihood on the test rows of the
  synthetic datasets, per observation, with paired $95\%$ bootstrap intervals (lower is
  better). Dotted line: the threshold of $0.005$ per observation of the rule of
  Section~\ref{sec:inference}. Right margin: the share of the gap of the MDCEV that the
  DCC-NN closes, left blank where that gap is not read as relevant. On \dsNull{} the
  MDCEV is itself the correct specification.}
  \label{fig:fit-synthetic}
\end{figure}

On \dsNull{}, where the comparator is itself the correct specification, the two models are not distinguished in log-likelihood, and the gap of the DCC-NN to the truth is not relevant ($0.0028$ per observation).

The gap that the DCC-NN leaves depends on the truth. It is larger where the baseline utility is more complex, rising from $0.0100$ per observation on \dsInteraction{} to $0.0173$ on \dsNonlinear{} and $0.0164$ on \dsNetwork{}, although the selected network is the same on the three datasets. It is smallest on \dsSpecific{} ($0.0090$), where part of the misspecification is linear and lies within the affine model. With sixteen goods, it is $0.0144$.

On \dsGamma{} and \dsAlpha{}, in contrast, the gap that remains is three to seven times that of the other five datasets. Its size is close to that of the part of the gap that the calibration assigned to satiation, namely $0.05$ per observation on the training rows (Section~\ref{sec:data}).

Table~\ref{tab:res-recovery-v} reports how well each model recovers the baseline utility, by the RMSE of the estimated $V$ over the standard deviation of the true $V$ (where zero is an exact recovery) and by the correlation between the two. On the five datasets whose truth departs in the baseline utility alone, the ratio of the RMSE lies between $0.101$ and $0.143$ for the DCC-NN, against $0.243$ to $0.333$ for the comparator and $0.036$ to $0.050$ for the correct specification, and the correlation gives the same order. The DCC-NN recovers $V$ about as well on \dsGamma{} ($0.145$), whereas it does worse on \dsAlpha{} ($0.196$). On \dsNull{}, the additional coefficients of the affine model have a small cost ($0.054$, against $0.041$ for the MDCEV).

\begin{table}[htbp]
\centering
\caption{Recovery of the baseline utility on test, synthetic data}
\label{tab:res-recovery-v}
\footnotesize
\setlength{\tabcolsep}{4pt}
\begin{tabularx}{\textwidth}{@{}Lrrrrr@{}}
\toprule
Dataset & MDCEV & Correct & DCC-NN & MDCEV $-$ DCC-NN & $95\%$ interval \\
\midrule
\multicolumn{6}{@{}l}{\emph{RMSE($V$) / s.d.($V$)}} \\
\dsNull & $0.041$ &  & $0.054$ & $-0.013$ & \mbox{[$-0.013$, $-0.012$]} \\
\dsBase & $0.320$ & $0.039$ & $0.123$ & $0.197$ & \mbox{[$0.191$, $0.203$]} \\
\dsNonlinear & $0.306$ & $0.036$ & $0.143$ & $0.163$ & \mbox{[$0.158$, $0.168$]} \\
\dsNetwork & $0.308$ & $0.044$ & $0.140$ & $0.168$ & \mbox{[$0.163$, $0.173$]} \\
\dsSpecific & $0.333$ & $0.045$ & $0.101$ & $0.232$ & \mbox{[$0.226$, $0.238$]} \\
\dsSixteen & $0.243$ & $0.050$ & $0.102$ & $0.142$ & \mbox{[$0.138$, $0.145$]} \\
\dsGamma & $0.244$ & $0.038$ & $0.145$ & $0.098$ & \mbox{[$0.094$, $0.103$]} \\
\dsAlpha & $0.247$ & $0.040$ & $0.196$ & $0.051$ & \mbox{[$0.047$, $0.056$]} \\
\midrule
\multicolumn{6}{@{}l}{\emph{corr($V$)}} \\
\dsNull & $0.999$ &  & $0.999$ & $0.001$ & \mbox{[$0.001$, $0.001$]} \\
\dsBase & $0.954$ & $0.999$ & $0.993$ & $-0.039$ & \mbox{[$-0.041$, $-0.037$]} \\
\dsNonlinear & $0.958$ & $0.999$ & $0.991$ & $-0.033$ & \mbox{[$-0.035$, $-0.031$]} \\
\dsNetwork & $0.958$ & $0.999$ & $0.992$ & $-0.034$ & \mbox{[$-0.036$, $-0.032$]} \\
\dsSpecific & $0.951$ & $0.999$ & $0.996$ & $-0.045$ & \mbox{[$-0.047$, $-0.043$]} \\
\dsSixteen & $0.972$ & $0.999$ & $0.995$ & $-0.023$ & \mbox{[$-0.024$, $-0.022$]} \\
\dsGamma & $0.976$ & $0.999$ & $0.993$ & $-0.017$ & \mbox{[$-0.018$, $-0.016$]} \\
\dsAlpha & $0.973$ & $0.999$ & $0.981$ & $-0.008$ & \mbox{[$-0.009$, $-0.007$]} \\
\bottomrule
\end{tabularx}
\tabnotes{$V_{nj}$ against the true $V_{nj}$ over the test rows and the inside goods. RMSE($V$) / s.d.($V$): the root mean squared error over the standard deviation of the true $V$; lower is better, so that a positive difference favours the DCC-NN. corr($V$): the Pearson correlation with the true $V$; higher is better, so that a negative difference favours the DCC-NN. $95\%$ interval: the paired bootstrap interval of the difference. On \dsNull{} the MDCEV is itself the correct specification, so that the column Correct is blank.}
\end{table}

Table~\ref{tab:res-satiation} reports the recovery of the satiation parameters on the two datasets where they vary with the characteristics of the individual. Neither the MDCEV nor the DCC-NN recovers them, since both hold $\gamma_j$ and $\alpha$ constant across individuals, and the network of the DCC-NN enters $V$ alone. On \dsAlpha{}, the RMSE of $\alpha$ is nearly the same for the DCC-NN and the comparator ($0.124$ and $0.126$), against $0.010$ for the correct specification, the only model in which $\alpha$ depends on the characteristics. Likewise, on \dsGamma{} only the correct specification follows the true $\gamma$, with an RMSE of $1.115$, against $6.311$ for the comparator.

\begin{table}[htbp]
\centering
\caption{Recovery of the varying satiation parameters on test}
\label{tab:res-satiation}
\scriptsize
\setlength{\tabcolsep}{4pt}
\begin{tabularx}{\textwidth}{@{}lCCC@{}}
\toprule
 & \dsGamma & \multicolumn{2}{c}{\dsAlpha} \\
\cmidrule(lr){2-2}\cmidrule(l){3-4}
 & RMSE of $\gamma$ & Bias of $\alpha$ & RMSE of $\alpha$ \\
\midrule
MDCEV & $6.311$ \mbox{[$5.794$, $6.861$]} & $0.021$ \mbox{[$0.016$, $0.026$]} & $0.126$ \mbox{[$0.122$, $0.129$]} \\
Correct & $1.115$ \mbox{[$0.993$, $1.242$]} & $-0.002$ \mbox{[$-0.002$, $-0.001$]} & $0.010$ \mbox{[$0.009$, $0.010$]} \\
DCC-NN & $6.305$ \mbox{[$5.788$, $6.855$]} & $0.007$ \mbox{[$0.002$, $0.012$]} & $0.124$ \mbox{[$0.121$, $0.128$]} \\
MDCEV $-$ DCC-NN & $0.006$ \mbox{[$0.006$, $0.007$]} & $0.014$ \mbox{[$0.014$, $0.014$]} & $0.002$ \mbox{[$0.001$, $0.002$]} \\
Correct $-$ DCC-NN & $-5.190$ \mbox{[$-5.612$, $-4.788$]} & $-0.009$ \mbox{[$-0.014$, $-0.003$]} & $-0.115$ \mbox{[$-0.118$, $-0.111$]} \\
\bottomrule
\end{tabularx}
\tabnotes{On \dsGamma{} the true $\gamma_{nj}$ varies by row, and the RMSE is taken over the test rows and the inside goods; on \dsAlpha{} the true $\alpha_n$ varies by row. Only the correct specification estimates either as a function of $\zvec_n$. The MDCEV and the DCC-NN hold $\gamma_j$ constant and $\alpha$ common, so that their RMSE is bounded below by the spread of the truth over the rows, a floor the metric does not report; their RMSE of $\gamma$ is reported and not interpreted. Paired $95\%$ bootstrap interval.}
\end{table}

Table~\ref{tab:res-welfare} reports the recovery of the compensating variation of a change of every price, by the RMSE of each model over the standard deviation of the truth's compensating variation (where zero is an exact recovery). On every dataset whose truth departs from the comparator, the DCC-NN recovers it better than the comparator in all eleven scenarios, and the correct specification better than the DCC-NN, the paired interval of each difference excluding zero. On \dsNonlinear{}, for instance, the error of the DCC-NN lies between $0.054$ and $0.073$, against $0.110$ to $0.156$ for the comparator and $0.013$ to $0.018$ for the correct specification. The improvement is proportionally smaller on the two datasets with a varying satiation (e.g., $0.150$ to $0.218$ against $0.227$ to $0.344$ on \dsGamma{}). On \dsNull{} the two models are not distinguished in any scenario.

\begin{table}[htbp]
\centering
\caption{Recovery of the compensating variation on test, synthetic data}
\label{tab:res-welfare}
\footnotesize
\setlength{\tabcolsep}{4pt}
\begin{tabularx}{\textwidth}{@{}lrrrRRR@{}}
\toprule
 & \multicolumn{3}{c}{RMSE / s.d., range over scenarios} & \multicolumn{3}{c}{Rows off by a factor of 1.25 or more} \\
\cmidrule(lr){2-4}\cmidrule(l){5-7}
Dataset & MDCEV & Correct & DCC-NN & MDCEV & Correct & DCC-NN \\
\midrule
\dsNull & $0.010$ to $0.014$ &  & $0.011$ to $0.013$ & $0.0\%$ &  & $0.0\%$ \\
\dsBase & $0.116$ to $0.168$ & $0.010$ to $0.015$ & $0.041$ to $0.055$ & $31.4\%$ & $0.0\%$ & $3.4\%$ \\
\dsNonlinear & $0.110$ to $0.156$ & $0.013$ to $0.018$ & $0.054$ to $0.073$ & $32.8\%$ & $0.0\%$ & $7.0\%$ \\
\dsNetwork & $0.118$ to $0.166$ & $0.014$ to $0.020$ & $0.057$ to $0.080$ & $33.2\%$ & $0.1\%$ & $6.2\%$ \\
\dsSpecific & $0.126$ to $0.185$ & $0.015$ to $0.018$ & $0.038$ to $0.053$ & $31.1\%$ & $0.0\%$ & $2.4\%$ \\
\dsSixteen & $0.093$ to $0.125$ & $0.030$ to $0.039$ & $0.043$ to $0.056$ & $7.9\%$ & $0.0\%$ & $0.2\%$ \\
\dsGamma & $0.227$ to $0.344$ & $0.013$ to $0.017$ & $0.150$ to $0.218$ & $22.6\%$ & $0.0\%$ & $6.2\%$ \\
\dsAlpha & $0.069$ to $0.084$ & $0.010$ to $0.012$ & $0.044$ to $0.057$ & $20.1\%$ & $0.0\%$ & $7.0\%$ \\
\bottomrule
\end{tabularx}
\tabnotes{RMSE / s.d.: the root mean squared error over the test rows of the compensating variation of each model against that of the truth, divided by the standard deviation of the truth's; lower is better, and zero is an exact recovery. Each cell gives its smallest and its largest value over eleven scenarios, namely a change of every price by $-50\%$, $-30\%$, $-10\%$, $-5\%$, $-3\%$, $+3\%$, $+5\%$, $+10\%$, $+30\%$, $+50\%$ and $+100\%$. On every dataset but \dsNull{}, and in every scenario, the paired $95\%$ bootstrap interval of the difference between the MDCEV and the DCC-NN, and between the DCC-NN and the correct specification, excludes zero. Rows off: the share of test rows on which the compensating variation of the model is at least $1.25$ times that of the truth, or at most $1/1.25$ of it, for a rise of $30\%$ in every price. The Gumbel draws are taken from each model, with common random numbers across models. On \dsNull{} the MDCEV is itself the correct specification, so that the column Correct is blank.}
\end{table}

\begin{figure}[htbp]
  \centering
  \includegraphics[width=\textwidth]{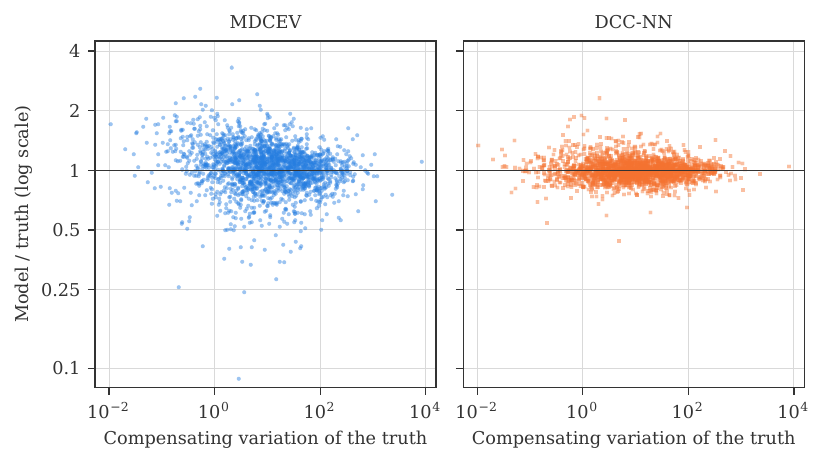}
  \caption{Compensating variation of a rise of $30\%$ in every inside price on the
  $2{,}000$ test rows of \dsNonlinear{}: the ratio of the per-row expectation over the
  draws of each model to that of the truth, on the same draws, against the truth's.
  The horizontal line marks equality. Both axes on a logarithmic scale.}
  \label{fig:cv}
\end{figure}

An average error can hide large errors on some individuals, which matter where the compensating variation is used to assess who is most affected by a change of prices. Figure~\ref{fig:cv} hence compares the compensating variation of each model with that of the truth row by row, for a rise of $30\%$ in every price on \dsNonlinear{}. The comparator departs from the truth by a factor of $1.25$ or more on $32.8\%$ of the rows, against $7.0\%$ for the DCC-NN, and by a factor of two or more on $1.9\%$, against $0.1\%$. The result is the same on the other datasets whose truth departs from the comparator, on which the share of rows off by a factor of $1.25$ or more lies between $7.9\%$ and $33.2\%$ for the comparator and between $0.2\%$ and $7.0\%$ for the DCC-NN (Table~\ref{tab:res-welfare}).

Table~\ref{tab:res-elasticities} reports the recovery of the own-price and income elasticities, by the number of goods in which each model comes closer to the truth. Where the truth departs from the comparator, the comparator is better in no good. On the datasets with four goods, the DCC-NN is better in every good or in all but one, and on \dsSixteen{} in 11 of 16 goods for the own-price elasticity and in 8 of 17 for the income elasticity (the outside good included). However, the gain in the income elasticity is small on \dsGamma{} (Appendix~\ref{app:regularity}). On \dsNull{}, in contrast, the comparator is better in two goods for each elasticity, and the DCC-NN in none.

\begin{table}[htbp]
\centering
\caption{Recovery of the elasticities on test, synthetic data}
\label{tab:res-elasticities}
\footnotesize
\setlength{\tabcolsep}{4pt}
\begin{tabularx}{\textwidth}{@{}lrRRRRRR@{}}
\toprule
 & & \multicolumn{3}{c}{Own price, goods in which} & \multicolumn{3}{c}{Income, goods in which} \\
\cmidrule(lr){3-5}\cmidrule(l){6-8}
Dataset & $\Ngoods$ & DCC-NN better & No difference & MDCEV better & DCC-NN better & No difference & MDCEV better \\
\midrule
\dsNull & 4 & 0 & 2 & 2 & 0 & 3 & 2 \\
\dsBase & 4 & 4 & 0 & 0 & 5 & 0 & 0 \\
\dsNonlinear & 4 & 4 & 0 & 0 & 4 & 1 & 0 \\
\dsNetwork & 4 & 4 & 0 & 0 & 5 & 0 & 0 \\
\dsSpecific & 4 & 4 & 0 & 0 & 5 & 0 & 0 \\
\dsSixteen & 16 & 11 & 5 & 0 & 8 & 9 & 0 \\
\dsGamma & 4 & 4 & 0 & 0 & 5 & 0 & 0 \\
\dsAlpha & 4 & 3 & 1 & 0 & 4 & 1 & 0 \\
\bottomrule
\end{tabularx}
\tabnotes{Number of goods by the recovery of their elasticity, measured by the RMSE against the truth's elasticity over the test rows, weighted by the truth's expected demand of the good \eqref{eq:weighted}. Better: the RMSE of the model is lower than that of the other, and the paired $95\%$ bootstrap interval of their difference excludes zero. No difference: the interval includes zero. Own price over the $\Ngoods$ inside goods; income over the inside goods and the outside good. Goods whose figure is dominated by one row of nearly no weight, and which are not interpreted: \dsSpecific, good 1 (one row, where the truth itself predicts a demand near zero); \dsSixteen, goods 9, 10, 13 and 14 (one row each, where a model predicts a demand near zero); \dsAlpha, good 1 (one row, where the comparator predicts a demand near zero). The figures by good are in Appendix~\ref{app:regularity}.}
\end{table}

The elasticities of both models are also consistent with economic theory on every dataset of this paper, the observed ones included. No elasticity has the wrong sign, and the aggregations of Engel and Cournot and homogeneity of degree zero hold to within $1.3\times10^{-7}$ (Appendix~\ref{app:regularity}), as the Kuhn-Tucker solution guarantees.

These results show that, in relative terms, the DCC-NN improves on the comparator by less overall where satiation varies across individuals (i.e., on \dsGamma{} and \dsAlpha{}). They are hence consistent with a network in $V$ that recovers a misspecified baseline utility, but absorbs little of a misspecified satiation, as Section~\ref{sec:dccnn} leads one to expect.

\subsection{Pseudo-synthetic and observed data}
\label{sec:res-pairs}

This subsection presents each twin beside the observed data from which it is built. On the twins, the truth is known and the MDCEV is misspecified by a known amount, so that the gain of the DCC-NN on them is a reference for the observed data. On the observed data, in contrast, the truth is unknown, so that no gap to the truth can be computed and the DCC-NN is compared only with the MDCEV.

Table~\ref{tab:res-topology-pairs} reports the model selected on each twin and on each observed dataset. On the twins, the selected networks are larger than on the synthetic datasets, namely one hidden layer of 32 units on the time-use twin (384 parameters) and two layers of 16 units on the CNS and EPF twins (711 and 946 parameters). On the observed data, they are as large as on the twins or larger, namely two layers of 64 units on the time-use data (4,896 parameters), one layer of 64 units on the CNS data (1,495 parameters), and the same network as on the twin on the EPF data. Furthermore, on the observed time-use and CNS data the best candidate is still at the edge of the grid after its second extension.

\begin{table}[htbp]
\centering
\caption{Model chosen on each dataset, twins and observed data}
\label{tab:res-topology-pairs}
\footnotesize
\setlength{\tabcolsep}{4pt}
\begin{tabularx}{\textwidth}{@{}lRRRRRrrr@{}}
\toprule
Dataset & Hidden layers of $g$ & Parameters & Best on validation & Floor & In the band & $\pen$ & $\Estar$ & Stop \\
\midrule
Time use, twin & 32 & 384 & 16, 16 (480) & 31 & 4 & $0$ & 494 & no \\
CNS, twin & 16, 16 & 711 & 16, 16 (711) & 86 & 1 & $3\cdot10^{-4}$ & 715 & no \\
EPF, twin & 16, 16 & 946 & 16, 16 (946) & 209 & 2 & $3\cdot10^{-4}$ & 262 & no \\
\midrule
Time use, observed & 64, 64$^{a}$ & 4,896 & 128, 128 (17,952) & 31 & 2 & $0$ & 209 & yes \\
CNS, observed & 64 & 1,495 & 128, 128 (19,415) & 86 & 4 & $3\cdot10^{-4}$ & 419 & yes \\
EPF, observed & 16, 16 & 946 & 32, 32 (2,194) & 209 & 4 & $10^{-3}$ & 328 & no \\
\bottomrule
\end{tabularx}
\tabnotes{Hidden layers of $g$: the units of each hidden layer of the shared network of the candidate chosen; none, the affine model. Parameters: all parameters of the model, the affine part, $\gamma_j$ and $\alpha$ included. Best on validation: the candidate with the highest validation log-likelihood of the ensemble in step 1, with its parameters. Floor: the parameters of the affine model. In the band: the number of candidates within $0.005$ per observation of the best, among which the rule of parsimony selects the one with the fewest parameters. $\pen$: the penalty selected in step 2. $\Estar$: the epochs of the refit. Stop: the best candidate still at the edge of the grid of $g$ after its second extension. $^{a}$A candidate of an extension of the grid. The model chosen is the candidate that the rule of parsimony selects (Section~\ref{sec:training}).}
\end{table}

Figure~\ref{fig:fit-pairs} shows the log-likelihood on the twins and on the observed data (see Appendix~\ref{app:loglik} for the detailed log-likelihood differences). The upper panel gives the gap of each model to the truth on the twins. The DCC-NN closes between $78\%$ and $86\%$ of the comparator's gap, and is left with a gap of $0.0197$ to $0.0300$ per observation, against $0.1162$ to $0.1614$ for the comparator. The correct specification is also left with a gap, of $0.0094$ to $0.0199$ per observation, due to estimation on a finite sample (Section~\ref{sec:design}). The DCC-NN is distinguished from it on the EPF twin alone, by $0.0103$ per observation.

\begin{figure}[htbp]
  \centering
  \includegraphics[width=\textwidth]{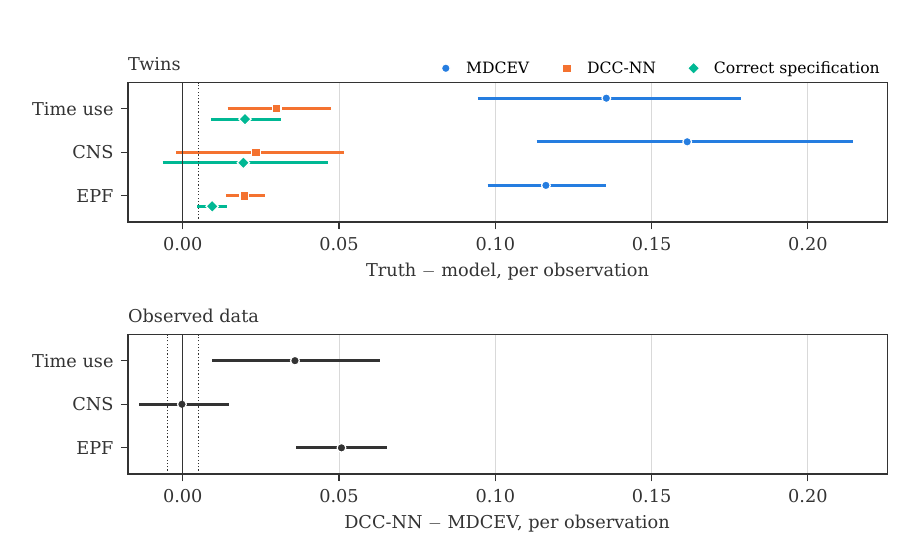}
  \caption{Log-likelihood on the test rows of the twins and the observed data, per
  observation, with paired $95\%$ bootstrap intervals. Above: the gap of each model to the
  truth on the twins (lower is better). Below: the difference between the DCC-NN and the
  MDCEV on the observed data, whose truth is unknown (a positive value favours the DCC-NN).
  Dotted lines: the threshold of $0.005$ per observation of the rule of
  Section~\ref{sec:inference}.}
  \label{fig:fit-pairs}
\end{figure}

The lower panel of Figure~\ref{fig:fit-pairs} gives the difference between the DCC-NN and the MDCEV on the observed data. The DCC-NN fits better on two of the three datasets, by $0.0359$ per observation on the time-use data and $0.0508$ on the EPF data. These gains are about 7 and 10 times the threshold of $0.005$ per observation, below which a difference is read as too small to be relevant (Section~\ref{sec:inference}), and about a third and a half of those on the twins, whose misspecification was set by design. On the CNS data, in contrast, the two models are not distinguished.

Table~\ref{tab:res-twins-recovery} reports how well each model recovers the truth on the twins, by the measures of Section~\ref{sec:res-synthetic}. The DCC-NN recovers $V$ better than the comparator on the three twins. The RMSE of $V$ over the standard deviation of the true $V$ is $0.219$, $0.452$ and $0.267$ for the DCC-NN on the time-use, CNS and EPF twins, against $0.692$, $0.857$ and $0.551$ for the comparator and $0.126$, $0.349$ and $0.164$ for the correct specification.

\begin{table}[htbp]
\centering
\caption{Recovery and predictions on test, twins}
\label{tab:res-twins-recovery}
\footnotesize
\setlength{\tabcolsep}{4pt}
\begin{tabularx}{\textwidth}{@{}lCCC@{}}
\toprule
 & Time use & CNS & EPF \\
\midrule
\multicolumn{4}{@{}l}{\emph{Baseline utility, RMSE($V$) / s.d.($V$)}} \\
MDCEV & $0.692$ & $0.857$ & $0.551$ \\
Correct & $0.126$ & $0.349$ & $0.164$ \\
DCC-NN & $0.219$ & $0.452$ & $0.267$ \\
MDCEV $-$ DCC-NN & $0.473$ & $0.405$ & $0.284$ \\
$95\%$ interval & \mbox{[$0.456$, $0.493$]} & \mbox{[$0.382$, $0.425$]} & \mbox{[$0.272$, $0.295$]} \\
\midrule
\multicolumn{4}{@{}l}{\emph{Baseline utility, corr($V$)}} \\
MDCEV & $0.738$ & $0.612$ & $0.875$ \\
Correct & $0.993$ & $0.946$ & $0.988$ \\
DCC-NN & $0.977$ & $0.907$ & $0.969$ \\
MDCEV $-$ DCC-NN & $-0.239$ & $-0.295$ & $-0.094$ \\
$95\%$ interval & \mbox{[$-0.259$, $-0.220$]} & \mbox{[$-0.315$, $-0.275$]} & \mbox{[$-0.099$, $-0.089$]} \\
\midrule
\multicolumn{4}{@{}l}{\emph{Discrete decisions, Brier score}} \\
MDCEV & $0.1603$ & $0.0609$ & $0.0557$ \\
Correct & $0.1536$ & $0.0594$ & $0.0546$ \\
DCC-NN & $0.1542$ & $0.0594$ & $0.0547$ \\
Base rate & $0.1665$ & $0.0669$ & $0.0631$ \\
MDCEV $-$ DCC-NN & $0.0061$ & $0.0015$ & $0.0009$ \\
$95\%$ interval & \mbox{[$0.0037$, $0.0089$]} & \mbox{[$0.0011$, $0.0021$]} & \mbox{[$0.0007$, $0.0012$]} \\
\midrule
\multicolumn{4}{@{}l}{\emph{Discrete decisions, exact bundles (\%)}} \\
MDCEV & $29.2$ & $29.5$ & $32.7$ \\
Correct & $30.3$ & $29.8$ & $33.4$ \\
DCC-NN & $30.1$ & $29.5$ & $33.1$ \\
Base rate & $28.5$ & $30.0$ & $31.8$ \\
MDCEV $-$ DCC-NN & $-0.9$ & $0.0$ & $-0.4$ \\
$95\%$ interval & \mbox{[$-3.0$, $0.9$]} & \mbox{[$-1.0$, $1.0$]} & \mbox{[$-1.0$, $0.3$]} \\
\midrule
\multicolumn{4}{@{}l}{\emph{Compensating variation, RMSE / s.d., range over eleven scenarios}} \\
MDCEV &  & $0.269$ to $0.331$ & $0.138$ to $0.196$ \\
Correct &  & $0.065$ to $0.073$ & $0.034$ to $0.043$ \\
DCC-NN &  & $0.086$ to $0.097$ & $0.060$ to $0.080$ \\
DCC-NN better than MDCEV &  & 11 of 11 & 11 of 11 \\
Correct better than DCC-NN &  & 11 of 11 & 11 of 11 \\
\midrule
\multicolumn{4}{@{}l}{\emph{Compensating variation, rows off by a factor of 1.25 or more}} \\
MDCEV &  & $18.2\%$ & $7.9\%$ \\
Correct &  & $0.0\%$ & $0.0\%$ \\
DCC-NN &  & $0.0\%$ & $0.0\%$ \\
\midrule
\multicolumn{4}{@{}l}{\emph{Own-price elasticity, goods in which}} \\
DCC-NN better & 5 of 5 & 13 of 17 & 13 of 16 \\
No difference & 0 of 5 & 2 of 17 & 3 of 16 \\
MDCEV better & 0 of 5 & 2 of 17 & 0 of 16 \\
\midrule
\multicolumn{4}{@{}l}{\emph{Income elasticity, goods in which}} \\
DCC-NN better & 6 of 6 & 10 of 18 & 13 of 17 \\
No difference & 0 of 6 & 6 of 18 & 4 of 17 \\
MDCEV better & 0 of 6 & 2 of 18 & 0 of 17 \\
\bottomrule
\end{tabularx}
\tabnotes{The measures of Tables~\ref{tab:res-recovery-v}, \ref{tab:res-welfare} and~\ref{tab:res-elasticities}, on the twins. Baseline utility: the RMSE is lower where the recovery is better, so that a positive difference favours the DCC-NN, and the correlation higher, so that a negative one does. $95\%$ interval: the paired bootstrap interval of the difference. Discrete decisions: as in Table~\ref{tab:res-observed-secondary}. Compensating variation: the smallest and the largest value over the eleven scenarios, and the number of scenarios in which the first model is better than the second (a lower RMSE, with an interval of the difference that excludes zero). Rows off: as in Table~\ref{tab:res-welfare}. The compensating variation is not reported on the time-use twin, whose prices and budget do not vary. Elasticities: the number of goods in which the weighted RMSE \eqref{eq:weighted} of one model is lower than that of the other, with an interval of the difference that excludes zero (better), or in which the interval includes zero (no difference), over the inside goods (own price) and the inside goods and the outside good (income).}
\end{table}

Regarding the discrete decisions, the Brier score of the corner probabilities favours the DCC-NN on the three twins, but only by $0.0009$ to $0.0061$, although the misspecification is large by design. This measure is hence not very sensitive to a misspecified baseline utility. The share of exact bundles does not distinguish the two models on any twin.

Regarding welfare and the elasticities, the DCC-NN recovers both better than the comparator. The error of the DCC-NN on the compensating variation is lower in the eleven scenarios of the two twins whose prices vary, and the comparator departs from the truth by a factor of $1.25$ or more on $18.2\%$ of the rows of the CNS twin and on $7.9\%$ of those of the EPF twin, against $0.0\%$ for the DCC-NN. The DCC-NN is also better in most goods for both elasticities, although the comparator is better in two goods for each of them on the CNS twin.

Since the truth of the observed data is unknown, the recovery of each model cannot be measured on them. Table~\ref{tab:res-observed-secondary} reports instead the predictions of both models. Regarding the quantities, the gain in log-likelihood carries over on the EPF data, where the RMSE of the DCC-NN is lower than that of the MDCEV by $376$ grams and its MAE by $177$ grams. On the time-use data only the MAE is lower, by $0.012$ hours, and on the CNS data it is higher, by $0.089$ days. However, on the CNS and EPF data neither model reaches the RMSE of the training mean (i.e., a prediction without covariates), whereas on the time-use data both do.

\begin{table}[htbp]
\centering
\caption{Predictions on test, observed data}
\label{tab:res-observed-secondary}
\footnotesize
\setlength{\tabcolsep}{4pt}
\begin{tabularx}{\textwidth}{@{}lCCC@{}}
\toprule
 & Time use & CNS & EPF \\
\midrule
\multicolumn{4}{@{}l}{\emph{Quantities, RMSE}} \\
MDCEV & $2.733$ & $28.538$ & $16{,}469$ \\
DCC-NN & $2.729$ & $28.595$ & $16{,}093$ \\
Training mean & $2.887$ & $26.994$ & $13{,}749$ \\
MDCEV $-$ DCC-NN & $0.003$ & $-0.057$ & $376$ \\
$95\%$ interval & \mbox{[$-0.009$, $0.016$]} & \mbox{[$-0.226$, $0.089$]} & \mbox{[$263$, $508$]} \\
\midrule
\multicolumn{4}{@{}l}{\emph{Quantities, MAE}} \\
MDCEV & $1.348$ & $12.001$ & $8{,}081$ \\
DCC-NN & $1.336$ & $12.090$ & $7{,}904$ \\
Training mean & $1.602$ & $10.292$ & $6{,}735$ \\
MDCEV $-$ DCC-NN & $0.012$ & $-0.089$ & $177$ \\
$95\%$ interval & \mbox{[$0.004$, $0.021$]} & \mbox{[$-0.182$, $-0.006$]} & \mbox{[$139$, $217$]} \\
\midrule
\multicolumn{4}{@{}l}{\emph{Discrete decisions, Brier score}} \\
MDCEV & $0.1543$ & $0.1323$ & $0.1580$ \\
DCC-NN & $0.1531$ & $0.1320$ & $0.1575$ \\
Base rate & $0.1704$ & $0.1484$ & $0.1628$ \\
MDCEV $-$ DCC-NN & $0.0012$ & $0.0003$ & $0.0005$ \\
$95\%$ interval & \mbox{[$-0.0002$, $0.0027$]} & \mbox{[$-0.0004$, $0.0011$]} & \mbox{[$0.0001$, $0.0009$]} \\
\midrule
\multicolumn{4}{@{}l}{\emph{Discrete decisions, exact bundles (\%)}} \\
MDCEV & $26.0$ & $8.8$ & $2.0$ \\
DCC-NN & $26.0$ & $9.2$ & $2.1$ \\
Base rate & $22.8$ & $2.2$ & $0.9$ \\
MDCEV $-$ DCC-NN & $0.0$ & $-0.5$ & $-0.1$ \\
$95\%$ interval & \mbox{[$-2.1$, $2.3$]} & \mbox{[$-1.5$, $0.2$]} & \mbox{[$-0.4$, $0.2$]} \\
\midrule
\multicolumn{4}{@{}l}{\emph{Compensating variation, median, unconditional draws}} \\
MDCEV &  & $623.0$ & $33{,}326.8$ \\
DCC-NN &  & $612.8$ & $33{,}009.2$ \\
MDCEV $-$ DCC-NN &  & $10.2$ & $317.6$ \\
$95\%$ interval &  & \mbox{[$-43.8$, $29.4$]} & \mbox{[$-101.6$, $946.5$]} \\
\midrule
\multicolumn{4}{@{}l}{\emph{Compensating variation, median, conditional draws}} \\
MDCEV &  & $244.4$ & $21{,}722.6$ \\
DCC-NN &  & $244.3$ & $21{,}723.8$ \\
MDCEV $-$ DCC-NN &  & $0.1$ & $-1.1$ \\
$95\%$ interval &  & \mbox{[$-0.1$, $0.2$]} & \mbox{[$-1.8$, $-0.3$]} \\
\midrule
\multicolumn{4}{@{}l}{\emph{Own-price elasticity, range over goods}} \\
MDCEV &  & $-1.147$ to $-0.940$ & $-1.049$ to $-0.694$ \\
DCC-NN &  & $-1.154$ to $-0.953$ & $-1.053$ to $-0.692$ \\
Largest difference &  & $0.013$ & $0.004$ \\
\midrule
\multicolumn{4}{@{}l}{\emph{Income elasticity, range over goods}} \\
MDCEV &  & $1.084$ to $1.322$ & $0.991$ to $1.672$ \\
DCC-NN &  & $1.078$ to $1.304$ & $0.990$ to $1.670$ \\
Largest difference &  & $0.020$ & $0.006$ \\
\bottomrule
\end{tabularx}
\tabnotes{The predictions of each model, where the truth is unknown. Quantities: the error of the expected demand against the observed quantities of the inside goods, in the units of each dataset (hours, days, grams); lower is better, so that a positive difference favours the DCC-NN. Training mean: a prediction without covariates, the mean of each good in the training rows. Brier score: that of the corner probabilities, pooled over the inside goods; lower is better. Exact bundles: the share of test rows whose consumed set is predicted exactly, and its difference in percentage points; higher is better, so that a negative difference favours the DCC-NN. Base rate: a prediction without covariates, the share of corners of each good in the training rows. Compensating variation: the median over the test rows for a rise of $10\%$ in every price, in the money units of the dataset, with the Gumbel draws taken from the model (unconditional) or conditioned on the observed choice. Elasticities: the smallest and the largest demand-weighted elasticity over the inside goods, and the largest absolute difference between the two models on any good. The last two are not reported on the time-use data, whose prices and budget do not vary, and they are not measures of accuracy. $95\%$ interval: the paired bootstrap interval of the difference.}
\end{table}

Regarding the discrete decisions, the two models are barely separated, as on the twins. Only the Brier score on the EPF data distinguishes them, by $0.0005$ in favour of the DCC-NN, on a score of about $0.158$. Both models are better than the reference that predicts for each good its share of corners in the training rows, on both metrics and on the three datasets.

Finally, the two models give nearly the same predictions of welfare and of the elasticities, in contrast to the twins. The median compensating variation of a rise of $10\%$ in every price is not distinguished between them, except on the EPF data under draws conditional on the observed choice, where it differs by $1.1$ pesos a month on a median of about 21,720. The elasticities differ by at most $0.013$ (own price) and $0.020$ (income) on any good of the CNS data, and by at most $0.004$ and $0.006$ on the EPF data. The observed time-use data are left out, since their prices do not vary (Section~\ref{sec:pairs}).

\section{Discussion and conclusion}
\label{sec:discussion}

\subsection{Discussion}
\label{sec:disc}

The findings of this paper suggest that, where the MDCEV is misspecified in the baseline utility, the DCC-NN recovers most of the model fit that the MDCEV loses. On every dataset whose truth departs from the comparator through a smooth term of the baseline utility, the DCC-NN closes most of the comparator's gap in log-likelihood, and the gain carries over to the recovery of $V$, of the compensating variation and of the elasticities (Figures~\ref{fig:fit-synthetic}, \ref{fig:cv} and~\ref{fig:fit-pairs}). On the two datasets whose truth departs in satiation as well, the DCC-NN closes only about a third of the gap. Both results follow from the structure of Section~\ref{sec:dccnn}, since the network enters the model through $V$ alone, and $V$ acts through the level of marginal utility while $\gamma_j$ and $\alpha$ act through its decline with consumption. In the author's view, flexibility in the baseline utility is hence a complement to a correct specification of satiation, and not a substitute for it. Furthermore, the DCC-NN does not fit worse than the MDCEV on any of the fourteen datasets, since on none of them is the MDCEV better by a difference whose paired interval excludes zero.

Despite these gains, the correct specification (which, in practice, is unknown to the analyst) still fits better than the DCC-NN. Wherever the test rows suffice to separate the two models, the difference in log-likelihood favours the correct specification, and it is read as relevant on every synthetic dataset whose truth departs from the comparator. The correct specification is given the form of the misspecification and estimates only a few coefficients, whereas the DCC-NN learns the form from the data with many more parameters, so that some loss is to be expected. The DCC-NN is hence useful to the extent that the analyst does not know the form of the misspecification.

When the DCC-NN is evaluated on synthetic and pseudo-synthetic data, a more complex truth does not necessarily lead the protocol to select a larger network. On the synthetic data, the protocol chose the affine model on \dsNull{}, where the comparator is correctly specified, and one hidden layer of 8 units on \dsInteraction{}, \dsNonlinear{} and \dsNetwork{}, although their truths differ in complexity (Table~\ref{tab:res-topology}). With sixteen goods, it chose a smaller network than with four. On \dsInteraction{}, \dsNonlinear{} and \dsNetwork{}, a network fitted the validation rows better than the affine model by more than the tolerance of the rule of parsimony, whereas larger networks improved on that of 8 units by less than this tolerance. On the twins, whose truth is a single term like that of \dsInteraction{}, the protocol chose larger networks (Table~\ref{tab:res-topology-pairs}). The selected topology is hence a property of each dataset under the protocol of Section~\ref{sec:training}, and not of the architecture.

On observed data, where the truth is not known, the gains of the DCC-NN are smaller than on the twins, and lie mostly in the model fit and the predicted quantities. On the CNS data, the two models are not distinguished in log-likelihood. One reading of the smaller gains is that the baseline utility of the MDCEV is less misspecified on the observed data than on the twins, whose misspecification was set by the design. However, the smaller gains may also arise from a misspecification that the DCC-NN cannot represent either (e.g., a satiation that varies across individuals), and the observed data do not distinguish between the two readings. The gains on the observed time-use and CNS data may also be limited by the grid, since there the best candidate still lay at its edge after two extensions and a wider network was not tried. Regarding welfare analysis, the two models give nearly the same compensating variation and elasticities on the CNS and EPF data (i.e., the observed datasets whose prices vary), so that the choice between them matters little there.

Finally, every result of this paper rests on the three features of the MDCEV that the DCC-NN keeps, namely its likelihood, its error term and its prices. The likelihood allows the paired differences of log-likelihoods against the MDCEV, the correct specification and the truth, the error term gives the corner probabilities, and the prices give the compensating variation and the elasticities.

\subsection{Limitations and further work}
\label{sec:limits}

The findings of this paper hold within bounds that follow from the assumptions of the model, from particular datasets, and from the inference. Below, each group is stated, followed by two lines of further work.

The model and the design rest on four assumptions that bound what the results can show. Firstly, utility is additively separable across goods. This implies that no good is a priori inferior and that all goods are strictly Hicksian substitutes \citep{bhatMultipleDiscretecontinuousExtreme2008}, so that complementarity and substitution in preferences lie outside the model. Every truth of the design is additively separable as well, so that the results say nothing about the DCC-NN on data that carry complementarity. Secondly, the errors are i.i.d.\ Gumbel and $\sigma = 1$ in every model. On the generated data this holds by construction, while on the observed data it is not known to hold, and no fit with $\sigma$ free is reported. Where the observed data carry heterogeneity that the baseline utility cannot represent, both models absorb it into the scale of the errors, which $\sigma = 1$ turns into a common attenuation of the coefficients of $V$. Since $\sigma$ also enters the Jacobian of the likelihood, part of the gain of the DCC-NN on observed data may be associated with the scale of the errors rather than with taste. The compensating variation and the elasticities of both models on observed data hold under the normalisation. Thirdly, $\gamma_j$ and $\alpha$ are constant, so that a satiation that depends on the characteristics cannot be detected on any dataset. Finally, the comparator is one Kuhn-Tucker model, the MDCEV with a satiation curvature common to all goods, and no model with random parameters or with interactions across goods is estimated beside it.

Regarding the datasets, two of the three pairs carry limits of their own. On the observed time-use data the days of one person can fall on both sides of the split, which was drawn by row. No model sees an identifier of the person, but the test rows are not independent of the training rows, and the paired intervals treat them as independent. On the EPF pair, the tolerance of $0.005$ per observation is a band of $11.9$ in summed log-likelihood on its 2,386 validation rows, against bands of $1.6$ and $2.3$ on the 320 and 452 validation rows of the CNS and time-use pairs. If the standard error of a summed difference grows roughly with the square root of the number of rows, the rule of parsimony leans further towards simple candidates on the EPF pair than on the smaller ones. Furthermore, the compensating variation and the elasticities of the observed EPF data extrapolate beyond a residual variation of prices of about $6\%$, its rows are not weighted by the sampling design, and the zeros of its purchase diary are read as corners.

Regarding inference, the results are limited in four respects. Firstly, the paired intervals measure the variability of the test rows at fixed fits and fixed draws, and not the sampling variability of the estimators. Each result rests on one draw of each truth and one split of each dataset, the coverage of the intervals is not checked, and the capacity of the chosen networks is not measured against the truth, so that the gap that the DCC-NN leaves to the truth cannot be attributed to the information in the data rather than to the capacity of the network. Secondly, the RMSE of $\gamma$ of a model with constant $\gamma_j$ is not interpreted where the true $\gamma$ varies by row, since the metric does not report the floor below which no constant can go. Thirdly, in the recovery of the elasticities by good, a demand-weighted RMSE can be dominated by one row of nearly no weight, and the goods affected are reported but not interpreted. Finally, the paper makes no claim on which nonlinearities $g$ has learned. A close recovery of $V$ shows that the fitted $V$ lies near the true $V$ on the support of the data, and not that $g$ represents the term that the comparator misses rather than another function close to it there. On the observed data the form of the fitted $V$ is not examined at all.

Two lines of further work are proposed. Firstly, the Kuhn-Tucker structure of Section~\ref{sec:framework} admits networks for $\gamma_j$ and $\alpha$ on the characteristics of the individual as well, i.e., a satiation that varies across individuals. Such networks would address the two satiation datasets of this paper, on which the DCC-NN closes only a third of the gap, at the price of a larger search and of the weak information on $\gamma_j$ at corners (Section~\ref{sec:dccnn}). Secondly, reading which relations $g$ has learned (e.g., which interaction between an attribute and a characteristic it represents) requires an attribution method, such as SHAP \citep{lundbergUnifiedApproachInterpreting2017}, whose recovery of a known term is first tested on data with a truth, as the generated data of this paper allow.

\subsection{Conclusion}
\label{sec:conclusions}

This paper has proposed the DCC-NN, a multiple discrete-continuous choice model that adds a neural network to the baseline utility of the MDCEV. The network reads the attributes of each good and the characteristics of the individual, and it is shared across goods. The model relaxes only the parametric form of the baseline utility, so that it keeps a likelihood, an error term with its corner probabilities, and prices that enter through the budget constraint, from which the compensating variation follows. The DCC-NN was compared with the MDCEV, with the specification that generated the data and with the truth itself on fourteen datasets, namely eight synthetic datasets and three pairs of a pseudo-synthetic twin and its observed data.

Four conclusions follow. Firstly, where the truth departs from the MDCEV through a smooth term of the baseline utility, the DCC-NN closes between $77\%$ and $91\%$ of the comparator's gap in log-likelihood on the synthetic data and between $78\%$ and $86\%$ on the twins. The gain carries over to the baseline utility, the compensating variation and the elasticities. Where the MDCEV is correctly specified, in contrast, the DCC-NN adds no network and is not distinguished from it in log-likelihood. Secondly, the DCC-NN is most useful where the analyst does not know the form of the misspecification, since a correct specification, where known, still fits better. Thirdly, where the truth departs in satiation, the DCC-NN closes about a third of the gap ($38\%$ and $37\%$), which is consistent with a baseline utility that absorbs little of a misspecified satiation. Finally, on observed data the gain is smaller than on the twins and lies mostly in the model fit and the predicted quantities, while for welfare analysis the two models give nearly the same answers on the CNS and EPF data. These conclusions hold under additive separability, i.i.d.\ Gumbel errors and $\sigma = 1$, on one draw and one split of each dataset. In the author's view, the DCC-NN is a practical complement to the MDCEV where the form of the baseline utility is uncertain, since it keeps every economic output of the MDCEV while letting the data shape that function.

\section*{Acknowledgements}

This research was funded by ANID/FONDECYT/Iniciaci\'on 11260160, project ``Developing Machine Learning Methods to Analyze Discrete-Continuous Choices''.

\section*{Declaration of generative AI and AI-assisted technologies in the manuscript preparation process}

During the preparation of this work the author used Claude (Anthropic), through Claude Code and Claude Cowork, to write and test the code of the data generation, estimation and evaluation, to draft and edit the text, and to generate its tables and figures from the results. After using this tool, the author reviewed and edited the content as needed and takes full responsibility for the content of the published article.

\appendix
\section{Regularity battery and elasticities by good}
\label{app:regularity}

This appendix reports the elasticities of Section~\ref{sec:evaluation} in more detail than Section~\ref{sec:results}, specifically the regularity battery, the aggregates of the elasticities by the simple mean over rows, and the recovery of the own-price and income elasticities by good on the eleven datasets with a truth. All of them are computed on the test rows, with the $\Ndraw = 1{,}000$ draws shared by every model of a dataset, and from the elasticities of expected demand \eqref{eq:elasticities}.

The battery checks that the elasticities of each fitted model satisfy the properties that Section~\ref{sec:framework} establishes for every model of the class. It has four parts. Firstly, the expected signs. The battery reports the share of pairs $(n, j)$ of a row and an inside good whose own-price elasticity is positive ($e_{njj} > 0$), and the share of pairs $(n, k)$, the outside good included, whose income elasticity is negative ($\eta_{nk} < 0$), i.e., the shares with the wrong sign. An own-price elasticity cannot be positive because demand decreases in its own price, and an income elasticity cannot be negative because additive separability rules out inferior goods (both in Section~\ref{sec:framework}). Since an elasticity is set to zero where no draw consumes the good (Section~\ref{sec:design}), both shares count strict inequalities only, so that such rows do not count as a wrong sign.

The second and third parts are the aggregations of Engel and Cournot. With $w_{nk} = p_{nk}\,\widehat{\Expect}[x_{nk}]/\Bud_n$ the expected budget share of good $k$ (with $p_{n0} = p_0$ for the outside good), the battery reports:

\begin{equation}
  \max_{n}\, \Bigl| \sum_{k=0}^{\Ngoods} w_{nk}\,\eta_{nk} - 1 \Bigr|
  \label{eq:engel}
\end{equation}

and

\begin{equation}
  \max_{n,\,m}\, \Bigl| \sum_{k=0}^{\Ngoods} w_{nk}\,e_{nkm} + w_{nm} \Bigr| ,
  \qquad m = 1,\dots,\Ngoods ,
  \label{eq:cournot}
\end{equation}

where both sums run over all goods, the numeraire included. Both identities follow from adding-up. Demand adds up in every draw (Section~\ref{sec:framework}), and the simulated mean is linear in the draws, so that $p_0\,\widehat{\Expect}[x_{n0}] + \sum_{j} p_{nj}\,\widehat{\Expect}[x_{nj}] = \Bud_n$ holds exactly at any prices and budget. Its derivative with respect to $\Bud_n$, multiplied by $\Bud_n$ and written in shares and elasticities, is the Engel aggregation, and its derivative with respect to $p_{nm}$, multiplied by $p_{nm}/\Bud_n$, is the Cournot aggregation. For this reason, the shares $w_{nk}$ are those predicted by the model itself, from the same draws as its elasticities. With shares from other draws, the identities would fail by simulation noise alone.

Finally, the fourth part checks homogeneity of degree zero in prices and budget. The prices of all goods, the numeraire included, and the budget are multiplied together by $\chi \in \{0.01, 0.1, 10, 100\}$, and demand is solved again on the same draws. The numeraire is included because scaling the inside prices and the budget alone would change its relative price, and demand would then move (Section~\ref{sec:framework}). The battery reports the largest absolute change in the demand of an inside good and the largest relative change in the demand of the outside good, over rows and draws, and Table~\ref{tab:appc-regularity} gives the largest of them over the four scales. Since the change in the demand of an inside good is absolute, it is in the units of that good's demand, and its size depends on the scale of the data.

Every model compared satisfies the four properties exactly, at any value of its parameters, since each property follows from the Kuhn-Tucker solution of Section~\ref{sec:framework} for given $(\psi, \gamma, \alpha)$, and the DCC-NN changes only $\psi$. The battery hence verifies the computation of the elasticities, and not a property that distinguishes the models. For that reason it is reported as point values, with no interval and no comparison between models.

Table~\ref{tab:appc-regularity} reports the battery for the comparator and the DCC-NN on the fourteen datasets of the body. No elasticity has the wrong sign on any dataset, for either model. The Engel aggregation holds to within $1.9\times10^{-15}$ and the Cournot aggregation to within $2.0\times10^{-15}$, i.e., to the precision of floating-point arithmetic. Homogeneity holds to within $3.8\times10^{-10}$ on every dataset except the EPF pair, where the largest deviation is $1.3\times10^{-7}$ on the twin and $3.0\times10^{-8}$ on the observed data, both in the units of the demand of the good. Section~\ref{sec:res-synthetic} quotes the largest of these deviations for every dataset of the paper. The battery is also reported for the observed time-use data, whose elasticities are otherwise left out (Section~\ref{sec:pairs}).

\begin{table}[htbp]
\centering
\caption{Regularity battery on test}
\label{tab:appc-regularity}
\footnotesize
\setlength{\tabcolsep}{4pt}
\begin{tabularx}{\textwidth}{@{}Llrrrrr@{}}
\toprule
Dataset & Model & Own price $>0$ & Income $<0$ & Engel & Cournot & Homogeneity \\
\midrule
\dsNull & MDCEV & $0.000$ & $0.000$ & $8.9\times10^{-16}$ & $1.1\times10^{-15}$ & $7.8\times10^{-11}$ \\
 & DCC-NN & $0.000$ & $0.000$ & $8.9\times10^{-16}$ & $6.7\times10^{-16}$ & $6.5\times10^{-11}$ \\
\dsBase & MDCEV & $0.000$ & $0.000$ & $1.3\times10^{-15}$ & $6.7\times10^{-16}$ & $9.5\times10^{-11}$ \\
 & DCC-NN & $0.000$ & $0.000$ & $1.1\times10^{-15}$ & $1.0\times10^{-15}$ & $9.1\times10^{-11}$ \\
\dsNonlinear & MDCEV & $0.000$ & $0.000$ & $8.9\times10^{-16}$ & $7.8\times10^{-16}$ & $9.5\times10^{-11}$ \\
 & DCC-NN & $0.000$ & $0.000$ & $8.9\times10^{-16}$ & $1.9\times10^{-15}$ & $9.3\times10^{-11}$ \\
\dsNetwork & MDCEV & $0.000$ & $0.000$ & $6.7\times10^{-16}$ & $7.8\times10^{-16}$ & $9.1\times10^{-11}$ \\
 & DCC-NN & $0.000$ & $0.000$ & $8.9\times10^{-16}$ & $2.0\times10^{-15}$ & $7.3\times10^{-11}$ \\
\dsSpecific & MDCEV & $0.000$ & $0.000$ & $1.3\times10^{-15}$ & $1.8\times10^{-15}$ & $9.5\times10^{-11}$ \\
 & DCC-NN & $0.000$ & $0.000$ & $8.9\times10^{-16}$ & $7.8\times10^{-16}$ & $8.0\times10^{-11}$ \\
\dsSixteen & MDCEV & $0.000$ & $0.000$ & $8.9\times10^{-16}$ & $3.3\times10^{-16}$ & $3.8\times10^{-10}$ \\
 & DCC-NN & $0.000$ & $0.000$ & $1.0\times10^{-15}$ & $4.4\times10^{-16}$ & $3.1\times10^{-10}$ \\
\dsGamma & MDCEV & $0.000$ & $0.000$ & $1.1\times10^{-15}$ & $4.4\times10^{-16}$ & $9.1\times10^{-11}$ \\
 & DCC-NN & $0.000$ & $0.000$ & $1.1\times10^{-15}$ & $2.0\times10^{-15}$ & $1.4\times10^{-10}$ \\
\dsAlpha & MDCEV & $0.000$ & $0.000$ & $8.9\times10^{-16}$ & $5.0\times10^{-16}$ & $9.1\times10^{-11}$ \\
 & DCC-NN & $0.000$ & $0.000$ & $8.9\times10^{-16}$ & $1.1\times10^{-15}$ & $8.0\times10^{-11}$ \\
\midrule
Time use, twin & MDCEV & $0.000$ & $0.000$ & $4.4\times10^{-16}$ & $1.9\times10^{-16}$ & $2.1\times10^{-13}$ \\
 & DCC-NN & $0.000$ & $0.000$ & $6.7\times10^{-16}$ & $2.2\times10^{-16}$ & $1.9\times10^{-13}$ \\
Time use, observed & MDCEV & $0.000$ & $0.000$ & $6.7\times10^{-16}$ & $1.1\times10^{-16}$ & $7.8\times10^{-14}$ \\
 & DCC-NN & $0.000$ & $0.000$ & $6.7\times10^{-16}$ & $1.7\times10^{-16}$ & $6.8\times10^{-14}$ \\
CNS, twin & MDCEV & $0.000$ & $0.000$ & $1.8\times10^{-15}$ & $1.7\times10^{-16}$ & $1.4\times10^{-10}$ \\
 & DCC-NN & $0.000$ & $0.000$ & $8.9\times10^{-16}$ & $2.2\times10^{-16}$ & $7.6\times10^{-11}$ \\
CNS, observed & MDCEV & $0.000$ & $0.000$ & $1.0\times10^{-15}$ & $1.7\times10^{-17}$ & $5.1\times10^{-11}$ \\
 & DCC-NN & $0.000$ & $0.000$ & $6.7\times10^{-16}$ & $1.4\times10^{-17}$ & $4.7\times10^{-11}$ \\
EPF, twin & MDCEV & $0.000$ & $0.000$ & $1.9\times10^{-15}$ & $5.0\times10^{-16}$ & $1.2\times10^{-7}$ \\
 & DCC-NN & $0.000$ & $0.000$ & $1.9\times10^{-15}$ & $4.7\times10^{-16}$ & $1.3\times10^{-7}$ \\
EPF, observed & MDCEV & $0.000$ & $0.000$ & $1.7\times10^{-15}$ & $1.4\times10^{-16}$ & $2.9\times10^{-8}$ \\
 & DCC-NN & $0.000$ & $0.000$ & $8.9\times10^{-16}$ & $1.1\times10^{-16}$ & $3.0\times10^{-8}$ \\
\bottomrule
\end{tabularx}
\tabnotes{Own price $>0$ and Income $<0$: the share of (row, good) pairs with a positive own-price elasticity or a negative income elasticity. Engel, Cournot and homogeneity: the largest absolute deviation from the Engel and Cournot aggregations and from homogeneity of degree zero in prices and budget (the largest over the scales $0.01$, $0.1$, $10$ and $100$).}
\end{table}

The elasticities \eqref{eq:elasticities} are per row, and two aggregates over the $\Nobs$ test rows are computed for each good $k$ and price $m$ (and likewise for the budget), namely the simple mean and the demand-weighted mean of Section~\ref{sec:evaluation}:

\begin{equation}
  \bar{e}_{km} = \frac{1}{\Nobs} \sum_{n=1}^{\Nobs} e_{nkm},
  \qquad
  \tilde{e}_{km} = \frac{\sum_{n} e_{nkm}\,\widehat{\Expect}[x_{nk}]}
                        {\sum_{n} \widehat{\Expect}[x_{nk}]} .
  \label{eq:simple-mean}
\end{equation}

A row on which no draw consumes good $k$ enters the simple mean with an elasticity of zero, and the demand-weighted mean with a weight of zero. Section~\ref{sec:results} uses the demand-weighted mean for two reasons. Firstly, it has a meaning of its own: it is the elasticity of total expected demand to the same proportional change of the price (or of the budget) in every row. Secondly, the simple mean can be dominated by rows on which the good is almost always a corner, whose expected demand is near zero and whose elasticity is extreme, while these rows carry almost no weight in the demand-weighted mean. Neither aggregate is compared with that of the truth, so that both are reported as predictions of each model, and the recovery of the elasticities is measured row by row instead (see below).

Table~\ref{tab:appc-aggregates} reports, for the comparator and the DCC-NN, the smallest and the largest aggregate over the inside goods of the own-price and the income elasticity. The observed time-use data are left out (Section~\ref{sec:pairs}). In every inside good of the thirteen datasets reported, and for both models, the simple mean is larger in absolute value than the demand-weighted mean (e.g., on \dsNonlinear{} the own-price elasticity of the comparator lies between $-1.687$ and $-1.610$ by the simple mean and between $-1.391$ and $-1.273$ by the demand-weighted mean). The simple means that depart most from the demand-weighted ones are those of the DCC-NN, namely on \dsSixteen{} ($-5.162$ to $-1.655$ for the own price, against $-1.458$ to $-1.336$ by the demand-weighted mean), on the EPF twin ($-6.855$ to $-1.613$, against $-1.602$ to $-1.451$) and on the observed EPF data (an income elasticity of $1.018$ to $7.844$ by the simple mean, against $0.990$ to $1.670$ by the demand-weighted mean, where the comparator gives $1.019$ to $2.984$ and $0.991$ to $1.672$). These extremes are consistent with rows of expected demand near zero, of the kind described above, although they are not decomposed by row here. On the observed CNS and EPF data the two models lie close to each other by the demand-weighted mean (e.g., an own-price elasticity of $-1.147$ to $-0.940$ for the comparator and $-1.154$ to $-0.953$ for the DCC-NN on the CNS data), as Section~\ref{sec:res-pairs} reports.

\begin{table}[htbp]
\centering
\caption{Aggregate elasticities on test}
\label{tab:appc-aggregates}
\footnotesize
\setlength{\tabcolsep}{4pt}
\begin{tabularx}{\textwidth}{@{}Llrrrr@{}}
\toprule
 & & \multicolumn{2}{c}{Own price} & \multicolumn{2}{c}{Income} \\
\cmidrule(lr){3-4}\cmidrule(lr){5-6}
Dataset & Model & Simple mean & Demand-weighted & Simple mean & Demand-weighted \\
\midrule
\dsNull & MDCEV & $-1.941$ to $-1.578$ & $-1.365$ to $-1.252$ & $1.078$ to $1.235$ & $1.003$ to $1.015$ \\
 & DCC-NN & $-1.945$ to $-1.581$ & $-1.366$ to $-1.254$ & $1.123$ to $1.229$ & $1.003$ to $1.015$ \\
\dsBase & MDCEV & $-1.859$ to $-1.645$ & $-1.388$ to $-1.272$ & $1.102$ to $1.158$ & $1.004$ to $1.013$ \\
 & DCC-NN & $-1.755$ to $-1.609$ & $-1.340$ to $-1.261$ & $1.101$ to $1.146$ & $1.004$ to $1.014$ \\
\dsNonlinear & MDCEV & $-1.687$ to $-1.610$ & $-1.391$ to $-1.273$ & $1.056$ to $1.147$ & $1.003$ to $1.014$ \\
 & DCC-NN & $-1.757$ to $-1.612$ & $-1.339$ to $-1.263$ & $1.077$ to $1.158$ & $1.003$ to $1.015$ \\
\dsNetwork & MDCEV & $-1.782$ to $-1.600$ & $-1.399$ to $-1.286$ & $1.085$ to $1.155$ & $1.004$ to $1.014$ \\
 & DCC-NN & $-1.665$ to $-1.585$ & $-1.347$ to $-1.274$ & $1.063$ to $1.132$ & $1.003$ to $1.015$ \\
\dsSpecific & MDCEV & $-1.756$ to $-1.640$ & $-1.391$ to $-1.276$ & $1.077$ to $1.135$ & $1.003$ to $1.016$ \\
 & DCC-NN & $-2.397$ to $-1.602$ & $-1.344$ to $-1.280$ & $1.096$ to $1.371$ & $1.003$ to $1.017$ \\
\dsSixteen & MDCEV & $-2.061$ to $-1.694$ & $-1.471$ to $-1.351$ & $1.073$ to $1.235$ & $1.003$ to $1.016$ \\
 & DCC-NN & $-5.162$ to $-1.655$ & $-1.458$ to $-1.336$ & $1.070$ to $2.763$ & $1.003$ to $1.016$ \\
\dsGamma & MDCEV & $-1.852$ to $-1.607$ & $-1.393$ to $-1.275$ & $1.064$ to $1.183$ & $1.002$ to $1.011$ \\
 & DCC-NN & $-1.844$ to $-1.607$ & $-1.359$ to $-1.274$ & $1.063$ to $1.175$ & $1.002$ to $1.012$ \\
\dsAlpha & MDCEV & $-1.838$ to $-1.587$ & $-1.401$ to $-1.262$ & $1.117$ to $1.146$ & $1.006$ to $1.013$ \\
 & DCC-NN & $-1.677$ to $-1.570$ & $-1.355$ to $-1.260$ & $1.076$ to $1.120$ & $1.006$ to $1.013$ \\
\midrule
Time use, twin & MDCEV & $-1.621$ to $-1.572$ & $-1.577$ to $-1.554$ & $1.048$ to $1.087$ & $1.041$ to $1.082$ \\
 & DCC-NN & $-1.636$ to $-1.560$ & $-1.562$ to $-1.487$ & $1.058$ to $1.086$ & $1.048$ to $1.071$ \\
CNS, twin & MDCEV & $-2.027$ to $-1.590$ & $-1.616$ to $-1.499$ & $1.041$ to $1.238$ & $1.003$ to $1.085$ \\
 & DCC-NN & $-1.924$ to $-1.573$ & $-1.605$ to $-1.417$ & $1.050$ to $1.220$ & $1.002$ to $1.088$ \\
CNS, observed & MDCEV & $-1.297$ to $-1.006$ & $-1.147$ to $-0.940$ & $1.156$ to $1.498$ & $1.084$ to $1.322$ \\
 & DCC-NN & $-1.291$ to $-1.015$ & $-1.154$ to $-0.953$ & $1.144$ to $1.462$ & $1.078$ to $1.304$ \\
EPF, twin & MDCEV & $-2.706$ to $-1.600$ & $-1.611$ to $-1.501$ & $1.040$ to $1.405$ & $1.015$ to $1.073$ \\
 & DCC-NN & $-6.855$ to $-1.613$ & $-1.602$ to $-1.451$ & $1.052$ to $2.918$ & $1.006$ to $1.081$ \\
EPF, observed & MDCEV & $-1.964$ to $-0.723$ & $-1.049$ to $-0.694$ & $1.019$ to $2.984$ & $0.991$ to $1.672$ \\
 & DCC-NN & $-5.269$ to $-0.721$ & $-1.053$ to $-0.692$ & $1.018$ to $7.844$ & $0.990$ to $1.670$ \\
\bottomrule
\end{tabularx}
\tabnotes{Family G, the predictions of each model. For each inside good, the own-price and the income elasticity \eqref{eq:elasticities} aggregated over the test rows by their simple mean \eqref{eq:simple-mean} and by their demand-weighted mean (Section~\ref{sec:evaluation}); each cell gives the smallest and the largest aggregate over the inside goods. A row on which no draw consumes a good enters the simple mean with an elasticity of zero and the demand-weighted mean with a weight of zero. The observed time-use data are not reported (Section~\ref{sec:pairs}).}
\end{table}

Where a truth exists, its elasticities are computed in the same way and on the same draws, and each model is compared with them row by row. The appendix reports the weighted RMSE \eqref{eq:weighted} by good, each row weighted by the truth's expected demand of the good whose demand responds, namely good $j$ for its own-price elasticity (over the inside goods) and good $k$ for its income elasticity (over the inside goods and the outside good). Tables~\ref{tab:appc-elasticities-s11-null} to~\ref{tab:appc-elasticities-s11-ps-epf} give the weighted RMSE of the comparator, the correct specification (except on \dsNull{}, where it is the comparator) and the DCC-NN, with the paired $95\%$ interval of the comparator minus the DCC-NN, on the eight synthetic datasets in the order of Section~\ref{sec:res-synthetic} and on the three twins. Tables~\ref{tab:res-elasticities} and~\ref{tab:res-twins-recovery} count, for each dataset, the goods in which that interval lies above zero, includes zero or lies below zero.

The weights make rows of low true demand nearly irrelevant, yet a weighted RMSE can still be dominated by one row of nearly no weight (Section~\ref{sec:evaluation}). On four of the synthetic datasets (\dsGamma{}, \dsAlpha{}, \dsSpecific{} and \dsSixteen{}), the figures that stand above those of the other goods are dominated by one row or a few rows, through three mechanisms. Firstly, the truth itself predicts a demand near zero on one row, so that its own elasticities there are extreme and every model is far from them. This is the case of good~1 of \dsSpecific{}, where the weighted RMSE of the own-price elasticity is $0.179$, $0.168$ and $0.168$ for the comparator, the correct specification and the DCC-NN, and that of the income elasticity $0.074$ for the three. Secondly, a model predicts a demand near zero on a row where the truth does not, so that the model's elasticity there is extreme. This is the case of goods 9, 10, 13 and 14 of \dsSixteen{} (e.g., $0.274$ and $0.202$ for the correct specification on goods 9 and 10, and $0.284$ for the DCC-NN on good~14), with goods 1, 8 and 15 of the DCC-NN ($0.047$ to $0.069$) as milder cases of the same mechanism. It is also the case of good~1 of \dsAlpha{}, where the comparator's figure ($0.148$ for the own price, against $0.084$ to $0.093$ on the other inside goods, and $0.054$ for the income elasticity, against $0.010$ to $0.012$) is dominated by one row on which the comparator predicts a demand near zero. The goods of \dsSpecific{}, \dsSixteen{} and \dsAlpha{} are listed in the note of Table~\ref{tab:res-elasticities} and not interpreted, since their paired intervals are driven by those rows (on good~1 of \dsAlpha{} only the comparator is affected). Thirdly, the weight can concentrate on a few rows of large budget, since the truth's expected demand grows with the budget and the synthetic budgets are lognormal (Section~\ref{sec:synthetic}). This is the case of good~1 of \dsGamma{}, where a few rows carry most of the comparator's weighted error, the largest of them a row of large budget. Since that row carries much weight rather than nearly none, the figure is interpreted as it stands.

Outside the goods above, the tables of the synthetic datasets follow one order in most goods, namely the correct specification lowest, the DCC-NN next and the comparator highest. On \dsNull{}, where the comparator is itself the correct specification, the two models lie close to each other in every good, except that on good~2 the weighted RMSE of both is at least eight times that of any other inside good ($0.092$ and $0.115$ for the own price, against $0.005$ to $0.011$), a figure that is not decomposed by row and whose size is not interpreted. On the two datasets with a varying satiation, the weighted RMSE of the DCC-NN lies well above that of the correct specification and, in one elasticity of each, close to that of the comparator. On \dsGamma{} the weighted RMSE of the own-price elasticity is $0.029$ to $0.042$ for the DCC-NN, against $0.051$ to $0.080$ for the comparator and $0.007$ to $0.014$ for the correct specification, and that of the income elasticity is $0.010$ to $0.025$, against $0.011$ to $0.025$ and $0.001$ to $0.006$. On \dsAlpha{}, goods 2 to 4, the own-price figure is $0.074$ to $0.086$ for the DCC-NN, against $0.084$ to $0.093$ and $0.014$ to $0.028$. Section~\ref{sec:res-synthetic} interprets this pattern as consistent with a baseline utility that absorbs little of a satiation that varies across individuals. On \dsInteraction{}, \dsNonlinear{} and \dsNetwork{}, a few figures depart from this order, and they are not decomposed by row. On goods~2 and~3 of \dsInteraction{} the correct specification lies above the DCC-NN ($0.054$ and $0.049$ for the own price, against $0.019$ and $0.018$, and $0.027$ and $0.024$ for the income elasticity, against $0.005$ and $0.006$). On good~1 of \dsNonlinear{} the correct specification lies above both other models ($0.185$ for the own price and $0.090$ for the income elasticity, against $0.026$ and $0.004$ for the DCC-NN), and on good~1 of \dsNetwork{} the comparator lies well above its other inside goods ($0.166$ for the own price, against $0.058$ to $0.071$, and $0.066$ for the income elasticity, against $0.009$ to $0.010$). These figures are reported, but their size is not interpreted. The figure of good~1 of \dsNetwork{} enters the counts of Table~\ref{tab:res-elasticities} by the sign of its interval.

Among the twins, the time-use twin follows the same order for the own-price elasticity in every good (the weighted RMSE of the DCC-NN between $0.017$ and $0.031$, against $0.026$ to $0.120$ for the comparator and $0.012$ to $0.018$ for the correct specification). On the CNS and EPF twins a few figures depart from it, and they are not decomposed by row. On the CNS twin these are the comparator on golf ($0.893$), hunting of large game ($0.758$) and trapping ($0.356$), and the correct specification on fishing ($0.852$) and downhill skiing ($0.698$), all for the own-price elasticity. On the EPF twin they are the comparator on other food ($9.895$ for the own price, $3.842$ for the income elasticity) and the three models on coffee ($2.289$, $2.919$ and $13.748$ for the own price, the last the DCC-NN's), a good that is a corner in nearly every row. These figures are reported as they stand, and their size is not interpreted. The counts of Table~\ref{tab:res-twins-recovery} include them, by the sign of their paired intervals (on coffee the interval of the own-price elasticity, $-11.460$ [$-22.337$, $1.935$], spans zero).

\begin{table}[htbp]
\centering
\caption{Recovery of the elasticities by good on test, \dsNull}
\label{tab:appc-elasticities-s11-null}
\footnotesize
\setlength{\tabcolsep}{4pt}
\begin{tabularx}{\textwidth}{@{}Lrrrrr@{}}
\toprule
Good & MDCEV & Correct & DCC-NN & MDCEV $-$ DCC-NN & $95\%$ interval \\
\midrule
\multicolumn{6}{@{}l}{\emph{Own price}} \\
Good 1 & $0.011$ &  & $0.009$ & $0.002$ & \mbox{[$-0.001$, $0.005$]} \\
Good 2 & $0.092$ &  & $0.115$ & $-0.023$ & \mbox{[$-0.042$, $0.006$]} \\
Good 3 & $0.009$ &  & $0.010$ & $-0.0003$ & \mbox{[$-0.0006$, $-0.0001$]} \\
Good 4 & $0.005$ &  & $0.007$ & $-0.002$ & \mbox{[$-0.003$, $-0.001$]} \\
\midrule
\multicolumn{6}{@{}l}{\emph{Income}} \\
Outside good & $0.001$ &  & $0.001$ & $-0.00003$ & \mbox{[$-0.00005$, $-0.00001$]} \\
Good 1 & $0.004$ &  & $0.003$ & $0.001$ & \mbox{[$-0.001$, $0.003$]} \\
Good 2 & $0.040$ &  & $0.050$ & $-0.010$ & \mbox{[$-0.018$, $0.004$]} \\
Good 3 & $0.004$ &  & $0.004$ & $-0.00005$ & \mbox{[$-0.00012$, $0.00001$]} \\
Good 4 & $0.003$ &  & $0.003$ & $-0.0005$ & \mbox{[$-0.0009$, $-0.0002$]} \\
\bottomrule
\end{tabularx}
\tabnotes{Weighted RMSE \eqref{eq:weighted} of the elasticity of each good against that of the truth, over the test rows, each row weighted by the truth's expected demand of the good. Lower is better; a positive difference favours the DCC-NN. $95\%$ interval: the paired bootstrap interval of the difference. A weighted RMSE can be dominated by one row of nearly no weight where a model, or the truth, predicts a demand near zero. On \dsNull{} the MDCEV is itself the correct specification, so that the column Correct is blank.}
\end{table}

\begin{table}[htbp]
\centering
\caption{Recovery of the elasticities by good on test, \dsBase}
\label{tab:appc-elasticities-s11-base}
\footnotesize
\setlength{\tabcolsep}{4pt}
\begin{tabularx}{\textwidth}{@{}Lrrrrr@{}}
\toprule
Good & MDCEV & Correct & DCC-NN & MDCEV $-$ DCC-NN & $95\%$ interval \\
\midrule
\multicolumn{6}{@{}l}{\emph{Own price}} \\
Good 1 & $0.098$ & $0.009$ & $0.018$ & $0.080$ & \mbox{[$0.046$, $0.108$]} \\
Good 2 & $0.065$ & $0.054$ & $0.019$ & $0.046$ & \mbox{[$0.039$, $0.054$]} \\
Good 3 & $0.062$ & $0.049$ & $0.018$ & $0.044$ & \mbox{[$0.037$, $0.052$]} \\
Good 4 & $0.056$ & $0.006$ & $0.016$ & $0.040$ & \mbox{[$0.035$, $0.046$]} \\
\midrule
\multicolumn{6}{@{}l}{\emph{Income}} \\
Outside good & $0.004$ & $0.001$ & $0.002$ & $0.002$ & \mbox{[$0.002$, $0.003$]} \\
Good 1 & $0.024$ & $0.003$ & $0.005$ & $0.020$ & \mbox{[$0.004$, $0.033$]} \\
Good 2 & $0.010$ & $0.027$ & $0.005$ & $0.005$ & \mbox{[$0.001$, $0.010$]} \\
Good 3 & $0.010$ & $0.024$ & $0.006$ & $0.004$ & \mbox{[$0.003$, $0.005$]} \\
Good 4 & $0.008$ & $0.002$ & $0.003$ & $0.004$ & \mbox{[$0.004$, $0.005$]} \\
\bottomrule
\end{tabularx}
\tabnotes{Weighted RMSE \eqref{eq:weighted} of the elasticity of each good against that of the truth, over the test rows, each row weighted by the truth's expected demand of the good. Lower is better; a positive difference favours the DCC-NN. $95\%$ interval: the paired bootstrap interval of the difference. A weighted RMSE can be dominated by one row of nearly no weight where a model, or the truth, predicts a demand near zero.}
\end{table}

\begin{table}[htbp]
\centering
\caption{Recovery of the elasticities by good on test, \dsNonlinear}
\label{tab:appc-elasticities-s11-rung3}
\footnotesize
\setlength{\tabcolsep}{4pt}
\begin{tabularx}{\textwidth}{@{}Lrrrrr@{}}
\toprule
Good & MDCEV & Correct & DCC-NN & MDCEV $-$ DCC-NN & $95\%$ interval \\
\midrule
\multicolumn{6}{@{}l}{\emph{Own price}} \\
Good 1 & $0.090$ & $0.185$ & $0.026$ & $0.063$ & \mbox{[$0.034$, $0.095$]} \\
Good 2 & $0.070$ & $0.042$ & $0.028$ & $0.043$ & \mbox{[$0.034$, $0.052$]} \\
Good 3 & $0.072$ & $0.010$ & $0.039$ & $0.032$ & \mbox{[$0.011$, $0.052$]} \\
Good 4 & $0.060$ & $0.008$ & $0.027$ & $0.033$ & \mbox{[$0.027$, $0.040$]} \\
\midrule
\multicolumn{6}{@{}l}{\emph{Income}} \\
Outside good & $0.004$ & $0.001$ & $0.002$ & $0.002$ & \mbox{[$0.002$, $0.002$]} \\
Good 1 & $0.011$ & $0.090$ & $0.004$ & $0.007$ & \mbox{[$0.004$, $0.010$]} \\
Good 2 & $0.010$ & $0.021$ & $0.004$ & $0.006$ & \mbox{[$0.003$, $0.009$]} \\
Good 3 & $0.010$ & $0.004$ & $0.013$ & $-0.003$ & \mbox{[$-0.012$, $0.005$]} \\
Good 4 & $0.011$ & $0.003$ & $0.005$ & $0.005$ & \mbox{[$0.003$, $0.009$]} \\
\bottomrule
\end{tabularx}
\tabnotes{Weighted RMSE \eqref{eq:weighted} of the elasticity of each good against that of the truth, over the test rows, each row weighted by the truth's expected demand of the good. Lower is better; a positive difference favours the DCC-NN. $95\%$ interval: the paired bootstrap interval of the difference. A weighted RMSE can be dominated by one row of nearly no weight where a model, or the truth, predicts a demand near zero.}
\end{table}

\begin{table}[htbp]
\centering
\caption{Recovery of the elasticities by good on test, \dsNetwork}
\label{tab:appc-elasticities-s11-rung4}
\footnotesize
\setlength{\tabcolsep}{4pt}
\begin{tabularx}{\textwidth}{@{}Lrrrrr@{}}
\toprule
Good & MDCEV & Correct & DCC-NN & MDCEV $-$ DCC-NN & $95\%$ interval \\
\midrule
\multicolumn{6}{@{}l}{\emph{Own price}} \\
Good 1 & $0.166$ & $0.010$ & $0.026$ & $0.141$ & \mbox{[$0.038$, $0.246$]} \\
Good 2 & $0.070$ & $0.010$ & $0.027$ & $0.043$ & \mbox{[$0.034$, $0.053$]} \\
Good 3 & $0.071$ & $0.008$ & $0.027$ & $0.045$ & \mbox{[$0.033$, $0.055$]} \\
Good 4 & $0.058$ & $0.008$ & $0.026$ & $0.032$ & \mbox{[$0.027$, $0.039$]} \\
\midrule
\multicolumn{6}{@{}l}{\emph{Income}} \\
Outside good & $0.004$ & $0.001$ & $0.002$ & $0.002$ & \mbox{[$0.002$, $0.002$]} \\
Good 1 & $0.066$ & $0.002$ & $0.004$ & $0.062$ & \mbox{[$0.004$, $0.118$]} \\
Good 2 & $0.010$ & $0.004$ & $0.004$ & $0.006$ & \mbox{[$0.003$, $0.009$]} \\
Good 3 & $0.009$ & $0.003$ & $0.005$ & $0.004$ & \mbox{[$0.003$, $0.005$]} \\
Good 4 & $0.009$ & $0.003$ & $0.005$ & $0.004$ & \mbox{[$0.003$, $0.005$]} \\
\bottomrule
\end{tabularx}
\tabnotes{Weighted RMSE \eqref{eq:weighted} of the elasticity of each good against that of the truth, over the test rows, each row weighted by the truth's expected demand of the good. Lower is better; a positive difference favours the DCC-NN. $95\%$ interval: the paired bootstrap interval of the difference. A weighted RMSE can be dominated by one row of nearly no weight where a model, or the truth, predicts a demand near zero.}
\end{table}

\begin{table}[htbp]
\centering
\caption{Recovery of the elasticities by good on test, \dsSpecific}
\label{tab:appc-elasticities-s11-altspec}
\footnotesize
\setlength{\tabcolsep}{4pt}
\begin{tabularx}{\textwidth}{@{}Lrrrrr@{}}
\toprule
Good & MDCEV & Correct & DCC-NN & MDCEV $-$ DCC-NN & $95\%$ interval \\
\midrule
\multicolumn{6}{@{}l}{\emph{Own price}} \\
Good 1 & $0.179$ & $0.168$ & $0.168$ & $0.011$ & \mbox{[$0.004$, $0.057$]} \\
Good 2 & $0.067$ & $0.023$ & $0.016$ & $0.051$ & \mbox{[$0.043$, $0.058$]} \\
Good 3 & $0.092$ & $0.009$ & $0.013$ & $0.078$ & \mbox{[$0.060$, $0.095$]} \\
Good 4 & $0.052$ & $0.008$ & $0.013$ & $0.038$ & \mbox{[$0.034$, $0.043$]} \\
\midrule
\multicolumn{6}{@{}l}{\emph{Income}} \\
Outside good & $0.004$ & $0.001$ & $0.002$ & $0.002$ & \mbox{[$0.002$, $0.003$]} \\
Good 1 & $0.074$ & $0.074$ & $0.074$ & $0.0005$ & \mbox{[$0.0002$, $0.0076$]} \\
Good 2 & $0.010$ & $0.011$ & $0.005$ & $0.005$ & \mbox{[$0.002$, $0.008$]} \\
Good 3 & $0.012$ & $0.003$ & $0.003$ & $0.009$ & \mbox{[$0.007$, $0.011$]} \\
Good 4 & $0.008$ & $0.003$ & $0.004$ & $0.004$ & \mbox{[$0.003$, $0.006$]} \\
\bottomrule
\end{tabularx}
\tabnotes{Weighted RMSE \eqref{eq:weighted} of the elasticity of each good against that of the truth, over the test rows, each row weighted by the truth's expected demand of the good. Lower is better; a positive difference favours the DCC-NN. $95\%$ interval: the paired bootstrap interval of the difference. A weighted RMSE can be dominated by one row of nearly no weight where a model, or the truth, predicts a demand near zero. Not interpreted here: good 1 (one row, where the truth itself predicts a demand near zero).}
\end{table}

\begin{table}[htbp]
\centering
\caption{Recovery of the elasticities by good on test, \dsSixteen}
\label{tab:appc-elasticities-s11-j16}
\footnotesize
\setlength{\tabcolsep}{4pt}
\begin{tabularx}{\textwidth}{@{}Lrrrrr@{}}
\toprule
Good & MDCEV & Correct & DCC-NN & MDCEV $-$ DCC-NN & $95\%$ interval \\
\midrule
\multicolumn{6}{@{}l}{\emph{Own price}} \\
Good 1 & $0.038$ & $0.031$ & $0.057$ & $-0.019$ & \mbox{[$-0.051$, $0.019$]} \\
Good 2 & $0.105$ & $0.012$ & $0.017$ & $0.089$ & \mbox{[$0.026$, $0.152$]} \\
Good 3 & $0.158$ & $0.027$ & $0.032$ & $0.126$ & \mbox{[$0.004$, $0.233$]} \\
Good 4 & $0.044$ & $0.014$ & $0.018$ & $0.027$ & \mbox{[$0.018$, $0.040$]} \\
Good 5 & $0.045$ & $0.010$ & $0.014$ & $0.030$ & \mbox{[$0.022$, $0.041$]} \\
Good 6 & $0.102$ & $0.012$ & $0.017$ & $0.085$ & \mbox{[$0.020$, $0.145$]} \\
Good 7 & $0.047$ & $0.025$ & $0.016$ & $0.032$ & \mbox{[$0.019$, $0.042$]} \\
Good 8 & $0.058$ & $0.022$ & $0.047$ & $0.011$ & \mbox{[$-0.017$, $0.038$]} \\
Good 9 & $0.041$ & $0.274$ & $0.018$ & $0.023$ & \mbox{[$0.012$, $0.034$]} \\
Good 10 & $0.043$ & $0.202$ & $0.014$ & $0.029$ & \mbox{[$0.023$, $0.036$]} \\
Good 11 & $0.052$ & $0.015$ & $0.021$ & $0.031$ & \mbox{[$0.018$, $0.044$]} \\
Good 12 & $0.034$ & $0.007$ & $0.014$ & $0.019$ & \mbox{[$0.013$, $0.027$]} \\
Good 13 & $0.411$ & $0.010$ & $0.217$ & $0.195$ & \mbox{[$-0.287$, $0.615$]} \\
Good 14 & $0.045$ & $0.198$ & $0.284$ & $-0.239$ & \mbox{[$-0.485$, $0.024$]} \\
Good 15 & $0.053$ & $0.024$ & $0.069$ & $-0.016$ & \mbox{[$-0.059$, $0.030$]} \\
Good 16 & $0.073$ & $0.068$ & $0.024$ & $0.049$ & \mbox{[$0.018$, $0.086$]} \\
\midrule
\multicolumn{6}{@{}l}{\emph{Income}} \\
Outside good & $0.001$ & $0.000$ & $0.001$ & $0.0004$ & \mbox{[$0.0004$, $0.0005$]} \\
Good 1 & $0.009$ & $0.013$ & $0.026$ & $-0.017$ & \mbox{[$-0.032$, $0.002$]} \\
Good 2 & $0.044$ & $0.005$ & $0.005$ & $0.039$ & \mbox{[$0.005$, $0.068$]} \\
Good 3 & $0.075$ & $0.013$ & $0.013$ & $0.062$ & \mbox{[$-0.004$, $0.114$]} \\
Good 4 & $0.013$ & $0.002$ & $0.004$ & $0.009$ & \mbox{[$0.002$, $0.017$]} \\
Good 5 & $0.012$ & $0.003$ & $0.003$ & $0.008$ & \mbox{[$0.001$, $0.017$]} \\
Good 6 & $0.047$ & $0.004$ & $0.006$ & $0.041$ & \mbox{[$0.003$, $0.071$]} \\
Good 7 & $0.007$ & $0.011$ & $0.004$ & $0.002$ & \mbox{[$0.001$, $0.004$]} \\
Good 8 & $0.017$ & $0.010$ & $0.022$ & $-0.005$ & \mbox{[$-0.019$, $0.010$]} \\
Good 9 & $0.006$ & $0.131$ & $0.007$ & $0.000$ & \mbox{[$-0.002$, $0.002$]} \\
Good 10 & $0.006$ & $0.096$ & $0.004$ & $0.003$ & \mbox{[$0.001$, $0.004$]} \\
Good 11 & $0.007$ & $0.006$ & $0.007$ & $0.000$ & \mbox{[$-0.004$, $0.004$]} \\
Good 12 & $0.007$ & $0.002$ & $0.004$ & $0.003$ & \mbox{[$-0.002$, $0.008$]} \\
Good 13 & $0.188$ & $0.004$ & $0.098$ & $0.090$ & \mbox{[$-0.142$, $0.283$]} \\
Good 14 & $0.011$ & $0.098$ & $0.136$ & $-0.126$ & \mbox{[$-0.245$, $0.005$]} \\
Good 15 & $0.018$ & $0.011$ & $0.029$ & $-0.011$ & \mbox{[$-0.029$, $0.008$]} \\
Good 16 & $0.028$ & $0.031$ & $0.006$ & $0.022$ & \mbox{[$0.001$, $0.042$]} \\
\bottomrule
\end{tabularx}
\tabnotes{Weighted RMSE \eqref{eq:weighted} of the elasticity of each good against that of the truth, over the test rows, each row weighted by the truth's expected demand of the good. Lower is better; a positive difference favours the DCC-NN. $95\%$ interval: the paired bootstrap interval of the difference. A weighted RMSE can be dominated by one row of nearly no weight where a model, or the truth, predicts a demand near zero. Not interpreted here: goods 9, 10, 13 and 14 (one row each, where a model predicts a demand near zero).}
\end{table}

\begin{table}[htbp]
\centering
\caption{Recovery of the elasticities by good on test, \dsGamma}
\label{tab:appc-elasticities-s11-gammaz}
\footnotesize
\setlength{\tabcolsep}{4pt}
\begin{tabularx}{\textwidth}{@{}Lrrrrr@{}}
\toprule
Good & MDCEV & Correct & DCC-NN & MDCEV $-$ DCC-NN & $95\%$ interval \\
\midrule
\multicolumn{6}{@{}l}{\emph{Own price}} \\
Good 1 & $0.080$ & $0.014$ & $0.042$ & $0.038$ & \mbox{[$0.017$, $0.062$]} \\
Good 2 & $0.054$ & $0.012$ & $0.029$ & $0.025$ & \mbox{[$0.020$, $0.030$]} \\
Good 3 & $0.059$ & $0.010$ & $0.036$ & $0.023$ & \mbox{[$0.015$, $0.030$]} \\
Good 4 & $0.051$ & $0.007$ & $0.035$ & $0.017$ & \mbox{[$0.011$, $0.021$]} \\
\midrule
\multicolumn{6}{@{}l}{\emph{Income}} \\
Outside good & $0.011$ & $0.001$ & $0.010$ & $0.0003$ & \mbox{[$0.0002$, $0.0004$]} \\
Good 1 & $0.025$ & $0.006$ & $0.024$ & $0.0010$ & \mbox{[$0.0003$, $0.0021$]} \\
Good 2 & $0.016$ & $0.005$ & $0.015$ & $0.0013$ & \mbox{[$0.0002$, $0.0027$]} \\
Good 3 & $0.025$ & $0.005$ & $0.025$ & $0.0006$ & \mbox{[$0.0003$, $0.0008$]} \\
Good 4 & $0.023$ & $0.003$ & $0.023$ & $0.0006$ & \mbox{[$0.0003$, $0.0009$]} \\
\bottomrule
\end{tabularx}
\tabnotes{Weighted RMSE \eqref{eq:weighted} of the elasticity of each good against that of the truth, over the test rows, each row weighted by the truth's expected demand of the good. Lower is better; a positive difference favours the DCC-NN. $95\%$ interval: the paired bootstrap interval of the difference. A weighted RMSE can be dominated by one row of nearly no weight where a model, or the truth, predicts a demand near zero.}
\end{table}

\begin{table}[htbp]
\centering
\caption{Recovery of the elasticities by good on test, \dsAlpha}
\label{tab:appc-elasticities-s11-alphaz}
\footnotesize
\setlength{\tabcolsep}{4pt}
\begin{tabularx}{\textwidth}{@{}Lrrrrr@{}}
\toprule
Good & MDCEV & Correct & DCC-NN & MDCEV $-$ DCC-NN & $95\%$ interval \\
\midrule
\multicolumn{6}{@{}l}{\emph{Own price}} \\
Good 1 & $0.148$ & $0.019$ & $0.093$ & $0.055$ & \mbox{[$0.002$, $0.133$]} \\
Good 2 & $0.093$ & $0.028$ & $0.086$ & $0.008$ & \mbox{[$0.002$, $0.013$]} \\
Good 3 & $0.084$ & $0.014$ & $0.074$ & $0.011$ & \mbox{[$0.005$, $0.017$]} \\
Good 4 & $0.085$ & $0.019$ & $0.082$ & $0.003$ & \mbox{[$-0.004$, $0.011$]} \\
\midrule
\multicolumn{6}{@{}l}{\emph{Income}} \\
Outside good & $0.006$ & $0.001$ & $0.005$ & $0.001$ & \mbox{[$0.001$, $0.001$]} \\
Good 1 & $0.054$ & $0.005$ & $0.010$ & $0.0436$ & \mbox{[$-0.0002$, $0.0873$]} \\
Good 2 & $0.010$ & $0.010$ & $0.009$ & $0.0013$ & \mbox{[$0.0001$, $0.0029$]} \\
Good 3 & $0.012$ & $0.004$ & $0.011$ & $0.001$ & \mbox{[$0.001$, $0.001$]} \\
Good 4 & $0.010$ & $0.006$ & $0.008$ & $0.001$ & \mbox{[$0.001$, $0.002$]} \\
\bottomrule
\end{tabularx}
\tabnotes{Weighted RMSE \eqref{eq:weighted} of the elasticity of each good against that of the truth, over the test rows, each row weighted by the truth's expected demand of the good. Lower is better; a positive difference favours the DCC-NN. $95\%$ interval: the paired bootstrap interval of the difference. A weighted RMSE can be dominated by one row of nearly no weight where a model, or the truth, predicts a demand near zero. Not interpreted here: good 1 (one row, where the comparator predicts a demand near zero).}
\end{table}

\begin{table}[htbp]
\centering
\caption{Recovery of the elasticities by good on test, Time use, twin}
\label{tab:appc-elasticities-s11-ps-timeuse}
\footnotesize
\setlength{\tabcolsep}{4pt}
\begin{tabularx}{\textwidth}{@{}Lrrrrr@{}}
\toprule
Good & MDCEV & Correct & DCC-NN & MDCEV $-$ DCC-NN & $95\%$ interval \\
\midrule
\multicolumn{6}{@{}l}{\emph{Own price}} \\
Work & $0.081$ & $0.018$ & $0.031$ & $0.050$ & \mbox{[$0.041$, $0.063$]} \\
School & $0.026$ & $0.012$ & $0.017$ & $0.008$ & \mbox{[$0.006$, $0.010$]} \\
Shopping & $0.034$ & $0.018$ & $0.022$ & $0.012$ & \mbox{[$0.009$, $0.014$]} \\
Private business & $0.120$ & $0.017$ & $0.024$ & $0.095$ & \mbox{[$0.090$, $0.100$]} \\
Leisure & $0.037$ & $0.013$ & $0.019$ & $0.018$ & \mbox{[$0.016$, $0.021$]} \\
\midrule
\multicolumn{6}{@{}l}{\emph{Income}} \\
Outside good & $0.010$ & $0.006$ & $0.006$ & $0.004$ & \mbox{[$0.003$, $0.005$]} \\
Work & $0.024$ & $0.010$ & $0.013$ & $0.011$ & \mbox{[$0.010$, $0.014$]} \\
School & $0.016$ & $0.005$ & $0.007$ & $0.009$ & \mbox{[$0.008$, $0.010$]} \\
Shopping & $0.024$ & $0.012$ & $0.013$ & $0.011$ & \mbox{[$0.010$, $0.012$]} \\
Private business & $0.032$ & $0.005$ & $0.008$ & $0.025$ & \mbox{[$0.023$, $0.026$]} \\
Leisure & $0.022$ & $0.009$ & $0.010$ & $0.012$ & \mbox{[$0.011$, $0.013$]} \\
\bottomrule
\end{tabularx}
\tabnotes{Weighted RMSE \eqref{eq:weighted} of the elasticity of each good against that of the truth, over the test rows, each row weighted by the truth's expected demand of the good. Lower is better; a positive difference favours the DCC-NN. $95\%$ interval: the paired bootstrap interval of the difference. A weighted RMSE can be dominated by one row of nearly no weight where a model, or the truth, predicts a demand near zero.}
\end{table}

\begin{table}[htbp]
\centering
\caption{Recovery of the elasticities by good on test, CNS, twin}
\label{tab:appc-elasticities-s11-ps-cns}
\footnotesize
\setlength{\tabcolsep}{4pt}
\begin{tabularx}{\textwidth}{@{}Lrrrrr@{}}
\toprule
Good & MDCEV & Correct & DCC-NN & MDCEV $-$ DCC-NN & $95\%$ interval \\
\midrule
\multicolumn{6}{@{}l}{\emph{Own price}} \\
Beach & $0.053$ & $0.049$ & $0.081$ & $-0.028$ & \mbox{[$-0.063$, $-0.002$]} \\
Birding & $0.035$ & $0.017$ & $0.021$ & $0.014$ & \mbox{[$0.009$, $0.019$]} \\
Camping & $0.131$ & $0.096$ & $0.037$ & $0.095$ & \mbox{[$0.064$, $0.137$]} \\
Cycling & $0.046$ & $0.022$ & $0.025$ & $0.021$ & \mbox{[$0.017$, $0.025$]} \\
Fishing & $0.071$ & $0.852$ & $0.170$ & $-0.099$ & \mbox{[$-0.200$, $-0.005$]} \\
Gardening & $0.048$ & $0.048$ & $0.054$ & $-0.006$ & \mbox{[$-0.014$, $0.001$]} \\
Golf & $0.893$ & $0.031$ & $0.035$ & $0.858$ & \mbox{[$0.084$, $1.638$]} \\
Hiking & $0.219$ & $0.109$ & $0.113$ & $0.106$ & \mbox{[$0.030$, $0.199$]} \\
Hunting birds & $0.093$ & $0.044$ & $0.051$ & $0.042$ & \mbox{[$0.029$, $0.057$]} \\
Hunting large game & $0.758$ & $0.356$ & $0.267$ & $0.491$ & \mbox{[$0.028$, $0.977$]} \\
Trapping & $0.356$ & $0.044$ & $0.039$ & $0.316$ & \mbox{[$0.092$, $0.531$]} \\
Hunting waterfowl & $0.116$ & $0.100$ & $0.101$ & $0.016$ & \mbox{[$0.006$, $0.030$]} \\
Motorised, land & $0.069$ & $0.042$ & $0.048$ & $0.021$ & \mbox{[$0.014$, $0.028$]} \\
Motorised, water & $0.131$ & $0.117$ & $0.246$ & $-0.114$ & \mbox{[$-0.313$, $0.049$]} \\
Photography & $0.056$ & $0.036$ & $0.039$ & $0.017$ & \mbox{[$0.004$, $0.028$]} \\
Cross-country skiing & $0.024$ & $0.016$ & $0.019$ & $0.005$ & \mbox{[$0.003$, $0.007$]} \\
Downhill skiing & $0.264$ & $0.698$ & $0.069$ & $0.195$ & \mbox{[$0.093$, $0.294$]} \\
\midrule
\multicolumn{6}{@{}l}{\emph{Income}} \\
Outside good & $0.007$ & $0.002$ & $0.004$ & $0.003$ & \mbox{[$0.003$, $0.003$]} \\
Beach & $0.019$ & $0.017$ & $0.030$ & $-0.011$ & \mbox{[$-0.027$, $0.001$]} \\
Birding & $0.014$ & $0.007$ & $0.007$ & $0.006$ & \mbox{[$0.005$, $0.008$]} \\
Camping & $0.041$ & $0.043$ & $0.012$ & $0.030$ & \mbox{[$0.019$, $0.044$]} \\
Cycling & $0.016$ & $0.010$ & $0.016$ & $0.000$ & \mbox{[$-0.002$, $0.001$]} \\
Fishing & $0.031$ & $0.355$ & $0.081$ & $-0.049$ & \mbox{[$-0.103$, $0.004$]} \\
Gardening & $0.023$ & $0.017$ & $0.017$ & $0.005$ & \mbox{[$0.003$, $0.008$]} \\
Golf & $0.387$ & $0.021$ & $0.027$ & $0.360$ & \mbox{[$0.013$, $0.702$]} \\
Hiking & $0.088$ & $0.044$ & $0.046$ & $0.042$ & \mbox{[$0.002$, $0.087$]} \\
Hunting birds & $0.031$ & $0.019$ & $0.018$ & $0.013$ & \mbox{[$0.010$, $0.017$]} \\
Hunting large game & $0.321$ & $0.138$ & $0.114$ & $0.207$ & \mbox{[$-0.009$, $0.430$]} \\
Trapping & $0.153$ & $0.025$ & $0.020$ & $0.133$ & \mbox{[$0.025$, $0.231$]} \\
Hunting waterfowl & $0.040$ & $0.036$ & $0.039$ & $0.001$ & \mbox{[$-0.003$, $0.008$]} \\
Motorised, land & $0.024$ & $0.020$ & $0.028$ & $-0.004$ & \mbox{[$-0.007$, $-0.001$]} \\
Motorised, water & $0.042$ & $0.048$ & $0.115$ & $-0.073$ & \mbox{[$-0.168$, $0.011$]} \\
Photography & $0.022$ & $0.012$ & $0.014$ & $0.009$ & \mbox{[$0.005$, $0.012$]} \\
Cross-country skiing & $0.010$ & $0.008$ & $0.014$ & $-0.005$ & \mbox{[$-0.006$, $-0.004$]} \\
Downhill skiing & $0.099$ & $0.347$ & $0.038$ & $0.061$ & \mbox{[$0.023$, $0.096$]} \\
\bottomrule
\end{tabularx}
\tabnotes{Weighted RMSE \eqref{eq:weighted} of the elasticity of each good against that of the truth, over the test rows, each row weighted by the truth's expected demand of the good. Lower is better; a positive difference favours the DCC-NN. $95\%$ interval: the paired bootstrap interval of the difference. A weighted RMSE can be dominated by one row of nearly no weight where a model, or the truth, predicts a demand near zero.}
\end{table}

\begin{table}[htbp]
\centering
\caption{Recovery of the elasticities by good on test, EPF, twin}
\label{tab:appc-elasticities-s11-ps-epf}
\footnotesize
\setlength{\tabcolsep}{4pt}
\begin{tabularx}{\textwidth}{@{}Lrrrrr@{}}
\toprule
Good & MDCEV & Correct & DCC-NN & MDCEV $-$ DCC-NN & $95\%$ interval \\
\midrule
\multicolumn{6}{@{}l}{\emph{Own price}} \\
Bread and cereals & $0.072$ & $0.065$ & $0.308$ & $-0.236$ & \mbox{[$-0.468$, $0.060$]} \\
Meat & $0.841$ & $0.033$ & $0.040$ & $0.801$ & \mbox{[$0.079$, $1.359$]} \\
Fish and seafood & $0.198$ & $0.221$ & $0.134$ & $0.063$ & \mbox{[$0.021$, $0.110$]} \\
Milk, dairy and eggs & $0.119$ & $0.039$ & $0.105$ & $0.015$ & \mbox{[$-0.039$, $0.076$]} \\
Oils and fats & $0.039$ & $0.023$ & $0.027$ & $0.012$ & \mbox{[$0.008$, $0.016$]} \\
Fruit & $0.393$ & $0.094$ & $0.083$ & $0.310$ & \mbox{[$0.110$, $0.533$]} \\
Vegetables and pulses & $0.046$ & $0.019$ & $0.025$ & $0.021$ & \mbox{[$0.017$, $0.024$]} \\
Sugar and confectionery & $0.136$ & $0.093$ & $0.044$ & $0.091$ & \mbox{[$0.060$, $0.130$]} \\
Other food & $9.895$ & $0.090$ & $0.280$ & $9.616$ & \mbox{[$0.535$, $17.804$]} \\
Juices & $0.027$ & $0.017$ & $0.020$ & $0.008$ & \mbox{[$0.006$, $0.009$]} \\
Coffee & $2.289$ & $2.919$ & $13.748$ & $-11.460$ & \mbox{[$-22.337$, $1.935$]} \\
Tea and infusions & $0.300$ & $0.113$ & $0.124$ & $0.176$ & \mbox{[$0.071$, $0.282$]} \\
Cocoa drinks & $0.185$ & $0.111$ & $0.122$ & $0.063$ & \mbox{[$0.014$, $0.133$]} \\
Water & $0.088$ & $0.013$ & $0.025$ & $0.063$ & \mbox{[$0.048$, $0.078$]} \\
Soft drinks & $0.039$ & $0.061$ & $0.018$ & $0.021$ & \mbox{[$0.019$, $0.023$]} \\
Other beverages & $0.053$ & $0.014$ & $0.020$ & $0.033$ & \mbox{[$0.030$, $0.036$]} \\
\midrule
\multicolumn{6}{@{}l}{\emph{Income}} \\
Outside good & $0.005$ & $0.001$ & $0.002$ & $0.003$ & \mbox{[$0.002$, $0.003$]} \\
Bread and cereals & $0.030$ & $0.032$ & $0.104$ & $-0.073$ & \mbox{[$-0.153$, $0.026$]} \\
Meat & $0.384$ & $0.015$ & $0.016$ & $0.367$ & \mbox{[$0.028$, $0.621$]} \\
Fish and seafood & $0.082$ & $0.102$ & $0.057$ & $0.025$ & \mbox{[$0.007$, $0.045$]} \\
Milk, dairy and eggs & $0.049$ & $0.017$ & $0.049$ & $0.000$ & \mbox{[$-0.025$, $0.030$]} \\
Oils and fats & $0.013$ & $0.009$ & $0.010$ & $0.003$ & \mbox{[$0.003$, $0.004$]} \\
Fruit & $0.159$ & $0.043$ & $0.034$ & $0.125$ & \mbox{[$0.041$, $0.216$]} \\
Vegetables and pulses & $0.016$ & $0.007$ & $0.009$ & $0.007$ & \mbox{[$0.005$, $0.009$]} \\
Sugar and confectionery & $0.036$ & $0.044$ & $0.017$ & $0.019$ & \mbox{[$0.011$, $0.029$]} \\
Other food & $3.842$ & $0.042$ & $0.136$ & $3.706$ & \mbox{[$0.212$, $6.868$]} \\
Juices & $0.010$ & $0.006$ & $0.007$ & $0.002$ & \mbox{[$0.001$, $0.003$]} \\
Coffee & $1.025$ & $1.380$ & $5.833$ & $-4.808$ & \mbox{[$-9.408$, $0.863$]} \\
Tea and infusions & $0.128$ & $0.050$ & $0.054$ & $0.073$ & \mbox{[$0.026$, $0.123$]} \\
Cocoa drinks & $0.068$ & $0.047$ & $0.050$ & $0.018$ & \mbox{[$0.002$, $0.041$]} \\
Water & $0.010$ & $0.005$ & $0.008$ & $0.003$ & \mbox{[$-0.001$, $0.005$]} \\
Soft drinks & $0.012$ & $0.027$ & $0.007$ & $0.006$ & \mbox{[$0.005$, $0.006$]} \\
Other beverages & $0.016$ & $0.006$ & $0.008$ & $0.008$ & \mbox{[$0.007$, $0.009$]} \\
\bottomrule
\end{tabularx}
\tabnotes{Weighted RMSE \eqref{eq:weighted} of the elasticity of each good against that of the truth, over the test rows, each row weighted by the truth's expected demand of the good. Lower is better; a positive difference favours the DCC-NN. $95\%$ interval: the paired bootstrap interval of the difference. A weighted RMSE can be dominated by one row of nearly no weight where a model, or the truth, predicts a demand near zero.}
\end{table}

\section{Data-generating processes}
\label{app:dgp}
\label{app:dgp-synthetic}

This appendix reports what is needed to reproduce each generated dataset and to judge the size of its misspecification, namely the eight synthetic datasets and the three twins of Section~\ref{sec:data}, whose forms are not repeated here. Below, the seeds and the order of the draws are stated first, then the calibration and the rounding, the true parameters, the comparator, and finally the realised gaps. Every value is taken from the parameter file that accompanies each dataset, and the datasets were generated in R 4.6.1 with Apollo 0.3.9.

Every synthetic dataset is drawn under the data seed 12345, and the datasets with the same number of goods share every draw. The truth itself consumes no random numbers, so that \dsNull{}, the base case (\dsInteraction{}) and its five variants with $\Ngoods = 4$ hold the same attributes, characteristics, prices, budgets, errors and split, and differ in their choices alone. The draws are made in the following order: 1) the prices, $\Nobs\Ngoods$ draws with equal probability from $\{1, \dots, 5\}$; 2) the attributes, $3\Nobs\Ngoods$ standard normal draws, the second attribute of each good then replaced by $0.3\,X_{nj1} + \sqrt{0.91}\,X_{nj2}$; 3) the three continuous characteristics, independent standard normal draws multiplied by the Cholesky factor of the equicorrelation matrix with correlation $0.3$; 4) the binary characteristic, $z_{n4} = 1\{u_n < 0.5\}$ with $u_n$ uniform on $(0,1)$; 5) the error of the outside good, $\varepsilon_{n0} = -\log(-\log u_{n0})$ with $u_{n0}$ uniform; 6) the errors of the inside goods, drawn in the same way; 7) the budget, $\Bud_n = m\exp(1.5\,b_n)$, with $b_n$ standard normal and $m = 100$ the median budget of Section~\ref{sec:synthetic}; and 8) the split, the 8,000 training rows drawn without replacement. The standardisation constants of the attributes and of the three continuous characteristics are computed on all 10,000 rows (the standard deviation with denominator $\Nobs - 1$).

A second seed, 999, is used for the parameters that are drawn rather than set. Under this seed are drawn the coefficients of the binary characteristic in the base case (Table~\ref{tab:appd-j4}), the constants, the coefficients on the characteristics and the translation parameters of \dsSixteen{} (Table~\ref{tab:appd-j16}), and the weights of the fixed network $\hat{g}$ of \dsNetwork{}. That network has seven inputs (the three standardised attributes of good $j$ and the four characteristics, the binary one at $0/1$), one hidden layer of six hyperbolic tangent units and a linear output. Its input weights are drawn from a normal distribution with variance $1/7$, its biases and output weights from a standard normal, and each weight is rounded by the rounding rule stated below. Its output is standardised once over all rows and goods, so that $\zeta$ is the standard deviation of its term. Its 54 weights are not listed here (they follow from the seed and are recorded with the data).

On the twins, the characteristics, prices, budgets and split are those of the observed data, and only the errors and the parameters are drawn. The errors are drawn under the seed 12345, over the rows in their order in the base (the training rows, then the test rows), first $\varepsilon_{n0}$ for every row and then $\varepsilon_{nj}$ for every row and good, by the same inversion of uniform draws as on the synthetic data. The parameters are drawn under the seed 999 in the following order, each uniform and then rounded: the constants $\delta_j$ on $[0.5, 1.5]$; the coefficients $\theta_j$ on $[-0.9, 0.8]$, good by good; the base values $\omega^0_j$ of the coefficients of the added term on $[-0.7, 0.8]$; and the factors $\xi_j$ of the translation parameters on $[1, 4]$. These are the ranges that the corresponding values of the base case occupy. The continuous characteristics are standardised on all rows of the base, and the binary ones are left at $0/1$. The CNS and EPF data come with their own split (drawn under the seeds 20260812 and 20260907, respectively), and the 565 test rows of the time-use data were drawn once, by row, as 20\% of the rows under the seed 20260804 (Section~\ref{sec:pairs}).

Two quantities are calibrated on each generated dataset (on \dsNull{}, whose truth does not depart from the comparator, only the second), namely the scale of the term that departs from the comparator, set to reach the target gap, and the common shift $c$ of the inside constants, set to reach the target median outside share (Section~\ref{sec:data}). Table~\ref{tab:appd-calibration} reports the outcome on each dataset. The calibration has three parts. Firstly, the search. At each trial value of the scale, the choices are generated again under the same seed, $c$ is found so that the median of $x_0/\Bud$ lies within $10^{-5}$ of its target, the comparator is fitted on the training rows, and the gap is computed. The scale is moved by a secant search on the square root of the gap, which grows about as the square of the scale, until the gap lies within $0.001$ of its target.

Secondly, the five variants that add a kind of misspecification to the base case (Section~\ref{sec:synthetic}) are calibrated in two steps. The first step scales the added kind alone, on a truth with $\omega = 0$, to a gap of $0.05$, and the second holds the added kind at its exact scale and scales $\omega$, starting from $0.8$, until the total gap is $0.10$. What the scale of the first step multiplies depends on the variant: on \dsNonlinear{} and \dsNetwork{}, the base values $\phi = 1.2$, $\rho = 0.45$, $\kappa = 0.9$, $\nu = 1.2$ and (on \dsNetwork{}) $\zeta = 0.6$; on \dsSpecific{}, a fixed pattern $d_{kj}$ of deviations from the common $\beta_k$, so that $\beta_{kj} = \beta_k + s\,d_{kj}$ (Table~\ref{tab:appd-j4}); on \dsGamma{}, the slope $s$ itself, starting from $1$; and on \dsAlpha{}, the coefficients $(a_1, a_2) = s\,(0.6, -0.6)$, with $a_0 = 0$ fixed, so that the median of $\alpha_n$ stays at $0.50$ and only its spread moves. \dsInteraction{} and \dsSixteen{} scale $\omega$ in one step, starting from $0.8$, and each twin scales the drawn $\omega^0_j$ by one common multiplier, starting from $1$.

Thirdly, the rounding. Once the scale and $c$ are found exactly, every coefficient of the truth is rounded, to two decimals if its absolute value is below $0.5$ and to one decimal otherwise, the shift being absorbed into the constants (i.e., $\delta_j + c$ is rounded). The rounding error is hence below 10\% for every coefficient above $0.05$ in absolute value. The translation parameters of the twins are rounded to two significant figures instead, since they are in the units of the quantities of each base. The gap and the share are then computed again on the rounded truth, with one final fit of the comparator, and they are required to lie within $0.01$ of $0.10$ and within $0.02$ of $0.80$, respectively. If either falls outside its tolerance, the coefficient that carries it ($\omega$ for the gap, the constants for the share) is rounded to two decimals, and both are computed again (only $\omega$ on \dsInteraction{} required it).

\begin{table}[htbp]
\centering
\caption{Calibration of the generated datasets}
\label{tab:appd-calibration}
\footnotesize
\setlength{\tabcolsep}{4pt}
\begin{tabularx}{\textwidth}{@{}LLrrrr@{}}
\toprule
 & & \multicolumn{2}{c}{Step 1: the added kind alone} &
   \multicolumn{2}{c}{Step 2, or the one step} \\
\cmidrule(lr){3-4} \cmidrule(lr){5-6}
Dataset & Scaled & Scale & Gap alone & Scale & $c$ \\
\midrule
\dsNull{}        & none & & & & $-3.978919$ \\
\dsBase{} & $\omega$ & & & $0.761212$ & $-4.025664$ \\
\dsNonlinear{}   & $\phi, \rho, \kappa, \nu$; $\omega$ & $0.325290$ & $0.0491$ &
  $0.496099$ & $-4.020372$ \\
\dsNetwork{}   & $\phi, \rho, \kappa, \nu, \zeta$; $\omega$ & $0.300129$ & $0.0493$ &
  $0.503577$ & $-3.972599$ \\
\dsSpecific{} & $d_{kj}$; $\omega$ & $1.726911$ & $0.0502$ &
  $0.516367$ & $-4.036369$ \\
\dsSixteen{}     & $\omega$ & & & $0.487999$ & $-5.732180$ \\
\dsGamma{}  & $s$; $\omega$ & $1.024342$ & $0.0505$ &
  $0.496926$ & $-3.892055$ \\
\dsAlpha{}  & $(a_1, a_2)$; $\omega$ & $0.739178$ & $0.0496$ &
  $0.493338$ & $-4.029340$ \\
\midrule
Time use, twin & $\omega^0_j$ & & & $4.559050$ & $-3.511061$ \\
CNS, twin      & $\omega^0_j$ & & & $6.065975$ & $-5.002915$ \\
EPF, twin      & $\omega^0_j$ & & & $1.932077$ & $-9.813835$ \\
\bottomrule
\end{tabularx}
\tabnotes{Exact scales and shift found by the search, before the rounding. The scale multiplies the base values of the coefficients named in the
second column (see text), and on the twins it is the
common multiplier of $\omega^0_j$. The gap alone is per observation on the 8,000 training
rows, against a target of $0.05$. Shift $c$: the shift of the inside constants at the
exact scale, absorbed into $\delta_j$ before the rounding.}
\end{table}

Table~\ref{tab:appd-j4} reports the true parameters of the seven datasets with $\Ngoods = 4$. Their common part, which is that of the base case and the whole truth of \dsNull{} ($\omega = 0$), is the following: the constants before the shift, $(0.5, 0.8, 1.0, 1.5)$; the common attribute coefficients $\beta = (0.5, 1.0, -0.9)$; the coefficients $\theta_j$ on the three continuous characteristics; and the translation parameters $\gamma_j = (1, 2, 3, 4)$. The coefficients of the binary characteristic were drawn under the seed 999. Every truth has $\alpha = 0.50$ (except \dsAlpha{}) and $\sigma = 1$. Since the calibration sets the scale of every term that departs from the comparator, the base values of $\phi$, $\rho$, $\kappa$, $\nu$ and $\zeta$ act only through their signs and through the proportions among the terms that \dsNonlinear{} and \dsNetwork{} add. The base values are all positive and common to all goods, so that every good responds to those terms with the same sign and size. On \dsNonlinear{}, \dsNetwork{} and \dsSpecific{}, $\omega$ rounds to $0.5$ and the rounded constants coincide, so that the term of the base case is the same function on the three.

Two variants carry a satiation that varies across rows. On \dsGamma{} the rounded slope $s = 1$ gives translation parameters $\gamma_{nj}$ between $0.0198$ and $201.8$ over rows and goods. The central 95\% lies between about $0.14$ and $7.1$ times $\gamma_j$ on good 1 and between about $0.14$ and $7.3$ times on good 4, and the extremes come from the few rows with $|\tilde{z}_{n2}|$ between 3.7 and 3.9. On \dsAlpha{} the rounded coefficients $(0.44, -0.44)$ give a satiation curvature $\alpha_n$ with minimum $0.107$, 2.5th percentile $0.259$, median $0.501$, 97.5th percentile $0.734$ and maximum $0.851$.

\begin{table}[htbp]
\centering
\caption{True parameters, datasets with four inside goods}
\label{tab:appd-j4}
\footnotesize
\setlength{\tabcolsep}{4pt}
\begin{tabularx}{\textwidth}{@{}lrrrrrL@{}}
\toprule
 & Good 1 & Good 2 & Good 3 & Good 4 & $\omega$ & Added kind \\
\midrule
\multicolumn{7}{l}{\emph{Common to the seven datasets}} \\
$\gamma_j$ & $1.0$ & $2.0$ & $3.0$ & $4.0$ & & \\
$\theta_j$, $\tilde{z}_1$ & $0.5$ & $0.8$ & $-0.8$ & $-0.5$ & & \\
$\theta_j$, $\tilde{z}_2$ & $-0.5$ & $0.8$ & $-0.5$ & $0.7$ & & \\
$\theta_j$, $\tilde{z}_3$ & $-0.9$ & $0.5$ & $0.5$ & $-0.9$ & & \\
$\theta_j$, $z_4$ (binary) & $-0.20$ & $0.10$ & $-0.7$ & $0.5$ & & \\
\addlinespace
\multicolumn{7}{l}{\emph{Constants $\delta_j$ (shift absorbed), $\omega$ and the added kind}} \\
\dsNull{}        & $-3.5$ & $-3.2$ & $-3.0$ & $-2.5$ & $0$ &
  none \\
\dsBase{} & $-3.5$ & $-3.2$ & $-3.0$ & $-2.5$ & $0.76$ &
  none \\
\dsNonlinear{}   & $-3.5$ & $-3.2$ & $-3.0$ & $-2.5$ & $0.5$ &
  $\phi = 0.39$, $\rho = 0.15$, $\kappa = 0.29$, $\nu = 0.39$ \\
\dsNetwork{}   & $-3.5$ & $-3.2$ & $-3.0$ & $-2.5$ & $0.5$ &
  $\phi = 0.36$, $\rho = 0.14$, $\kappa = 0.27$, $\nu = 0.36$, $\zeta = 0.18$ \\
\dsSpecific{} & $-3.5$ & $-3.2$ & $-3.0$ & $-2.5$ & $0.5$ &
  $\beta_{kj}$ below \\
\dsGamma{}  & $-3.4$ & $-3.1$ & $-2.9$ & $-2.4$ & $0.5$ &
  $s = 1.0$, $h_j = (1, -1, 1, -1)$ \\
\dsAlpha{}  & $-3.5$ & $-3.2$ & $-3.0$ & $-2.5$ & $0.49$ &
  $a_0 = 0$, $(a_1, a_2) = (0.44, -0.44)$ \\
\addlinespace
\multicolumn{7}{l}{\emph{Attribute coefficients $\beta_{kj}$ of \dsSpecific{}}} \\
$k = 1$ & $0.46$ & $0.8$ & $0.11$ & $0.6$ & & \\
$k = 2$ & $1.0$ & $0.7$ & $1.4$ & $0.9$ & & \\
$k = 3$ & $-1.0$ & $-0.7$ & $-1.4$ & $-0.5$ & & \\
\bottomrule
\end{tabularx}
\tabnotes{Every dataset but \dsSpecific{} has the common attribute
coefficients $\beta = (0.5, 1.0, -0.9)$; every dataset but \dsAlpha{}
has $\alpha = 0.50$; all have $\sigma = 1$. On \dsSpecific{},
$\beta_{kj} = \beta_k + s\,d_{kj}$ with $s = 1.726911$ and the fixed pattern
$d_{1j} = (-0.025, 0.175, -0.225, 0.075)$, $d_{2j} = -d_{1j}$ and
$d_{3j} = (-0.075, 0.125, -0.275, 0.225)$, each $\beta_{kj}$ then rounded. Values
are shown at the precision of the rounding rule (two decimals below $0.5$ in
absolute value, one decimal otherwise).}
\end{table}

\dsSixteen{} draws its constants, its coefficients on the characteristics and its translation parameters under the seed 999, uniform on the ranges that the values of the base case occupy (i.e., $[0.5, 1.5]$, $[-0.9, 0.8]$ and $[1, 4]$), and rounds them before the calibration (Table~\ref{tab:appd-j16}). The common $\beta$, $\alpha = 0.50$ and $\sigma = 1$ are those of the base case, and the calibrated $\omega$ rounds to $0.49$. The median budget is scaled with the sum of the translation parameters, $100 \sum_j \gamma_j / 10$, where $10$ is that sum on the base case. Since the 16 drawn $\gamma_j$ sum to $36.0$, the median budget is 360.

\begin{table}[htbp]
\centering
\caption{True parameters by good, \dsSixteen{}}
\label{tab:appd-j16}
\footnotesize
\setlength{\tabcolsep}{4pt}
\begin{tabularx}{\textwidth}{@{}lCCCCCC@{}}
\toprule
Good & $\delta_j$ & $\gamma_j$ & $\theta_j$, $\tilde{z}_1$ & $\theta_j$, $\tilde{z}_2$ &
  $\theta_j$, $\tilde{z}_3$ & $\theta_j$, $z_4$ \\
\midrule
1 & $-4.8$ & $1.9$ & $-0.6$ & $0.5$ & $-0.7$ & $-0.8$ \\
2 & $-4.6$ & $2.9$ & $0.6$ & $0.18$ & $0.04$ & $-0.32$ \\
3 & $-5.1$ & $2.5$ & $0.5$ & $0.49$ & $0.07$ & $0.15$ \\
4 & $-4.3$ & $2.3$ & $0.5$ & $-0.12$ & $-0.8$ & $-0.5$ \\
5 & $-4.4$ & $1.3$ & $0$ & $0.09$ & $0.02$ & $0.6$ \\
6 & $-5.1$ & $1.7$ & $0.49$ & $0.42$ & $-0.9$ & $-0.16$ \\
7 & $-4.6$ & $1.4$ & $-0.7$ & $0.47$ & $0.36$ & $-0.10$ \\
8 & $-5.1$ & $3.9$ & $-0.29$ & $-0.41$ & $0.15$ & $-0.48$ \\
9 & $-4.8$ & $2.9$ & $-0.7$ & $-0.8$ & $0.36$ & $0.21$ \\
10 & $-4.6$ & $2.5$ & $-0.7$ & $0.6$ & $-0.6$ & $0.11$ \\
11 & $-4.9$ & $2.8$ & $-0.8$ & $0.39$ & $-0.14$ & $0.5$ \\
12 & $-4.6$ & $1.7$ & $0.8$ & $0.42$ & $0.33$ & $0.7$ \\
13 & $-5.2$ & $1.1$ & $0.07$ & $-0.06$ & $0.6$ & $0.6$ \\
14 & $-4.2$ & $3.1$ & $-0.22$ & $-0.34$ & $-0.9$ & $-0.36$ \\
15 & $-5.1$ & $2.5$ & $-0.30$ & $-0.13$ & $0.29$ & $-0.6$ \\
16 & $-4.4$ & $1.5$ & $0.29$ & $-0.09$ & $-0.8$ & $-0.48$ \\
\bottomrule
\end{tabularx}
\tabnotes{Values as rounded, the constants $\delta_j$ including the shift $c$. Common to all goods:
$\beta = (0.5, 1.0, -0.9)$, $\omega = 0.49$, $\alpha = 0.50$, $\sigma = 1$.
A coefficient shown as $0$ was drawn and rounded to zero.}
\end{table}

The truth of each twin carries a constant, a coefficient on every characteristic and a translation parameter per good, a common $\alpha = 0.50$, $\sigma = 1$, and the term $\omega_j \tanh(2\tilde{z}_{n,\text{age}})\,\tilde{z}_{nb}$ of Section~\ref{sec:pairs} (Tables~\ref{tab:appd-timeuse} to~\ref{tab:appd-epf}). The translation parameters are the drawn factors $\xi_j$ rescaled to the units of each base, namely $\gamma_j = \xi_j \cdot \operatorname{median}_n(\Bud_n/p_{nj}) / 38.9477$, rounded to two significant figures, where the median runs over all rows of the base and $38.9477$ is the median of $\Bud_n/p_{nj}$ over all rows and goods of the synthetic design with $\Ngoods = 4$. Hence $\gamma_j$ stands to the ratio of budget to price on each base as it does on the synthetic data. On the time-use base the budget is 24 hours and every price is one, so that the rescaling factor is $24/38.9477$ for every good.

The added term is large on the time-use and CNS twins. Its common multiplier is $4.56$ on the time-use twin and $6.07$ on the CNS twin (against $1.93$ on the EPF twin), since $z_b$ is binary there (female and university, respectively), so that the term acts on one group only. Its standard deviation over all rows and goods ($0.956$ and $0.984$) then exceeds that of the linear part in the characteristics ($0.842$ and $0.741$), whereas on the EPF twin ($z_b$ the size of the household) it is half of it ($0.656$ against $1.303$).

\begin{table}[htbp]
\centering
\caption{True parameters, time-use twin}
\label{tab:appd-timeuse}
\footnotesize
\setlength{\tabcolsep}{4pt}
\begin{tabularx}{\textwidth}{@{}Lrrrrrrrr@{}}
\toprule
Good & $\delta_j$ & $\gamma_j$ & $\xi_j$ & $\omega_j$ & $\theta_j$, female &
  $\theta_j$, age & $\theta_j$, full time & $\theta_j$, weekend \\
\midrule
Work & $-2.6$ & $0.8$ & $1.3$ & $2.3$ & $-0.7$ & $0.13$ & $-0.8$ & $-0.24$ \\
School & $-2.4$ & $1.0$ & $1.7$ & $0.7$ & $0.15$ & $-0.41$ & $0.04$ & $-0.8$ \\
Shopping & $-2.9$ & $1.6$ & $2.6$ & $1.0$ & $0.8$ & $-0.7$ & $0.44$ & $-0.6$ \\
Private business & $-2.1$ & $1.7$ & $2.8$ & $2.3$ & $0.5$ & $-0.7$ & $-0.8$ & $0.6$ \\
Leisure & $-2.2$ & $1.6$ & $2.6$ & $-0.05$ & $0.18$ & $0.04$ & $-0.32$ & $0.5$ \\
\bottomrule
\end{tabularx}
\tabnotes{Values as rounded, the constants $\delta_j$ including the shift $c$; $\gamma_j$ in hours. The added term
is $\omega_j\tanh(2\tilde{z}_{n,\text{age}})\,z_{n,\text{female}}$. Age is
standardised on all rows; the three binary characteristics are left at $0/1$.
Common to all goods: $\alpha = 0.50$, $\sigma = 1$.}
\end{table}

\begin{table}[htbp]
\centering
\caption{True parameters, CNS twin}
\label{tab:appd-cns}
\footnotesize
\setlength{\tabcolsep}{4pt}
\begin{tabularx}{\textwidth}{@{}Lrrrrrrr@{}}
\toprule
Good & $\delta_j$ & $\gamma_j$ & $\xi_j$ & $\omega_j$ & $\theta_j$, urban &
  $\theta_j$, age index & $\theta_j$, university \\
\midrule
Beach & $-4.1$ & $54$ & $1.7$ & $-0.6$ & $0.5$ & $-0.7$ & $-0.8$ \\
Birding & $-3.9$ & $59$ & $1.4$ & $-1.2$ & $0.6$ & $0.18$ & $0.04$ \\
Camping & $-4.4$ & $120$ & $3.9$ & $-4.2$ & $-0.32$ & $0.5$ & $0.49$ \\
Cycling & $-3.6$ & $100$ & $2.9$ & $-1.4$ & $0.07$ & $0.15$ & $0.5$ \\
Fishing & $-3.7$ & $55$ & $2.5$ & $-1.0$ & $-0.12$ & $-0.8$ & $-0.5$ \\
Gardening & $-4.4$ & $130$ & $2.8$ & $-0.12$ & $0$ & $0.09$ & $0.02$ \\
Golf & $-3.9$ & $20$ & $1.7$ & $2.1$ & $0.6$ & $0.49$ & $0.42$ \\
Hiking & $-4.4$ & $64$ & $1.1$ & $-2.5$ & $-0.9$ & $-0.16$ & $-0.7$ \\
Hunting birds & $-4.1$ & $53$ & $3.1$ & $2.1$ & $0.47$ & $0.36$ & $-0.10$ \\
Hunting large game & $-3.9$ & $29$ & $2.5$ & $0.06$ & $-0.29$ & $-0.41$ & $0.15$ \\
Trapping & $-4.2$ & $34$ & $1.5$ & $-3.6$ & $-0.48$ & $-0.7$ & $-0.8$ \\
Hunting waterfowl & $-3.9$ & $37$ & $3.2$ & $-2.0$ & $0.36$ & $0.21$ & $-0.7$ \\
Motorised, land & $-4.5$ & $36$ & $2.5$ & $-1.4$ & $0.6$ & $-0.6$ & $0.11$ \\
Motorised, water & $-3.5$ & $30$ & $2.5$ & $1.4$ & $-0.8$ & $0.39$ & $-0.14$ \\
Photography & $-4.4$ & $100$ & $3.7$ & $0.36$ & $0.5$ & $0.8$ & $0.42$ \\
Cross-country skiing & $-3.7$ & $130$ & $2.4$ & $-0.30$ & $0.33$ & $0.7$ & $0.07$ \\
Downhill skiing & $-4.3$ & $41$ & $3.9$ & $-3.6$ & $-0.06$ & $0.6$ & $0.6$ \\
\bottomrule
\end{tabularx}
\tabnotes{Values as rounded, the constants $\delta_j$ including the shift $c$; $\gamma_j$ in days. The added term
is $\omega_j\tanh(2\tilde{z}_{n,\text{age}})\,z_{n,\text{university}}$. The age
index is standardised on all rows; the two binary characteristics are left at
$0/1$. Common to all goods: $\alpha = 0.50$, $\sigma = 1$. A coefficient shown as $0$ was drawn and
rounded to zero.}
\end{table}

\begin{table}[htbp]
\centering
\caption{True parameters, EPF twin}
\label{tab:appd-epf}
\scriptsize
\setlength{\tabcolsep}{2pt}
\begin{tabularx}{\textwidth}{@{}Lrrrrrrrrrrrrrrr@{}}
\toprule
 & & & & & \multicolumn{11}{c}{$\theta_j$ on characteristic} \\
\cmidrule(lr){6-16}
Good & $\delta_j$ & $\gamma_j$ & $\xi_j$ & $\omega_j$ & 1 & 2 & 3 & 4 & 5 & 6 & 7 & 8 &
  9 & 10 & 11 \\
\midrule
Bread and cereals & $-8.9$ & $44{,}000$ & $3.8$ & $-0.5$ & $-0.6$ & $0.5$ & $-0.7$ & $-0.8$ & $0.6$ & $0.18$ & $0.04$ & $-0.32$ & $0.5$ & $0.49$ & $0.07$ \\
Meat & $-8.7$ & $15{,}000$ & $3.4$ & $-1.0$ & $0.15$ & $0.5$ & $-0.12$ & $-0.8$ & $-0.5$ & $0$ & $0.09$ & $0.02$ & $0.6$ & $0.49$ & $0.42$ \\
Fish and seafood & $-9.2$ & $3{,}900$ & $1.0$ & $-0.23$ & $-0.9$ & $-0.16$ & $-0.7$ & $0.47$ & $0.36$ & $-0.10$ & $-0.29$ & $-0.41$ & $0.15$ & $-0.48$ & $-0.7$ \\
Milk, dairy and eggs & $-8.4$ & $29{,}000$ & $3.4$ & $-0.7$ & $-0.8$ & $0.36$ & $0.21$ & $-0.7$ & $0.6$ & $-0.6$ & $0.11$ & $-0.8$ & $0.39$ & $-0.14$ & $0.5$ \\
Oils and fats & $-8.5$ & $21{,}000$ & $2.8$ & $-0.17$ & $0.8$ & $0.42$ & $0.33$ & $0.7$ & $0.07$ & $-0.06$ & $0.6$ & $0.6$ & $-0.22$ & $-0.34$ & $-0.9$ \\
Fruit & $-9.2$ & $25{,}000$ & $1.7$ & $1.2$ & $-0.36$ & $-0.30$ & $-0.13$ & $0.29$ & $-0.6$ & $0.29$ & $-0.09$ & $-0.8$ & $-0.48$ & $-0.37$ & $0.15$ \\
Vegetables and pulses & $-8.7$ & $69{,}000$ & $3.8$ & $0.35$ & $-0.04$ & $-0.16$ & $-0.7$ & $-0.5$ & $-0.7$ & $0.7$ & $0.15$ & $-0.06$ & $0.14$ & $-0.5$ & $-0.9$ \\
Sugar and confectionery & $-9.2$ & $18{,}000$ & $2.5$ & $-1.4$ & $0.28$ & $-0.04$ & $-0.6$ & $0.32$ & $-0.05$ & $-0.07$ & $0.6$ & $-0.13$ & $0.7$ & $-0.46$ & $0.7$ \\
Other food & $-8.9$ & $5{,}600$ & $1.2$ & $-1.2$ & $0.7$ & $-0.09$ & $0.19$ & $-0.7$ & $-0.10$ & $0.07$ & $0.14$ & $-0.5$ & $0.32$ & $-0.42$ & $-0.7$ \\
Juices & $-8.7$ & $32{,}000$ & $1.8$ & $-0.23$ & $0.49$ & $0.24$ & $-0.9$ & $-0.41$ & $0.7$ & $-0.6$ & $0.5$ & $0.6$ & $-0.8$ & $0.5$ & $0.7$ \\
Coffee & $-9.0$ & $1{,}800$ & $1.7$ & $0.6$ & $0.6$ & $0.46$ & $-0.06$ & $-0.12$ & $-0.7$ & $-0.7$ & $-0.8$ & $-0.18$ & $-0.24$ & $-0.35$ & $-0.33$ \\
Tea and infusions & $-8.7$ & $3{,}700$ & $1.7$ & $0.7$ & $-0.8$ & $0.5$ & $-0.39$ & $-0.12$ & $-0.13$ & $-0.10$ & $0.8$ & $0.5$ & $0.26$ & $-0.32$ & $-0.5$ \\
Cocoa drinks & $-9.3$ & $7{,}500$ & $2.1$ & $-0.7$ & $0.5$ & $-0.7$ & $-0.01$ & $0.38$ & $0.30$ & $0.6$ & $-0.9$ & $0.5$ & $0.24$ & $-0.39$ & $-0.16$ \\
Water & $-8.3$ & $37{,}000$ & $1.0$ & $0.9$ & $0.49$ & $-0.46$ & $-0.6$ & $0.5$ & $-0.21$ & $-0.7$ & $-0.16$ & $0.01$ & $0.03$ & $-0.7$ & $-0.5$ \\
Soft drinks & $-9.2$ & $34{,}000$ & $1.2$ & $-0.6$ & $-0.30$ & $-0.5$ & $0.7$ & $-0.06$ & $-0.22$ & $-0.8$ & $0.5$ & $0.45$ & $0.24$ & $-0.8$ & $0.7$ \\
Other beverages & $-8.5$ & $60{,}000$ & $3.5$ & $-1.0$ & $-0.44$ & $-0.03$ & $0.45$ & $-0.6$ & $-0.8$ & $0.6$ & $-0.13$ & $-0.7$ & $0.03$ & $0.5$ & $0.5$ \\
\bottomrule
\end{tabularx}
\tabnotes{Values as rounded, the constants $\delta_j$ including the shift $c$; $\gamma_j$ in the units of the
monthly quantities of each good. The characteristics are 1) household size, 2)
education of the head, 3) number of children, 4) share of women in the household,
5) age of the head, 6) a female head, 7) and 8) the middle and high socioeconomic
groups of the neighbourhood, and 9) to 11) the indicators of the macrozones of
Greater Santiago, the Centre and the South, the North being the reference; 1) to 5) are standardised on all rows, and 6) to 11) are binary and
left at $0/1$. The added term is
$\omega_j\tanh(2\tilde{z}_{n5})\,\tilde{z}_{n1}$. Common to all goods: $\alpha = 0.50$, $\sigma = 1$.
A coefficient shown as $0$ was drawn and rounded to zero.}
\end{table}

The comparator of every generated dataset is \eqref{eq:mdcev} with the parameterisation \eqref{eq:satiation} and $\sigma = 1$, fitted by maximum likelihood on the training rows, on the same covariates as the truth, standardised in the same way. Since $\delta_j$ and $\theta_j$ are alternative-specific and $\beta$ is common on attributes standardised pooled across goods, the fit is equivalent to one on the raw covariates. It has 28 free parameters on the datasets with $\Ngoods = 4$, 100 on \dsSixteen{}, and 31, 86 and 209 on the time-use, CNS and EPF twins, which carry no attributes. The log-likelihood of the truth is computed with the same likelihood function, evaluated at the true $V_{nj}$, $\alpha_n$ and $\gamma_{nj}$, so that both terms of the gap are computed in the same way.

Each comparator is fitted from two starting points, and the fit with the higher log-likelihood is kept. Table~\ref{tab:appd-comparator} lists the estimates of the comparator on the seven synthetic datasets with $\Ngoods = 4$, beside the part of the truth that the comparator can represent. Those of \dsSixteen{} (100 parameters) and of the twins (31 to 209) are not listed, and their recovery of the baseline utility is reported in Section~\ref{sec:results} (Tables~\ref{tab:res-recovery-v} and~\ref{tab:res-twins-recovery}).

\begin{table}[htbp]
\centering
\caption{Estimates of the comparator, synthetic datasets with $\Ngoods = 4$}
\label{tab:appd-comparator}
\scriptsize
\setlength{\tabcolsep}{1.5pt}
\begin{tabularx}{\textwidth}{@{}Lllllllll@{}}
\toprule
 & Truth & \dsNull & \shortstack[l]{\dsInteraction\\(base)} & \dsNonlinear & \shortstack[l]{\textit{Nonlinear}\\\textit{+\,network}} & \dsSpecific & \dsGamma & \dsAlpha \\
\midrule
$\delta_{1}$ & $-3.50$ & $-3.550$ ($0.061$) & $-3.332$ ($0.059$) & $-3.296$ ($0.059$) & $-3.310$ ($0.059$) & $-3.322$ ($0.059$) & $-3.261$ ($0.058$) & $-3.392$ ($0.060$) \\
$\delta_{2}$ & $-3.20$ & $-3.245$ ($0.057$) & $-3.050$ ($0.056$) & $-3.051$ ($0.056$) & $-3.050$ ($0.056$) & $-3.134$ ($0.057$) & $-2.944$ ($0.054$) & $-3.088$ ($0.057$) \\
$\delta_{3}$ & $-3.00$ & $-2.964$ ($0.054$) & $-2.718$ ($0.052$) & $-2.739$ ($0.052$) & $-2.755$ ($0.052$) & $-2.484$ ($0.049$) & $-2.639$ ($0.051$) & $-2.783$ ($0.052$) \\
$\delta_{4}$ & $-2.50$ & $-2.564$ ($0.049$) & $-2.348$ ($0.048$) & $-2.378$ ($0.048$) & $-2.392$ ($0.048$) & $-2.476$ ($0.049$) & $-2.239$ ($0.047$) & $-2.356$ ($0.048$) \\
$\beta_{1}$ & $0.50$ & $0.488$ ($0.016$) & $0.434$ ($0.016$) & $0.533$ ($0.016$) & $0.436$ ($0.016$) & $0.455$ ($0.016$) & $0.459$ ($0.016$) & $0.420$ ($0.016$) \\
$\beta_{2}$ & $1.00$ & $1.009$ ($0.017$) & $0.942$ ($0.017$) & $0.867$ ($0.017$) & $0.888$ ($0.017$) & $0.930$ ($0.017$) & $0.967$ ($0.016$) & $0.955$ ($0.017$) \\
$\beta_{3}$ & $-0.90$ & $-0.892$ ($0.016$) & $-0.842$ ($0.016$) & $-0.854$ ($0.016$) & $-0.813$ ($0.016$) & $-0.784$ ($0.016$) & $-0.854$ ($0.016$) & $-0.850$ ($0.016$) \\
$\theta_{11}$ & $0.50$ & $0.535$ ($0.038$) & $0.653$ ($0.038$) & $0.614$ ($0.038$) & $0.647$ ($0.038$) & $0.594$ ($0.038$) & $0.612$ ($0.037$) & $0.386$ ($0.039$) \\
$\theta_{21}$ & $0.80$ & $0.882$ ($0.034$) & $0.963$ ($0.035$) & $0.909$ ($0.034$) & $0.954$ ($0.034$) & $0.949$ ($0.035$) & $0.934$ ($0.034$) & $0.710$ ($0.035$) \\
$\theta_{31}$ & $-0.80$ & $-0.801$ ($0.036$) & $-0.602$ ($0.036$) & $-0.635$ ($0.036$) & $-0.596$ ($0.036$) & $-0.600$ ($0.034$) & $-0.660$ ($0.035$) & $-0.918$ ($0.037$) \\
$\theta_{41}$ & $-0.50$ & $-0.523$ ($0.029$) & $-0.379$ ($0.028$) & $-0.413$ ($0.029$) & $-0.376$ ($0.029$) & $-0.424$ ($0.029$) & $-0.415$ ($0.028$) & $-0.632$ ($0.029$) \\
$\theta_{12}$ & $-0.50$ & $-0.499$ ($0.039$) & $-0.486$ ($0.039$) & $-0.449$ ($0.039$) & $-0.492$ ($0.039$) & $-0.472$ ($0.038$) & $-0.370$ ($0.037$) & $-0.218$ ($0.039$) \\
$\theta_{22}$ & $0.80$ & $0.819$ ($0.035$) & $0.748$ ($0.035$) & $0.768$ ($0.035$) & $0.735$ ($0.035$) & $0.778$ ($0.035$) & $0.604$ ($0.033$) & $0.987$ ($0.036$) \\
$\theta_{32}$ & $-0.50$ & $-0.489$ ($0.036$) & $-0.471$ ($0.035$) & $-0.479$ ($0.035$) & $-0.530$ ($0.036$) & $-0.410$ ($0.033$) & $-0.339$ ($0.034$) & $-0.192$ ($0.035$) \\
$\theta_{42}$ & $0.70$ & $0.708$ ($0.029$) & $0.686$ ($0.029$) & $0.677$ ($0.029$) & $0.629$ ($0.029$) & $0.716$ ($0.030$) & $0.509$ ($0.028$) & $0.869$ ($0.030$) \\
$\theta_{13}$ & $-0.90$ & $-0.885$ ($0.039$) & $-0.788$ ($0.039$) & $-0.801$ ($0.039$) & $-0.742$ ($0.039$) & $-0.799$ ($0.039$) & $-0.833$ ($0.038$) & $-0.833$ ($0.040$) \\
$\theta_{23}$ & $0.50$ & $0.489$ ($0.034$) & $0.441$ ($0.034$) & $0.470$ ($0.034$) & $0.525$ ($0.034$) & $0.475$ ($0.034$) & $0.457$ ($0.033$) & $0.462$ ($0.034$) \\
$\theta_{33}$ & $0.50$ & $0.505$ ($0.036$) & $0.511$ ($0.035$) & $0.517$ ($0.036$) & $0.566$ ($0.035$) & $0.440$ ($0.033$) & $0.500$ ($0.035$) & $0.494$ ($0.035$) \\
$\theta_{43}$ & $-0.90$ & $-0.906$ ($0.030$) & $-0.866$ ($0.029$) & $-0.856$ ($0.030$) & $-0.804$ ($0.029$) & $-0.909$ ($0.030$) & $-0.887$ ($0.029$) & $-0.853$ ($0.029$) \\
$\theta_{14}$ & $-0.20$ & $-0.061$ ($0.069$) & $-0.049$ ($0.069$) & $-0.091$ ($0.069$) & $-0.050$ ($0.069$) & $-0.042$ ($0.068$) & $-0.063$ ($0.068$) & $-0.013$ ($0.070$) \\
$\theta_{24}$ & $0.10$ & $0.070$ ($0.061$) & $0.066$ ($0.061$) & $0.090$ ($0.061$) & $0.107$ ($0.061$) & $0.076$ ($0.062$) & $0.084$ ($0.060$) & $0.067$ ($0.061$) \\
$\theta_{34}$ & $-0.70$ & $-0.631$ ($0.065$) & $-0.652$ ($0.064$) & $-0.664$ ($0.064$) & $-0.632$ ($0.064$) & $-0.612$ ($0.060$) & $-0.651$ ($0.063$) & $-0.666$ ($0.064$) \\
$\theta_{44}$ & $0.50$ & $0.538$ ($0.053$) & $0.528$ ($0.052$) & $0.524$ ($0.053$) & $0.541$ ($0.053$) & $0.538$ ($0.054$) & $0.523$ ($0.051$) & $0.493$ ($0.052$) \\
$\gamma_{1}$ & $1.00$ & $0.990$ ($0.078$) & $1.076$ ($0.086$) & $1.077$ ($0.085$) & $1.019$ ($0.081$) & $1.089$ ($0.087$) & $0.668$ ($0.054$) & $1.162$ ($0.094$) \\
$\gamma_{2}$ & $2.00$ & $2.221$ ($0.167$) & $2.467$ ($0.192$) & $2.297$ ($0.177$) & $2.125$ ($0.163$) & $2.139$ ($0.163$) & $1.322$ ($0.099$) & $2.325$ ($0.183$) \\
$\gamma_{3}$ & $3.00$ & $2.759$ ($0.213$) & $2.758$ ($0.213$) & $2.899$ ($0.226$) & $2.698$ ($0.212$) & $3.995$ ($0.304$) & $1.974$ ($0.150$) & $2.736$ ($0.208$) \\
$\gamma_{4}$ & $4.00$ & $4.455$ ($0.310$) & $4.120$ ($0.287$) & $4.354$ ($0.306$) & $4.182$ ($0.295$) & $4.035$ ($0.280$) & $2.935$ ($0.203$) & $3.371$ ($0.232$) \\
$\alpha$ & $0.50$ & $0.498$ ($0.006$) & $0.525$ ($0.005$) & $0.527$ ($0.005$) & $0.528$ ($0.005$) & $0.521$ ($0.005$) & $0.528$ ($0.005$) & $0.521$ ($0.006$) \\
\bottomrule
\end{tabularx}
\tabnotes{The comparator \eqref{eq:mdcev} as reported in Section~\ref{sec:results}, fitted by Apollo on the training rows with $\sigma = 1$: estimate (classical standard error). $\theta_{jl}$: the coefficient of characteristic $l$ for good $j$. $\gamma_j$ and $\alpha$ on their natural scale, from the estimates of $c_j$ and $a$ of \eqref{eq:satiation}, with standard errors by the delta method. Truth: the common part of the truths (Table~\ref{tab:appd-j4}), which is the truth of every dataset on the parameters of the comparator, except the constants of \dsGamma{} (each larger by $0.1$), the attribute coefficients of \dsSpecific{} (per good, Table~\ref{tab:appd-j4}), $\gamma$ on \dsGamma{} and $\alpha$ on \dsAlpha{} (both varying by row, Appendix~\ref{app:dgp-synthetic}). The term of the base case \eqref{eq:truth-base}, absent from the comparator, is in every truth but that of \dsNull{}.}
\end{table}

Every rounded truth lies within its tolerances (Table~\ref{tab:appd-gaps}). Except on \dsNull{}, the gap on the training rows lies between $0.0975$ (\dsGamma{}) and $0.1034$ (the EPF twin) per observation, within $0.01$ of the target of $0.10$, and the median outside share between $0.782$ and $0.812$, within $0.02$ of $0.80$. On the test rows the gap is measured and not targeted. It lies between $0.0731$ and $0.1034$ on the other synthetic datasets, below the training gap on five of the seven and above it on \dsSixteen{} and \dsAlpha{}, and between $0.1162$ and $0.1614$ on the twins, above the training gap on all three. On \dsNull{} the gap is near zero, namely $-0.0017$ on the training rows, where the estimates of the comparator fit better than the true parameters, and $0.0024$ on the test rows. Summed over the test rows, these gaps are the differences between the truth and the MDCEV of Tables~\ref{tab:res-synthetic} and~\ref{tab:res-twins}, to the precision shown here. Since the log-likelihood per observation grows in magnitude with the number of goods, the same gap is relatively smaller on a dataset with more goods.

On the five variants calibrated in two steps, Table~\ref{tab:appd-gaps} splits the gap into the part of the added kind alone (from the first step) and the part of the term of the base case alone, at its final $\omega$. The second part is measured on the rounded truth with the added kind removed and the constants left unchanged (i.e., without a new shift $c$), so that the two parts need not add to the total, and the three variants on which $\omega$ and the constants coincide give the same figure ($0.0480$). On \dsSpecific{} the added kind carries about half of the gap, and it lies in the linear part of the baseline utility, which the affine model represents (Section~\ref{sec:synthetic}). On \dsGamma{} and \dsAlpha{} it lies in satiation, outside the baseline utility altogether.

The last two columns state the scale of the baseline utility against which each gap is set. The standard deviation of $V_{nj}$ lies between $2.026$ and $2.115$ on the datasets with $\Ngoods = 4$, so that the variants of that group share the scale of the systematic utility against $\sigma = 1$. It is lower on \dsSixteen{} ($1.845$) and on the twins ($1.146$ to $1.515$). The gaps describe one draw of each dataset, and their variability across draws is not measured. On the test rows, every difference between models is interpreted with the paired interval of Section~\ref{sec:inference} instead.

\begin{table}[htbp]
\centering
\caption{Realised gaps of the generated datasets}
\label{tab:appd-gaps}
\scriptsize
\setlength{\tabcolsep}{2pt}
\begin{tabularx}{\textwidth}{@{}Lrrrrrrcrr@{}}
\toprule
 & \multicolumn{3}{c}{Training rows} & \multicolumn{3}{c}{Test rows} &
   & & \\
\cmidrule(lr){2-4} \cmidrule(lr){5-7}
Dataset & $\Nobs$ & Gap & Sum & $\Nobs$ & Gap & Sum & Split &
  Median $x_0/\Bud$ & s.d.\ of $V$; of the term \\
\midrule
\dsNull{}        & 8,000 & $-0.0017$ & $-13.8$ & 2,000 & $0.0024$ & $4.8$ &
  & $0.809$ & $2.026$; none \\
\dsBase{} & 8,000 & $0.1009$ & $806.9$ & 2,000 & $0.0875$ & $175.0$ &
  & $0.789$ & $2.115$; $0.609$ \\
\dsNonlinear{}   & 8,000 & $0.1011$ & $808.4$ & 2,000 & $0.0761$ & $152.3$ &
  $0.0491$ / $0.0480$ & $0.788$ & $2.104$; $0.569$ \\
\dsNetwork{}   & 8,000 & $0.0989$ & $791.4$ & 2,000 & $0.0731$ & $146.3$ &
  $0.0493$ / $0.0480$ & $0.812$ & $2.027$; $0.582$ \\
\dsSpecific{} & 8,000 & $0.0993$ & $794.1$ & 2,000 & $0.0965$ & $193.0$ &
  $0.0502$ / $0.0480$ & $0.782$ & $2.108$; $0.401$ \\
\dsSixteen{}     & 8,000 & $0.1016$ & $812.5$ & 2,000 & $0.1034$ & $206.7$ &
  & $0.788$ & $1.845$; $0.391$ \\
\dsGamma{}  & 8,000 & $0.0975$ & $780.0$ & 2,000 & $0.0836$ & $167.2$ &
  $0.0505$ / $0.0493$ & $0.802$ & $2.065$; $0.401$ \\
\dsAlpha{}  & 8,000 & $0.0995$ & $795.7$ & 2,000 & $0.0997$ & $199.4$ &
  $0.0496$ / $0.0458$ & $0.789$ & $2.064$; $0.393$ \\
\midrule
Time use, twin & 2,261 & $0.1018$ & $230.2$ & 565 & $0.1355$ & $76.6$ &
  & $0.793$ & $1.146$; $0.956$ \\
CNS, twin      & 1,600 & $0.0987$ & $157.9$ & 400 & $0.1614$ & $64.6$ &
  & $0.799$ & $1.271$; $0.984$ \\
EPF, twin      & 11,932 & $0.1034$ & $1{,}234.0$ & 2,984 & $0.1162$ & $346.7$ &
  & $0.793$ & $1.515$; $0.656$ \\
\bottomrule
\end{tabularx}
\tabnotes{Gap: the log-likelihood of the truth minus that of the comparator, on the
rounded truth, per observation; Sum: the same difference summed over the rows. The comparator is fitted on the training rows and evaluated at
those estimates on the test rows. Tolerances on the training rows: the gap within
$0.01$ of $0.10$, the median $x_0/\Bud$ (over all rows) within $0.02$ of $0.80$.
Split: the gap of the added kind alone (first step) and of the term of the base
case alone at the final $\omega$, both on the training rows
(see text). s.d.: over all rows and goods; the term is the part
of $V_{nj}$ outside the linear terms (on the synthetic data, the nonlinear terms
of $V_{nj}$, i.e., not the alternative-specific $\beta_{kj}$ of
\dsSpecific{}, nor the satiation of \dsGamma{} and
\dsAlpha{}; on the twins, the added term).}
\end{table}

\section{Log-likelihood by dataset}
\label{app:loglik}

This appendix reports in detail the differences in log-likelihood on the test rows that Figures~\ref{fig:fit-synthetic} and~\ref{fig:fit-pairs} show. Where a truth exists, these are the differences between the truth and each of the three models (the MDCEV, the correct specification and the DCC-NN), and between each of the other two models and the DCC-NN. Table~\ref{tab:res-synthetic} reports them on the eight synthetic datasets, and Table~\ref{tab:res-twins} on the three twins. On the observed data, whose truth is unknown, Table~\ref{tab:res-observed} reports the log-likelihood of the MDCEV and the DCC-NN and the difference between them. Each difference is given as a sum over the test rows, with its paired $95\%$ interval, and per observation, and it is interpreted by the rule of Section~\ref{sec:inference}.

\begin{table}[htbp]
\centering
\caption{Log-likelihood on test, synthetic data}
\label{tab:res-synthetic}
\scriptsize
\setlength{\tabcolsep}{4pt}
\begin{tabularx}{\textwidth}{@{}Lrrrr@{}}
\toprule
 & Sum & $95\%$ interval & Per observation & Reading \\
\midrule
\multicolumn{5}{@{}l}{\emph{\dsNull{} ($\Nobs = 2{,}000$)}} \\
Truth $-$ MDCEV & $4.8$ & \mbox{[$-0.4$, $10.3$]} & $0.0024$ & \emph{not distinguished} \\
Truth $-$ DCC-NN & $5.6$ & \mbox{[$0.1$, $11.3$]} & $0.0028$ & \emph{not relevant} \\
MDCEV $-$ DCC-NN & $0.8$ & \mbox{[$-2.0$, $3.8$]} & $0.0004$ & \emph{not distinguished} \\
\midrule
\multicolumn{5}{@{}l}{\emph{\dsBase{} ($\Nobs = 2{,}000$; gap closed: 89\%)}} \\
Truth $-$ MDCEV & $175.0$ & \mbox{[$137.3$, $216.0$]} & $0.0875$ & \emph{relevant} \\
Truth $-$ Correct & $4.767$ & \mbox{[$-0.003$, $9.690$]} & $0.0024$ & \emph{not distinguished} \\
Truth $-$ DCC-NN & $20.1$ & \mbox{[$8.3$, $32.3$]} & $0.0100$ & \emph{relevant} \\
MDCEV $-$ DCC-NN & $-154.9$ & \mbox{[$-195.0$, $-119.6$]} & $-0.0775$ & \emph{relevant} \\
Correct $-$ DCC-NN & $15.3$ & \mbox{[$3.4$, $26.7$]} & $0.0076$ & \emph{relevant} \\
\midrule
\multicolumn{5}{@{}l}{\emph{\dsNonlinear{} ($\Nobs = 2{,}000$; gap closed: 77\%)}} \\
Truth $-$ MDCEV & $152.3$ & \mbox{[$114.3$, $191.8$]} & $0.0761$ & \emph{relevant} \\
Truth $-$ Correct & $5.4$ & \mbox{[$0.7$, $10.4$]} & $0.0027$ & \emph{not relevant} \\
Truth $-$ DCC-NN & $34.7$ & \mbox{[$18.3$, $52.6$]} & $0.0173$ & \emph{relevant} \\
MDCEV $-$ DCC-NN & $-117.6$ & \mbox{[$-154.1$, $-82.3$]} & $-0.0588$ & \emph{relevant} \\
Correct $-$ DCC-NN & $29.3$ & \mbox{[$11.8$, $47.4$]} & $0.0146$ & \emph{relevant} \\
\midrule
\multicolumn{5}{@{}l}{\emph{\dsNetwork{} ($\Nobs = 2{,}000$; gap closed: 78\%)}} \\
Truth $-$ MDCEV & $146.3$ & \mbox{[$109.0$, $186.0$]} & $0.0731$ & \emph{relevant} \\
Truth $-$ Correct & $5.6$ & \mbox{[$0.5$, $11.2$]} & $0.0028$ & \emph{not relevant} \\
Truth $-$ DCC-NN & $32.7$ & \mbox{[$17.3$, $49.0$]} & $0.0164$ & \emph{relevant} \\
MDCEV $-$ DCC-NN & $-113.6$ & \mbox{[$-148.2$, $-79.6$]} & $-0.0568$ & \emph{relevant} \\
Correct $-$ DCC-NN & $27.1$ & \mbox{[$10.3$, $44.5$]} & $0.0135$ & \emph{relevant} \\
\midrule
\multicolumn{5}{@{}l}{\emph{\dsSpecific{} ($\Nobs = 2{,}000$; gap closed: 91\%)}} \\
Truth $-$ MDCEV & $193.0$ & \mbox{[$151.3$, $233.2$]} & $0.0965$ & \emph{relevant} \\
Truth $-$ Correct & $6.2$ & \mbox{[$1.0$, $11.7$]} & $0.0031$ & \emph{not relevant} \\
Truth $-$ DCC-NN & $18.1$ & \mbox{[$8.8$, $27.7$]} & $0.0090$ & \emph{relevant} \\
MDCEV $-$ DCC-NN & $-174.9$ & \mbox{[$-212.8$, $-134.1$]} & $-0.0875$ & \emph{relevant} \\
Correct $-$ DCC-NN & $11.9$ & \mbox{[$4.3$, $20.2$]} & $0.0059$ & \emph{relevant} \\
\midrule
\multicolumn{5}{@{}l}{\emph{\dsSixteen{} ($\Nobs = 2{,}000$; gap closed: 86\%)}} \\
Truth $-$ MDCEV & $206.7$ & \mbox{[$164.9$, $251.6$]} & $0.1034$ & \emph{relevant} \\
Truth $-$ Correct & $5.5$ & \mbox{[$-5.0$, $15.1$]} & $0.0028$ & \emph{not distinguished} \\
Truth $-$ DCC-NN & $28.8$ & \mbox{[$12.1$, $45.8$]} & $0.0144$ & \emph{relevant} \\
MDCEV $-$ DCC-NN & $-178.0$ & \mbox{[$-217.6$, $-138.6$]} & $-0.0890$ & \emph{relevant} \\
Correct $-$ DCC-NN & $23.2$ & \mbox{[$9.7$, $36.7$]} & $0.0116$ & \emph{relevant} \\
\midrule
\multicolumn{5}{@{}l}{\emph{\dsGamma{} ($\Nobs = 2{,}000$; gap closed: 38\%)}} \\
Truth $-$ MDCEV & $167.2$ & \mbox{[$130.8$, $206.1$]} & $0.0836$ & \emph{relevant} \\
Truth $-$ Correct & $4.5$ & \mbox{[$-0.4$, $9.2$]} & $0.0022$ & \emph{not distinguished} \\
Truth $-$ DCC-NN & $103.3$ & \mbox{[$74.1$, $132.2$]} & $0.0516$ & \emph{relevant} \\
MDCEV $-$ DCC-NN & $-63.9$ & \mbox{[$-90.0$, $-38.1$]} & $-0.0320$ & \emph{relevant} \\
Correct $-$ DCC-NN & $98.8$ & \mbox{[$69.7$, $128.0$]} & $0.0494$ & \emph{relevant} \\
\midrule
\multicolumn{5}{@{}l}{\emph{\dsAlpha{} ($\Nobs = 2{,}000$; gap closed: 37\%)}} \\
Truth $-$ MDCEV & $199.4$ & \mbox{[$154.1$, $239.4$]} & $0.0997$ & \emph{relevant} \\
Truth $-$ Correct & $3.3$ & \mbox{[$-2.4$, $8.8$]} & $0.0016$ & \emph{not distinguished} \\
Truth $-$ DCC-NN & $126.6$ & \mbox{[$92.5$, $158.6$]} & $0.0633$ & \emph{relevant} \\
MDCEV $-$ DCC-NN & $-72.9$ & \mbox{[$-100.3$, $-45.3$]} & $-0.0364$ & \emph{relevant} \\
Correct $-$ DCC-NN & $123.3$ & \mbox{[$90.3$, $155.4$]} & $0.0616$ & \emph{relevant} \\
\bottomrule
\end{tabularx}
\tabnotes{Differences in log-likelihood, summed over the $\Nobs$ test rows, with their paired $95\%$ bootstrap interval, and per observation. Truth $-$ model: the gap of that model to the truth. MDCEV $-$ DCC-NN: negative where the DCC-NN fits better. Correct: the MDCEV with the specification that generated the data. Reading: the rule of Section~\ref{sec:inference}, with a threshold of $0.005$ per observation. Gap closed: $-$(MDCEV $-$ DCC-NN)/(Truth $-$ MDCEV), the share of the gap of the MDCEV that the DCC-NN closes, given where Truth $-$ MDCEV is read as relevant. On \dsNull{} the MDCEV is itself the correct specification.}
\end{table}

\begin{table}[htbp]
\centering
\caption{Log-likelihood on test, twins}
\label{tab:res-twins}
\scriptsize
\setlength{\tabcolsep}{4pt}
\begin{tabularx}{\textwidth}{@{}Lrrrr@{}}
\toprule
 & Sum & $95\%$ interval & Per observation & Reading \\
\midrule
\multicolumn{5}{@{}l}{\emph{Time use, twin{} ($\Nobs = 565$; gap closed: 78\%)}} \\
Truth $-$ MDCEV & $76.6$ & \mbox{[$53.4$, $100.9$]} & $0.1355$ & \emph{relevant} \\
Truth $-$ Correct & $11.2$ & \mbox{[$5.2$, $17.8$]} & $0.0199$ & \emph{relevant} \\
Truth $-$ DCC-NN & $16.9$ & \mbox{[$8.1$, $26.8$]} & $0.0300$ & \emph{relevant} \\
MDCEV $-$ DCC-NN & $-59.6$ & \mbox{[$-81.1$, $-37.9$]} & $-0.1055$ & \emph{relevant} \\
Correct $-$ DCC-NN & $5.7$ & \mbox{[$-0.2$, $12.0$]} & $0.0101$ & \emph{not distinguished} \\
\midrule
\multicolumn{5}{@{}l}{\emph{CNS, twin{} ($\Nobs = 400$; gap closed: 86\%)}} \\
Truth $-$ MDCEV & $64.6$ & \mbox{[$45.3$, $85.8$]} & $0.1614$ & \emph{relevant} \\
Truth $-$ Correct & $7.8$ & \mbox{[$-2.6$, $18.6$]} & $0.0194$ & \emph{not distinguished} \\
Truth $-$ DCC-NN & $9.3$ & \mbox{[$-0.8$, $20.7$]} & $0.0234$ & \emph{not distinguished} \\
MDCEV $-$ DCC-NN & $-55.2$ & \mbox{[$-72.6$, $-39.6$]} & $-0.1380$ & \emph{relevant} \\
Correct $-$ DCC-NN & $1.6$ & \mbox{[$-7.7$, $9.4$]} & $0.0040$ & \emph{not distinguished} \\
\midrule
\multicolumn{5}{@{}l}{\emph{EPF, twin{} ($\Nobs = 2{,}984$; gap closed: 83\%)}} \\
Truth $-$ MDCEV & $346.7$ & \mbox{[$291.1$, $403.9$]} & $0.1162$ & \emph{relevant} \\
Truth $-$ Correct & $28.0$ & \mbox{[$13.8$, $41.9$]} & $0.0094$ & \emph{relevant} \\
Truth $-$ DCC-NN & $58.8$ & \mbox{[$41.3$, $78.9$]} & $0.0197$ & \emph{relevant} \\
MDCEV $-$ DCC-NN & $-287.9$ & \mbox{[$-340.2$, $-236.3$]} & $-0.0965$ & \emph{relevant} \\
Correct $-$ DCC-NN & $30.8$ & \mbox{[$17.4$, $44.3$]} & $0.0103$ & \emph{relevant} \\
\bottomrule
\end{tabularx}
\tabnotes{Differences in log-likelihood, summed over the $\Nobs$ test rows, with their paired $95\%$ bootstrap interval, and per observation. Truth $-$ model: the gap of that model to the truth. MDCEV $-$ DCC-NN: negative where the DCC-NN fits better. Correct: the MDCEV with the specification that generated the data. Reading: the rule of Section~\ref{sec:inference}, with a threshold of $0.005$ per observation. Gap closed: $-$(MDCEV $-$ DCC-NN)/(Truth $-$ MDCEV), the share of the gap of the MDCEV that the DCC-NN closes.}
\end{table}

\begin{table}[htbp]
\centering
\caption{Log-likelihood on test, observed data}
\label{tab:res-observed}
\footnotesize
\setlength{\tabcolsep}{4pt}
\begin{tabularx}{\textwidth}{@{}lCCC@{}}
\toprule
 & Time use & CNS & EPF \\
\midrule
$\Nobs$ & 565 & 400 & 2,984 \\
MDCEV & $-3{,}012.7$ & $-9{,}267.2$ & $-295{,}248.4$ \\
DCC-NN & $-2{,}992.4$ & $-9{,}267.3$ & $-295{,}096.9$ \\
MDCEV $-$ DCC-NN & $-20.3$ \mbox{[$-35.7$, $-5.3$]} & $0.1$ \mbox{[$-5.9$, $5.6$]} & $-151.5$ \mbox{[$-195.3$, $-108.1$]} \\
\quad per observation & $-0.0359$ & $0.0003$ & $-0.0508$ \\
\quad reading & \emph{relevant} & \emph{not distinguished} & \emph{relevant} \\
MDCEV $-$ DCC-NN, twin & $-59.6$ \mbox{[$-81.1$, $-37.9$]} & $-55.2$ \mbox{[$-72.6$, $-39.6$]} & $-287.9$ \mbox{[$-340.2$, $-236.3$]} \\
\bottomrule
\end{tabularx}
\tabnotes{Log-likelihood summed over the $\Nobs$ test rows. MDCEV $-$ DCC-NN with its paired $95\%$ bootstrap interval, and per observation; a negative difference favours the DCC-NN. Reading: the rule of Section~\ref{sec:inference}. Twin: the same difference on the pseudo-synthetic twin of the same data, on the same rows, as context and not as a test (Table~\ref{tab:res-twins}).}
\end{table}

\clearpage
\bibliographystyle{elsarticle-harv}
\bibliography{references}

\end{document}